%% file: main.tex
\documentclass[a4paper,11pt]{article}
\pdfoutput=1 

\usepackage{jcappub} 

\usepackage[T1]{fontenc} 
\usepackage{tabularx}
\usepackage{booktabs}

\title{Self-Similar Particle Dynamics in Dark Matter Microhalos:
From Prompt Cusps to NFW-like Profiles}

\author[a, b, 1]{Abineet Parichha,\note{Corresponding author.}}
\author[a
]{Stephane Colombi
,}
\author[a, b, c]{Shohei Saga}
\author[d, e, f]{and Atsushi Taruya}

\affiliation[a]{Sorbonne Universit\'e, CNRS, UMR7095, Institut d'Astrophysique de Paris, 98bis boulevard Arago, F-75014 Paris, France}
\affiliation[b]{Institute for Advanced Research, Nagoya University, Furo-cho Chikusa-ku, Nagoya 464-8601, Japan}
\affiliation[c]{Kobayashi-Maskawa Institute for the Origin of Particles and the Universe, Nagoya University, Chikusa-ku, Nagoya, 464-8602, Japan}
\affiliation[d]{Center for Gravitational Physics and Quantum Information, Yukawa Institute for Theoretical Physics, Kyoto University, Kyoto
   606-8502, Japan}
\affiliation[e]{Kavli Institute for the Physics and Mathematics of the Universe (WPI), Todai institute for Advanced Study, University of Tokyo,
   Kashiwa, Chiba 277-8568, Japan}
\affiliation[f]{Korea Institute for Advanced Study, 85 Hoegiro, Dongdaemun-gu, Seoul 02455, Republic of Korea}

\emailAdd{abineet.parichha@iap.fr}

\abstract{
We use three-dimensional \(N\)-body simulations to study the monolithic
growth of cold dark matter microhalos. The simulated halos form prompt cusps $\rho \propto r^{-\alpha_{\rho}}$ with \( \alpha_{\rho} \in [1.44, 1.61]\) before major mergers, consistent with the characteristic \(-1.5\) slope found in previous work. The pseudo-phase-space density exhibits two approximate
power-law regimes, \(\rho/\sigma^3\propto r^{-2.25}\) in the interior
and \(\rho/\sigma^3\propto r^{-1.875}\) farther out. The measured velocity anisotropy, \(\beta_V \equiv 1-\sigma_t^2/(2\sigma_r^2)\), is weak in the cusp (\(0\lesssim\beta_V\lesssim0.2\)), indicating substantial isotropization with a small residual radial bias, and rises to \(0.6\lesssim\beta_V\lesssim1\) in the outer halo, where infall
is predominantly radial. After collapse and relaxation, particle trajectories approach self-similar behaviour, with nearly constant apoapsis radii \(r_{\rm a}\) and orbital frequencies \(\nu\) over time. In the cusp region, these quantities scale with the initial Lagrangian distance \(q\) as \(r_{\rm a}\propto q^2\) and \(\nu\propto q^{-3/2}\). We reconstruct the halo density profiles by combining these orbital scalings with an ellipsoidal model of the Lagrangian mass distribution and mass deposition kernels that weight each orbit by the fraction of time it spends inside a given radius. The shell-confined (\(\beta_V\to-\infty\)) and purely
radial (\(\beta_V\to1\)) limits yield inner density slopes of \(-1.5\)
and \(-2\), respectively. The measured profiles typically lie between
these limits. A Keplerian kernel that accounts for the incomplete velocity isotropization via finite periapses improves the agreement. Beyond the cusp, the logarithmic slope of \(r_{\rm a}(q)\) varies with
\(q\), yielding Navarro--Frenk--White-like outer density profiles in
the reconstructions.
}

\begin{document}

\input{shortcuts.tex}

\maketitle
\flushbottom


\section{Introduction}

We study the collisionless evolution of cold dark matter (CDM) near the
free-streaming cutoff for a fiducial weakly interacting massive particle
(WIMP) of mass \(100\,\mathrm{GeV}\) \cite{Hofmann_2001,Green_2005,Bringmann_2009}.
Neglecting residual thermal velocities, CDM occupies a three-dimensional
sheet in six-dimensional phase space \cite{Abel_2012,Shandarin_2012}.
We follow its evolution through shell crossing and into the multistream
regime with \(N\)-body simulations, for which particle discreteness can
introduce numerical artefacts such as artificial fragmentation.

The formation of a cold dark matter (CDM) halo from an initial density peak in a matter-dominated universe begins in the single-stream regime, where particles expand with the background Hubble flow and the density contrast grows linearly. As the perturbation becomes nonlinear, matter in the surrounding region decouples from the background expansion, turns around, and collapses under its own gravity. The first crossing of particle trajectories marks the onset of shell crossing, after which the local motion becomes multistream. Subsequent shell crossings and collapse along transverse directions, together with violent relaxation in the multistream regime \citep{Lynden_1967, Moutarde_1995, Pontzen_Governato_2013}, leads to the formation of primordial halos. These primordial halos are found to have strong central prompt cusps with approximately power-law density profiles, \(\rho\propto r^{-3/2}\) \citep{Diemand_2005, Ishiyama2010, Ishiyama_2014, Angulo2017, Ogiya_Hahn_2018, Colombi_2021, White_2022, Delos_White_2023, Delos_White_2023_MNRAS, Delos_2025_CuspHalo}. Continued accretion and mergers further drive the evolution of these halos towards a dynamical attractor, the well-known universal NFW profile \citep{NFW_1996,Navarro_Frenk_White_1997}, 
\begin{equation}
    \rho(r) = \frac{\rho_s}{(r/r_s)(1+r/r_s)^2},
\end{equation} 
which behaves approximately as $\rho\propto r^{-1}$ at small radii and $\rho\propto r^{-3}$ at large radii, or towards recent improved empirical forms, e.g., Einasto profile \citep{Einasto_1965,Navarro_2004}.

Different theoretical approaches are appropriate at different stages of this evolution. Before shell crossing, perturbation theory \citep{Peebles_1980,Bernardeau_2002_review}, and especially Lagrangian perturbation theory \citep[LPT; ][]{Zeldovich_1970, Shandarin_Zeldovich_1989, Buchert_1992, Bouchet_1995, Rampf_Buchert_2012, Rampf_2012, Tatekawa_2013, Matsubara_2015}, accurately describes the growth of density fluctuations and the displacement of particles from their initial positions. Higher-order LPT also correctly predicts the phase-space structure and the formation and shape of pancakes at the onset of multistreaming \citep{Saga_2018,Saga_2022}. Beyond shell crossing, however, the perturbative description breaks down. Immediately after collapse, catastrophe theory provides a natural geometrical framework by exploiting the topology of the singularities that appear in the projection of the CDM phase-space sheet \citep{Arnold_1984,Hidding_2014,Feldbrugge_2018}, building on which post-collapse perturbation theory (PCPT) can describe the force field, particle motion, phase-space geometry and pancake structure in the early multistream region \citep{Colombi_2015, Taruya_2017, Rampf_2021, Shohei_2023, Shohei_2025}. Deep in the nonlinear multistream regime, however, the practical implementation of PCPT models becomes increasingly cumbersome beyond a few shell crossings due to the rapidly growing complexity of the phase-space structure. A powerful class of approximations is provided by self-similar collapse models, in which the dynamics is assumed to obey scaling relations in space and time. These models capture essential features of nonlinear gravitational collapse and virialized halo structure while remaining analytically tractable \citep{Fillmore_1984,Bertschinger_1985, Nusser_2001, Zukin_2010, Lithwick_2011}. Numerical $N$-body simulations further facilitate the corroboration between these idealized analytical descriptions to realistic halo evolution \citep{Zukin_2010b, Sugiura_2020, Enomoto_2023_letter, Enomoto_2023_full}.

In particular, in one of our previous works \citep{Parichha_2025}, we studied self-similar particle trajectories in two-dimensional Vlasov simulations of highly symmetric CDM halos \citep{Sousbie_2016, Saga_2022}. We found that particles typically approach self-similar behaviour only after one or two oscillations following the last shell crossing, implying that self-similar models should be interpreted as asymptotic descriptions rather than models of the full collapse process. The scaling of the relaxed oscillation amplitude $r_{\rm a}$ with the Lagrangian distance $q$ is approximately described by \(r_{\rm a} \propto q^{\alpha_{\rm a}}\), with \(\alpha_{\rm a}\simeq1.7\)--\(1.85\) across the simulated halos. The measured central density profiles, with logarithmic slopes between \(-1\) and \(-0.9\), were consistent with the Fillmore--Goldreich prediction of an asymptotic profile \(\rho\propto r^{-1}\), which is independent of the model parameters \citep{Fillmore_1984}. At late times, however, the outer profiles show a dip in slope caused by a deficit of infalling mass. Although this deficit is a artifact of periodic boundaries in the controlled setups, it is speculated that it may be relevant for cosmologies with Gaussian initial conditions. Since most of the mass is eventually accreted onto some halo, a similar situation of a lack of infalling matter may arise, which would cause the self-similar power-law profile to dip toward the outer region of the halo producing a running power-law profile. Such a truncation of the self-similar scaling may help, at least in part, to explain the emergence of the universal NFW-like attractor.

However, these analyses were carried out in two dimensions and compared measurements from Vlasov simulations with purely radial Fillmore--Goldreich self-similar solutions \citep{Fillmore_1984}. Extending the same programme to fully three-dimensional CDM halo formation is nontrivial. Realistic halo evolution is shaped by anisotropic collapse, angular momentum, tidal interactions, accretion, mergers, and hierarchical structure formation. It therefore remains to be tested whether the ideas developed in these earlier analyses remain relevant in fully three-dimensional CDM halos. In this work, we address this question using high-resolution cosmological simulations performed with the adaptive mesh refinement (AMR)-based \(N\)-body code \textsc{Ramses} \citep{Teyssier_2002}. We focus on CDM microhalos forming near the free-streaming cutoff scale and follow their evolution from prompt-cusp formation through monolithic growth and subsequent accretion or mergers. Particular attention is devoted to two questions that emerge naturally from the theoretical discussions developed in the previous works.

The first concerns the origin and structure of prompt cusps, the earliest nonlinear collapsed objects forming near the free-streaming cutoff of the CDM power spectrum. Their rapid, nearly monolithic formation suggests that their properties are largely set by the initial perturbations from which they arise. In particular, the near-universal cusp profile \(\rho\propto r^{-3/2}\), observed in many numerical studies, still lacks a complete dynamical explanation. Understanding prompt cusps therefore provides a direct way to connect primordial density fluctuations to the internal structure of the first dark matter halos.

The second question concerns the emergence of self-similar behaviour deep in the multistream regime. Although self-similar solutions are usually derived under idealized assumptions, numerical simulations indicate that virialized halos may nevertheless retain signatures of self-similar evolution over a wide range of scales \citep{Taylor_Navarro_2001,Navarro_2010,Ludlow_2010,Zukin_2010b, Sugiura_2020, Enomoto_2023_letter, Enomoto_2023_full, Parichha_2025}. Establishing how far this behaviour persists in realistic three-dimensional collapse may help explain both the near-universal prompt-cusp slope, \(\rho\propto r^{-3/2}\), and the later emergence of the NFW profile \citep{NFW_1996, Navarro_Frenk_White_1997, Navarro_2004, Navarro_2010, Wang_2020}, found in previous simulations. The apparent universality of this profile across halo masses and cosmological environments raises the broader question of why collisionless gravitational collapse should produce such a simple and nearly universal structure. 

Section~\ref{sec:nbody_numerical_setup} describes the simulation suite
The remainder of this article is organized as follows. Section~\ref{sec:nbody_numerical_setup} describes the CDM microhalo simulations performed with \textsc{Ramses} \citep{Teyssier_2002}, including the halo-identification procedure using \textsc{Rockstar} \citep{Behroozi_2013}. Section~\ref{sec:basic_halo_properties} presents the measured halo profiles, focusing on the density and velocity structure of the simulated microhalos. Section~\ref{sec:self_similar_nbody_3D} analyses the self-similar dynamics of particles in the nonlinear multistream regime, including the extraction of particle trajectories, the self-similar fits, and the scaling of orbital properties with Lagrangian position. Section~\ref{sec:reconstruct_density_self_similar} uses these trajectory scalings to reconstruct the density profiles with different mass-deposition kernels. Section~6 summarizes the main conclusions.


\section{Cold dark matter microhalo simulations}
\label{sec:nbody_numerical_setup}

We perform dark-matter-only simulations in a $\Lambda$CDM cosmology using the adaptive-mesh-refinement (AMR) code \textsc{Ramses} \citep{Teyssier_2002}, with the triangular-shaped-cloud (TSC)
mass-assignment implementation described in ref.~\cite{Li_2012}. 
Two kinds of initial conditions are considered, cosmological random fields labelled `CDM' and controlled three sine waves labelled `3SIN', as detailed in the next two subsections. The former are used to study the formation and evolution of microhalos in a realistic cosmological setting near the free-streaming cutoff scale, while the latter provide simplified and more controlled collapse configurations in which the role of symmetry and anisotropy can be isolated. These configurations were
previously studied by Colombi~\cite{Colombi_2021} using a
particle--mesh (PM) code and the Vlasov solver
\textsc{ColDICE}~\cite{Sousbie_2016}. Here, we resimulate them with \textsc{Ramses}, achieving substantially higher force resolution in collapsed regions. The numerical setup is specified by the particle number \(n_p^3\), coarse-mesh resolution \(n_g^3\), starting expansion factor
\(a_{\rm start}\), mass threshold to trigger refinement \(m_{\rm refine}\),
and maximum refinement level \(\ell_{\rm max}\). These parameters
are summarized in Table~\ref{tab:nbody_sim_params}. Throughout this paper, the \(1024^3\)-particle results refer to the runs with \(n_g=128\) for the 3SIN halos and the CDM box with \(L=12.5\,h^{-1}{\rm pc}\), and to the run with \(n_g=512\) for the CDM box with \(L=25\,h^{-1}{\rm pc}\). 
The two \(1024^3\)-particle CDM runs with \(L=12.5\,h^{-1}{\rm pc}\) and
\(n_g=256\) and \(512\), marked by a dagger in Table~\ref{tab:nbody_sim_params}, are listed for completeness and are not used in the main analysis. All simulations use initial conditions generated by first-order Lagrangian perturbation theory (1LPT) and triangular-shaped cloud (TSC) mass assignment scheme. These parameters affect the collapse time, phase-space structure, force resolution, and inner structure of the halos, and are therefore especially important for resolving prompt cusps.

\begin{table}
\centering
\caption{Summary of the numerical parameters used in the three-dimensional Nbody simulations. The CDM runs are initialized from cosmological Gaussian random fields with a cutoff in the matter power spectrum, while the 3SIN runs are initialized from controlled three-sine-wave displacement fields. The box sizes are given in comoving $h^{-1}{\rm pc}$ and the mass refine threshold in units of particle mass $m_p$. For the 3SIN simulations, the box size and the corresponding mass scale are arbitrary. Runs marked with a dagger ($\dagger$) are listed for completeness and are not used in the main text.}
\label{tab:nbody_sim_params}
\resizebox{\textwidth}{!}{%
\begin{tabular}{llccccccc}
\hline
\textbf{Type} &
\textbf{Initial conditions} &
\textbf{Box size $(L)$} &
\textbf{Total mass} &
$\boldsymbol{a_{\rm start}}$ &
$\boldsymbol{a_{\rm end}}$ &
$\boldsymbol{n_p}$ &
$\boldsymbol{n_g}$ &
\textbf{Refinement} \\
&
&
$h^{-1}{\rm pc}$ &
$\boldsymbol{[M_\odot]}$ &
&
&
&
&
$\boldsymbol{(m_{\rm refine},\,\ell_{\rm max})}$ \\
\hline
\multicolumn{9}{c}{\textbf{Cosmological CDM simulations}} \\
\hline
CDM &
Gaussian random field &
$12.5$ &
$2.520\times10^{-4}$ &
$10^{-4}$ &
$0.5$ &
$2048$ &
$512$ &
$(512 \, m_p,\,15)$ \\

CDM &
Gaussian random field &
$12.5$ &
$2.520\times10^{-4}$ &
$10^{-4}$ &
$1.0$ &
$1024$ &
$128$ &
$(4096 \, m_p,\,14)$ \\

CDM$^{\dagger}$ &
Gaussian random field &
$12.5$ &
$2.520\times10^{-4}$ &
$10^{-4}$ &
$0.3$ &
$1024$ &
$256$ &
$(512 \, m_p,\,14)$ \\

CDM$^{\dagger}$ &
Gaussian random field &
$12.5$ &
$2.520\times10^{-4}$ &
$10^{-4}$ &
$1.0$ &
$1024$ &
$512$ &
$(64 \, m_p,\,14)$ \\



CDM &
Gaussian random field &
$25$ &
$2.016\times10^{-3}$ &
$10^{-4}$ &
$0.3$ &
$2048$ &
$512$ &
$(512 \, m_p,\,15)$ \\

CDM &
Gaussian random field &
$25$ &
$2.016\times10^{-3}$ &
$10^{-4}$ &
$0.3$ &
$1024$ &
$512$ &
$(64 \, m_p,\,14)$ \\
\hline
\multicolumn{9}{c}{\textbf{Controlled three-sine-wave simulations}} \\
\hline
3SIN &
Q1D, $\boldsymbol{\epsilon}=(1/6,1/8)$, $A_x = 24$ &
$\ldots$ &
$\ldots$ &
$5\times10^{-4}$ &
$0.450$ &
$1024$ &
$128$ &
$(4096 \, m_p,\,14)$ \\

3SIN &
ANI, $\boldsymbol{\epsilon}=(3/4,1/2)$, $A_x = 24$ &
$\ldots$ &
$\ldots$ &
$5\times10^{-4}$ &
$0.215$ &
$1024$ &
$128$ &
$(4096 \, m_p,\,14)$ \\

3SIN &
SYM, $\boldsymbol{\epsilon}=(1,1)$, $A_x = 18$ &
$\ldots$ &
$\ldots$ &
$5\times10^{-4}$ &
$0.197$ &
$1024$ &
$128$ &
$(4096 \, m_p,\,14)$ \\
\hline
\end{tabular}%
}
\end{table}

The particle number is chosen to be larger than the coarse-mesh resolution, \(n_p \gtrsim n_g\) to keep the sampling of the CDM phase-space sheet finer than the force resolution of the particle--mesh calculation and to reduce discreteness-driven artefacts, such as artificial clumping along filaments \citep{Melott_1997,Splinter_1998,Wang_White_2007,Hahn_Abel_Kaehler_2013}. The convergence study by Colombi~\citep{Colombi_2021} further showed that, once \(n_p\gtrsim n_g\), the early violent-relaxation phase is not strongly affected by the discreteness of the particle sampling. This motivates the use of ratios \(n_p/n_g=2\), \(4\), or \(8\), in the simulations considered here. 

The refinement strategy must also balance force resolution against numerical noise. For simulations with \(n_p/n_g>1\), the mass-refinement threshold is scaled as
\[
    m_{\rm refine}
    \propto
    8\left(\frac{n_p}{n_g}\right)^3 m_p ,
\]
where $m_p$ is the particle mass, so that refinement is triggered at approximately the same physical overdensity as in the reference case \(n_p=n_g\). This is important because refinement directly affects the dynamics of collapsing regions. If refinement is triggered too late, the force resolution remains too coarse during collapse, and shell crossing, cusp formation, and the inner density profile can be artificially smoothed or delayed. Conversely, if refinement is triggered too aggressively, the mesh may refine around particle noise or artificial small-scale clumps, in addition to genuinely collapsed structures. The maximum refinement level is likewise not chosen to be as large as possible, but is matched to the particle mass resolution. Increasing \(\ell_{\rm max}\) reduces the formal force scale, $
    \Delta x_{\rm min}
    =
    L \, / \, 2^{\ell_{\rm max}}$,
but this improvement is useful only if the density field is sampled by a sufficient number of particles even at the finest scale. Thus, \(\ell_{\rm max}\) should increase consistently with the particle number \(n_p\), rather than independently of it. Conversely, if \(\ell_{\rm max}\) is too small, collapse is artificially smoothed and the prompt cusp cannot be resolved. 

Finally, we consider the TSC mass-assignment scheme, as implemented by Li et al.~\citep{Li_2012}. Preliminary convergence tests against Vlasov simulations performed by Colombi~\cite{Colombi_2021} indicate that TSC mass assignment improves the accuracy of shell-crossing times and the subsequent
phase-space structure relative to cloud-in-cell (CIC) assignment,
particularly for the controlled 3SIN configurations. A detailed
comparison of the numerical schemes will be presented in a separate work.


\subsection{The cosmological CDM setup}
\label{subsec:cdm_setup}

For the cosmological `CDM' runs, Gaussian random initial density field with a small-scale cutoff in the matter power spectrum is generated using \textsc{MUSIC} \cite{MUSIC}. Initial particle
positions and velocities are assigned using first-order
Lagrangian perturbation theory, with a starting expansion
factor \(a_{\rm start}=10^{-4}\). 
We adopt Planck-2018 cosmological parameters \citep{Planck_2020}: $
    \Omega_{\rm m}=0.315,
    \Omega_{\Lambda}=0.685,
    H_0=67.4\,{\rm km\,s^{-1}\,Mpc^{-1}},
    \sigma_8=0.811,
    n_{\rm s}=0.965$.
The transfer function includes the damping of small-scale perturbations expected for a neutralino-like CDM candidate with mass $m_\chi=100\,{\rm GeV}$ and kinetic decoupling temperature $T_{\rm kd}=30\,{\rm MeV}$, following the setup used in Angulo et al.~\cite{Angulo2017}. This damping introduces a cutoff in the matter power spectrum on scales of order of a parsec, corresponding to the formation of the first bound microhalos with masses of order $10^{-6}\,M_\odot$ \citep{Hofmann_2001, Green_2004, Angulo2017}. We use periodic boxes of size \(L=12.5\) and \(25\,h^{-1}{\rm pc}\). These small volumes resolve the cutoff-scale density field and the internal structure of the resulting microhalos, but do not provide a statistically representative large-scale tidal environment or merger history. They are therefore best suited for following early microhalo formation, monolithic growth, and the subsequent impact of mergers in cosmological settings.

\begin{figure}[tbp]
    \centering
    \includegraphics[width = \linewidth]{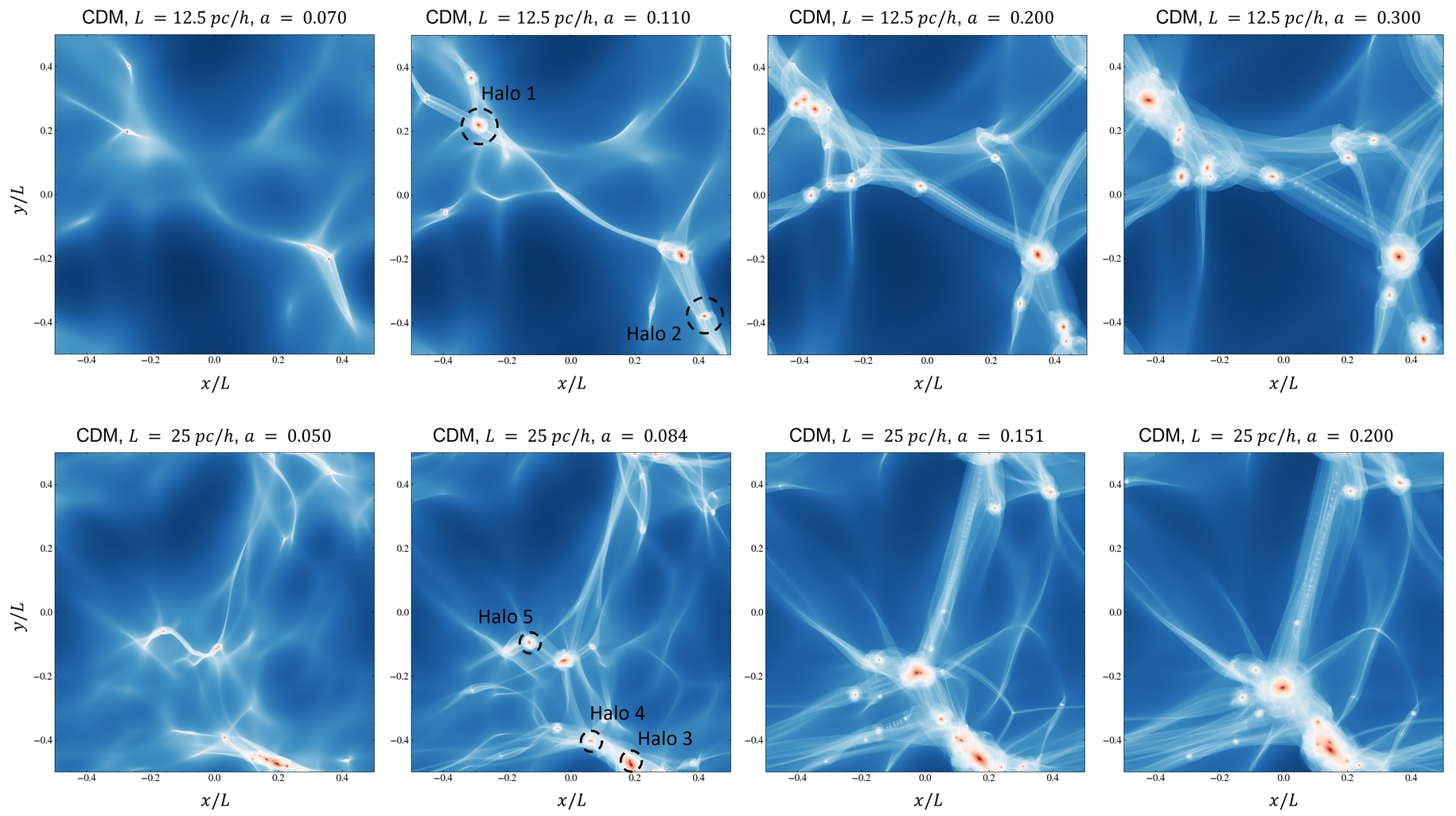}
    \caption{Projected density evolution in the $1024^3$ particle cosmological CDM simulations in comoving box sizes $L=12.5, 25 h^{-1}$ pc. The panels show the growth of structure in the full simulation volume. The halos selected for detailed analysis are indicated in the second column of panels.}
    \label{fig:cdm_projected_density_evolution}
\end{figure}

Figure~\ref{fig:cdm_projected_density_evolution} shows projected density maps from the \(1024^3\)-particle CDM simulations. Owing to the small box sizes, only a few halos form in each realization; five are selected for detailed analysis as marked in the second column of panels. Small clumps are also visible along some filaments, most clearly seen in the last column of panels. They are likely caused by discreteness-driven fragmentation, rather than by a physical instability \cite{Wang_White_2007, Ondaro_Mallea_2024}. The severity of artificial fragmentation depends on the particle sampling relative to the force resolution
\cite{Melott_1997,Splinter_1998,Colombi_2021}.
At fixed particle number, decreasing the coarse-grid resolution
\(n_g\), with a corresponding increase in \(m_{\rm refine}\),
reduces the number of artificial clumps and delays their formation,
although the resulting clumps tend to be larger. A detailed
investigation of this behaviour will be presented in a separate work.
Increasing the particle number to \(2048^3\) further suppresses
discreteness effects and improves the convergence of the inner
density profiles, as discussed in Section~\ref{subsec:halo_density_profiles}. Residual artificial clumping nevertheless remains and can only be fully avoided with phase-space-sheet methods \cite{Hahn_Abel_Kaehler_2013, Sousbie_2016, Hahn_2016, Ondaro_Mallea_2024}.

The CDM halos are identified with the six-dimensional phase-space halo finder \textsc{Rockstar} \cite{Behroozi_2013}, using periodic boundary conditions and the appropriate particle mass, box size, and force-resolution scale for each
run. For the fiducial \(1024^3\)-particle CDM run with \(L=12.5\,h^{-1}{\rm pc}\), we adopt a minimum halo size of 10 particles, a friends-of-friends linking length of 0.28, a FOF fraction of 0.7, and an unbinding threshold of 0.5. From the halo catalogue returned, we selected five halos for detailed analysis in this work. These halos are chosen to be sufficiently well resolved and to exhibit identifiable prompt-cusp formation. Their basic properties, including mass, virial radius, centre position, and bulk velocity, are summarized in Table~\ref{tab:cdm_halo_sample}. These quantities are quoted at the corresponding cusp-formation time, \(a=a_{\rm cusp}\).


\begin{table}
\centering
\caption{Properties of the five CDM halos selected from the $1024^3$ particles cosmological simulations. The masses are given in solar masses, virial radii are given in units of the physical box size \(aL\), centre positions are given in comoving box units \(\mathbf r/(aL)\), and bulk velocities are given in \({\rm cm\,s^{-1}}\). All quantities are measured at the cusp-formation time \(a=a_{\rm cusp}\), listed in Table~\ref{tab:collapse_cusp_merger_properties}. These halos define the sample used for the prompt-cusp and self-similarity analyses in sections~\ref{sec:basic_halo_properties} and~\ref{sec:self_similar_nbody_3D}.}
\label{tab:cdm_halo_sample}
\resizebox{\textwidth}{!}{%
\begin{tabular}{lccccc}
\hline
\textbf{Designation} &
\textbf{Box size} $L$&
\textbf{Mass} &
\textbf{Virial radius} &
\textbf{Centre position} &
\textbf{Centre velocity} \\
&
\(\boldsymbol{[h^{-1}{\rm pc}]}\) &
\(\boldsymbol{[M_\odot]}\) &
\(\boldsymbol{[aL]}\) &
\(\boldsymbol{\mathbf r/(aL)}\) &
\(\boldsymbol{[{\rm cm\,s^{-1}}]}\) \\
\hline
CDM Halo 1 & \(12.5\) & \(1.409\times10^{-6}\) & \(0.022\) & \((0.221,\,0.704,\,0.714)\) & \((-5.609,\,10.720,\,-4.053)\) \\
CDM Halo 2 & \(12.5\) & \(7.996\times10^{-7}\) & \(0.018\) & \((0.917,\,0.123,\,0.717)\) & \((0.894,\,-2.546,\,0.920)\) \\
CDM Halo 3 & \(25\) & \(4.483\times10^{-6}\) & \(0.016\) & \((0.699,\,0.031,\,0.739)\) & \((-7.097,\,-22.578,\,23.958)\) \\
CDM Halo 4 & \(25\) & \(5.746\times10^{-6}\) & \(0.018\) & \((0.547,\,0.098,\,0.077)\) & \((33.132,\,-10.515,\,-51.920)\) \\
CDM Halo 5 & \(25\) & \(9.724\times10^{-6}\) & \(0.021\) & \((0.351,\,0.424,\,0.605)\) & \((40.582,\,-40.348,\,42.497)\) \\
\hline
\end{tabular}%
}
\end{table}

\begin{figure}[tbp]
    \centering
    \includegraphics[width=0.93\textwidth]{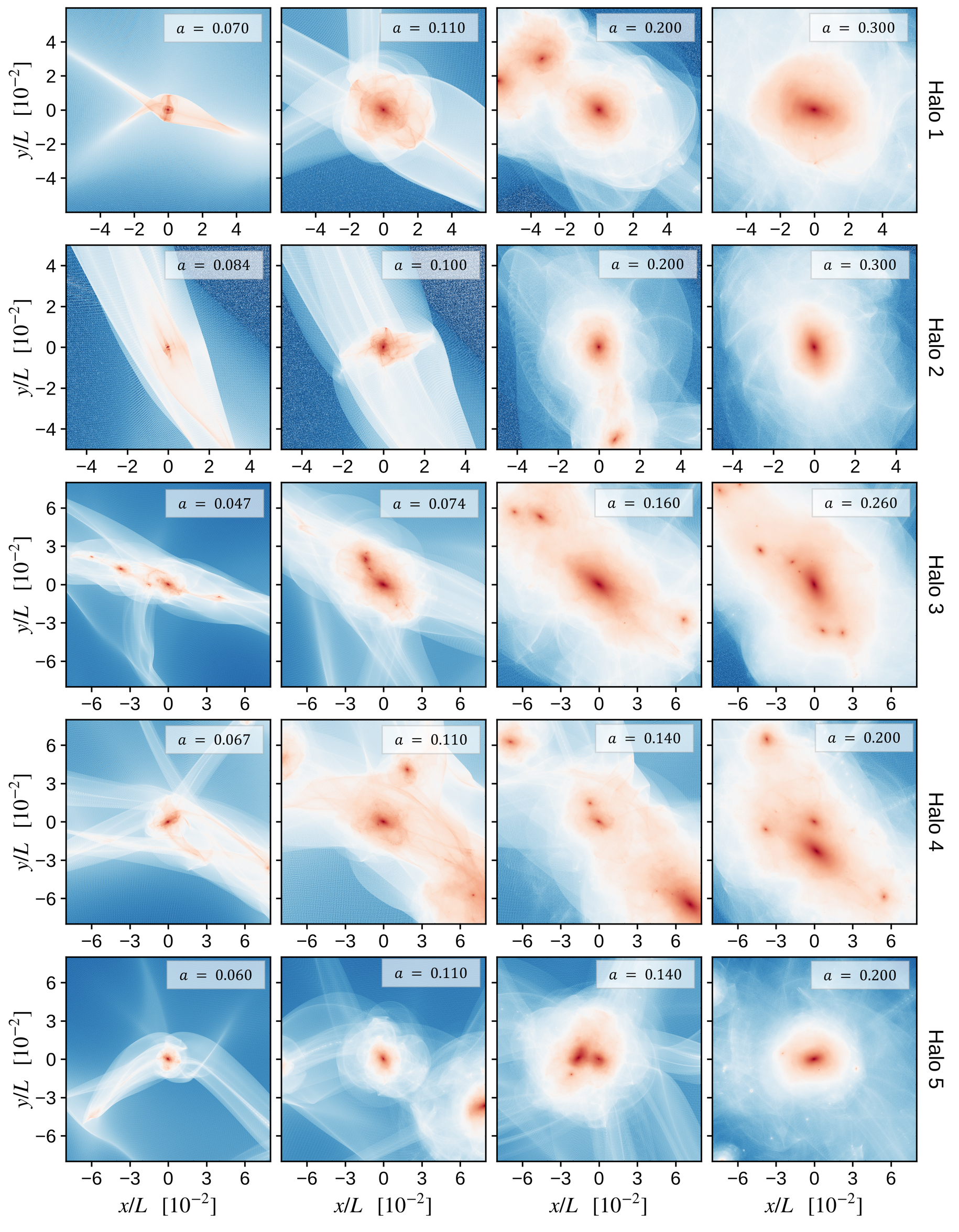}
    \caption{Projected density evolution of the five CDM halos identified with \textsc{Rockstar} from the \(1024^3\)-particle simulations. Each row shows one halo, centred on the \textsc{Rockstar} phase-space centre, and each column corresponds to a different expansion factor. The panels are zoomed in on each halo and show only a small part of the simulation volume displayed in Fig.~\ref{fig:cdm_projected_density_evolution}: a comoving region of half-width \(0.06L\) for halo~1, \(0.05L\) for halo~2, and \(0.08L\) for halos~3--5. They illustrate prompt-cusp formation, subsequent accretion, and possible merger events.}
    \label{fig:cdm_halo_evolution}
\end{figure}

Figure~\ref{fig:cdm_halo_evolution} shows the evolution of the five selected CDM halos. Each row corresponds to one halo, centred on the \textsc{Rockstar} phase-space centre, and the columns show successive evolutionary stages in a fixed comoving region. Collapse begins from smooth peaks in the initial density field. More precisely, as discussed in section~\ref{subsec:particle_trajectories_measurements}, the first shell
crossing occurs along the principal collapse direction associated with the peak of the largest eigenvalue of the deformation tensor. The first column of panels shows each halo shortly after shell crossing with a multistream region forming near the centre, which rapidly evolves into a compact central cusp as shown in the second column. The prompt cusps appear as high-density peaks at the centres of the halos, while the outermost caustic-like boundary, indicated by the white contours, marks the approximate splashback region. Halos~1 and~2 undergo a
relatively extended phase of monolithic growth before their first major mergers near \(a\simeq0.20\), and later merge with each other by \(a=1\). This makes them the cleanest objects in the sample for studying the monolithic growth of microhalos in a cosmological environment and for comparison with the controlled 3SIN simulations. By contrast, Halos~3--5 evolve in a more complex environment, with repeated minor mergers soon after cusp formation; halos~3 and~4 merge at \(a\simeq0.231\), and the remnant subsequently merges into halo~5 by \(a=0.5\). The main evolutionary steps, including the shell-crossing time, cusp-formation time, and first major merger time are summarized in Table~\ref{tab:collapse_cusp_merger_properties}.

\subsection{The controlled 3SIN setup}
\label{subsec:3sin_setup}

The `3SIN' simulations use controlled initial conditions composed of three orthogonal sine-wave perturbations. 
For Lagrangian coordinates $q_i\in[0,L]$, with $i=x,y,z$, the initial displacement using 1LPT \citep{Zeldovich_1970} is written as
\begin{equation}
    \Psi_i(\mathbf q,a_{\rm start})
    =
    \frac{L}{2\pi}\,
    D_+(a_{\rm start})\,
    A_i
    \sin\left(\frac{2\pi q_i}{L}\right),
\end{equation}
with positions and peculiar velocities assigned according to the growing mode,
\begin{equation}
    \mathbf x(\mathbf q,a_{\rm start})
    =
    \mathbf q+\mathbf{\Psi}(\mathbf q,a_{\rm start}),
    \quad
    \mathbf u(\mathbf q,a_{\rm start})
    =
    a_{\rm start}\,\dot{D}_+(a_{\rm start})\,
    \mathbf{\Psi}(\mathbf q,a_{\rm start})/
    D_+(a_{\rm start}),
\end{equation}
where \(D_+(a)\) is the linear growing-mode growth factor
and \(\dot D_+\) denotes its derivative with respect
to physical time. The amplitudes of the three modes, which fix the shell-crossing times along the respective axes, are ordered as $A_x\geq A_y\geq A_z\geq0$ and the shape of the initial perturbation is described by the two ratios $\mathbf{\epsilon} = \left(A_y/A_x, \, A_z / A_x \right)$. This setup provides an idealized controlled model of local collapse around a smooth peak. Near the density maximum, the sine-wave perturbation has the same quadratic structure as a peak of a smooth Gaussian random field \citep{Bardeen_1986}, while the amplitude ratios allow the collapse symmetry to be varied systematically. The high degree of symmetry also makes the system well suited for comparisons with perturbation theory and analytical collapse models \citep{Saga_2018,Saga_2022}. At the same time, the setup remains unrealistic: the only external tidal field is generated by periodic replicas, and mergers are absent, which actually makes it ideal to study the monolothic growth phase of microhalos prior to their subsumption into larger structures(halos) in actual cosmologies.

All 3SIN simulations are initialized at an expansion factor \(a_{\rm start}=5\times10^{-4}\). We consider three classes of perturbations, listed in Table~\ref{tab:nbody_sim_params}: quasi-one-dimensional configurations (Q1D), with \(\boldsymbol{\epsilon}=(1/6,1/8)\); anisotropic configurations (ANI), with \(\boldsymbol{\epsilon}=(3/4,1/2)\); and the symmetric case (SYM), with \(\boldsymbol{\epsilon}=(1,1)\). These cases allow the role of collapse symmetry, transverse motion, and velocity isotropization to be studied in a controlled way. Also, for the 3SIN simulations, the box size and the corresponding mass scale are arbitrary. The dynamics are invariant under a rescaling of these quantities, so the results can be interpreted entirely in box units.

\begin{figure}[tbp]
    \centering
    \includegraphics[width = \textwidth, height=0.85\textheight, keepaspectratio]{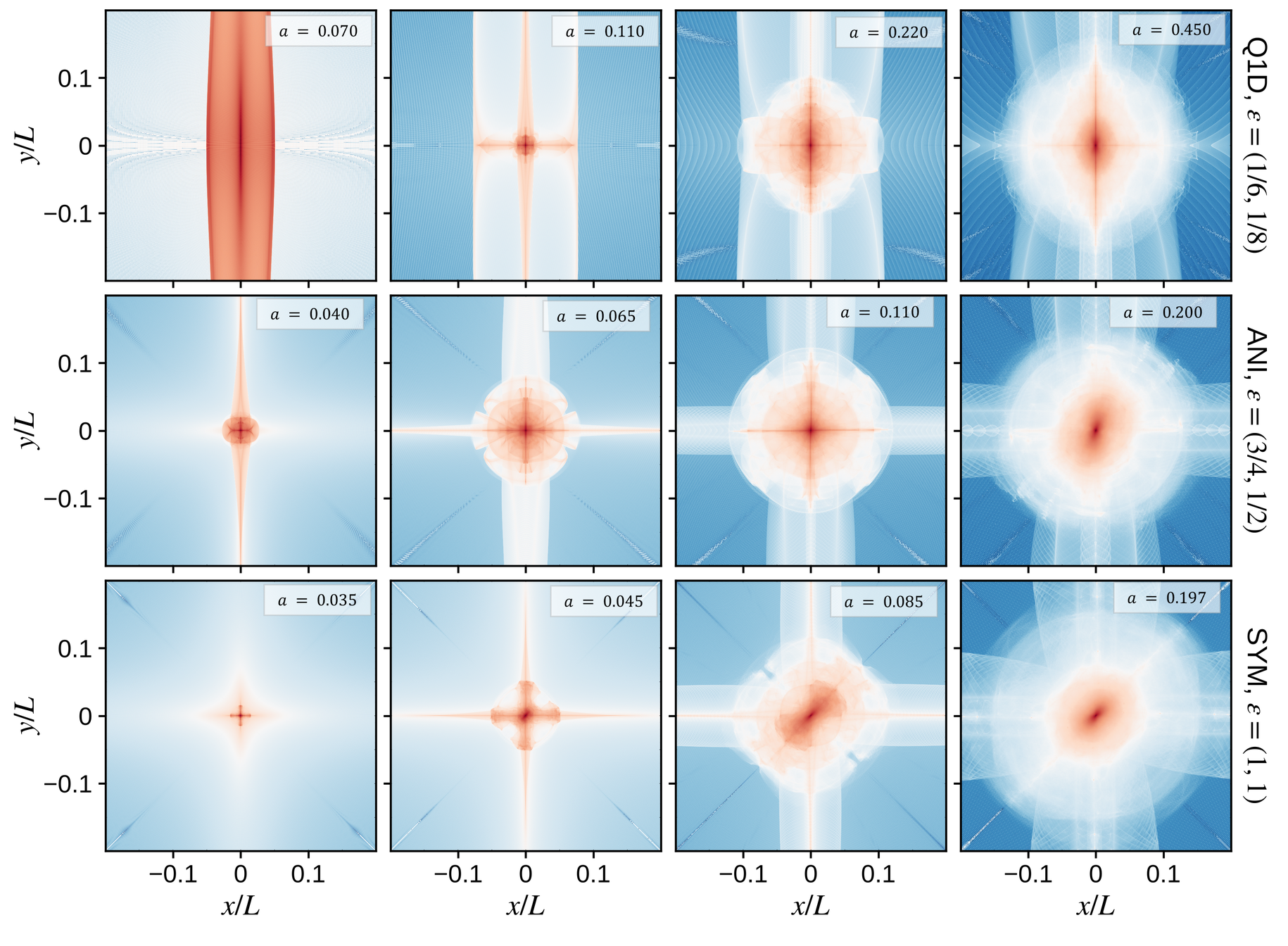}
    \caption{ Projected density evolution in the controlled 3SIN simulations with \(1024^3\) particles. Rows correspond to the quasi-one-dimensional (Q1D), anisotropic (ANI), and symmetric (SYM) configurations, while columns show successive stages of collapse and relaxation, with time increasing from left to right as in Figs.~\ref{fig:cdm_projected_density_evolution} and~\ref{fig:cdm_halo_evolution}. The panels illustrate how the initial symmetry controls the caustic structure and halo morphology.}
    \label{fig:3sin_projected_density_evolution}
\end{figure}

Figure~\ref{fig:3sin_projected_density_evolution} shows projected density maps for representative three-sine-wave simulations. In these controlled runs, a single halo forms at the centre of the computational volume, so the halo centre is fixed by construction. The principal collapse directions are also known from the imposed eigenframe of the sine-wave perturbation: shell crossing occurs first along the \(x\)-axis and subsequently along the \(y\)- and \(z\)-axes in the Q1D and ANI cases, whereas the three crossings occur simultaneously in the SYM case. As a result, the SYM case retains a comparatively regular caustic structure, while the ANI and Q1D cases develop more elongated and intricate multistream morphologies, as seen from the first column of panels. The second column shows that in all three simulations, following relaxation in the multistream region, steep central compact cusps appear along with a cross-shaped caustic pattern. This feature is a consequence of the high symmetry of the imposed initial conditions and is absent from the cosmological CDM halos shown in Fig.~\ref{fig:cdm_halo_evolution}. The same symmetry also makes the collapse highly radial, especially in the most symmetric configuration. Such radially biased systems are known to be susceptible to radial-orbit instability and to the amplification of small non-radial perturbations \citep{Merritt_Aguilar_1985, Palmer_Papaloizou_1987, Halle_2019}. In the SYM case, and to a lesser extent in the ANI case, the cross-shaped pattern is therefore perturbed and eventually destroyed at late times. This behaviour is also visible along the axial and diagonal infall lines, where small deviations from perfectly symmetric trajectories, seeded by particle noise or numerical round-off errors, are gradually amplified by the instabilities. The last two columns show the gradual relaxation of the system and the monolithic growth through accretion, forming more or less spherical halos in all the three cases. The expansion factors associated with their first shell-crossing and cusp formation are listed in Table~\ref{tab:collapse_cusp_merger_properties}.


\section{Measurements of halo profiles from simulations}
\label{sec:basic_halo_properties}

This section summarizes the main structural and dynamical properties of the halos under study. We characterize the simulated halos through their density, pseudo-phase-space-density, and velocity-anisotropy parameter profiles. The analysis primarily uses the \(1024^3\)-particle simulations, with a coarse-mesh resolution of \(n_g=128\) for the \(L=12.5\,h^{-1}\mathrm{pc}\) CDM runs and the controlled 3SIN runs. These simulations also provide the high-cadence particle trajectories used for the self-similar analysis in Section~\ref{sec:self_similar_nbody_3D}. 
Where available, the corresponding \(2048^3\)-particle simulations are included to assess the numerical convergence of the radial profiles, particularly the extension of the prompt cusp toward smaller resolved radii.


\begin{table}
\centering
\caption{Shell-crossing epoch \(a_{\rm sc}\), cusp-formation epoch \(a_{\rm cusp}\), cusp radius \(r_{\rm cusp}\), first major merger epoch \(a_{\rm merger}\), and logarithmic density slope in the cusp region, defined by \(\rho\propto r^{-\alpha_{\rm cusp}}\), for the CDM and 3SIN halos measured from the \(1024^3\)-particle simulations. All epochs are expressed as expansion factors and are estimated from the nearest available snapshots, except for the 3SIN shell-crossing epochs, which are measured more accurately from the corresponding Vlasov simulations of
Saga et al.~\cite{Saga_2022}. The cusp radius is identified visually from the plateau in the scaled comoving density profiles; see, for example, Fig.~\ref{fig:density_profiles_halo_1_2}. The cusp slopes are measured by fitting a power law to the over the resolved prompt-cusp region. 
The 3SIN halos do not undergo mergers.}
\label{tab:collapse_cusp_merger_properties}
\resizebox{\textwidth}{!}{%
\begin{tabular}{lcccccc}
\hline
\textbf{Designation} &
\(\boldsymbol{a_{\rm sc}}\) &
\(\boldsymbol{a_{\rm cusp}}\) &
\(\boldsymbol{r_{\rm cusp}/(aL)}\) &
\(\boldsymbol{\alpha_{\rm cusp}\,(a<a_{\rm merger})}\) &
\(\boldsymbol{a_{\rm merger}}\) &
\(\boldsymbol{\alpha_{\rm cusp}\,(a>a_{\rm merger})}\) \\
\hline
\multicolumn{7}{c}{\textbf{Cosmological CDM halos}} \\
\hline
CDM Halo 1 & \(0.070\) & \(0.084\) & \(0.02\) & \([1.49,\,1.61]\) & \(0.200\) & \([1.37,\,1.39]\) \\
CDM Halo 2 & \(0.070\) & \(0.100\) & \(0.01\) & \([1.46,\,1.61]\) & \(0.200\) & \([1.37,\,1.40]\) \\
CDM Halo 3 & \(0.040\) & \(0.040\) & \(0.01\) & \([1.44,\,1.53]\) & \(0.050\) & \([1.18,\,1.31]\) \\
CDM Halo 4 & \(0.040\) & \(0.067\) & \(0.02\) & \([1.51,\,1.54]\) & \(0.231\) & \(1.29\) \\
CDM Halo 5 & \(0.040\) & \(0.067\) & \(0.02\) & \([1.47,\,1.56]\) & \(0.140\) & \([1.30,\,1.34]\) \\
\hline
\multicolumn{7}{c}{\textbf{Controlled 3SIN halos}} \\
\hline
3SIN Q1D & \(0.03832\) & \(0.110\) & \(0.030\) & \([1.48,\,1.55]\) & -- & -- \\
3SIN ANI & \(0.02919\) & \(0.040\) & \(0.030\) & \([1.41,\,1.57]\) & -- & -- \\
3SIN SYM & \(0.03155\) & \(0.040\) & \(0.030\) & \([1.60,\,1.65]\) & -- & -- \\
\hline
\end{tabular}%
}
\end{table}

\subsection{Density profiles}
\label{subsec:halo_density_profiles}

\begin{figure}[tbp]
\centering
\includegraphics[width=\linewidth]{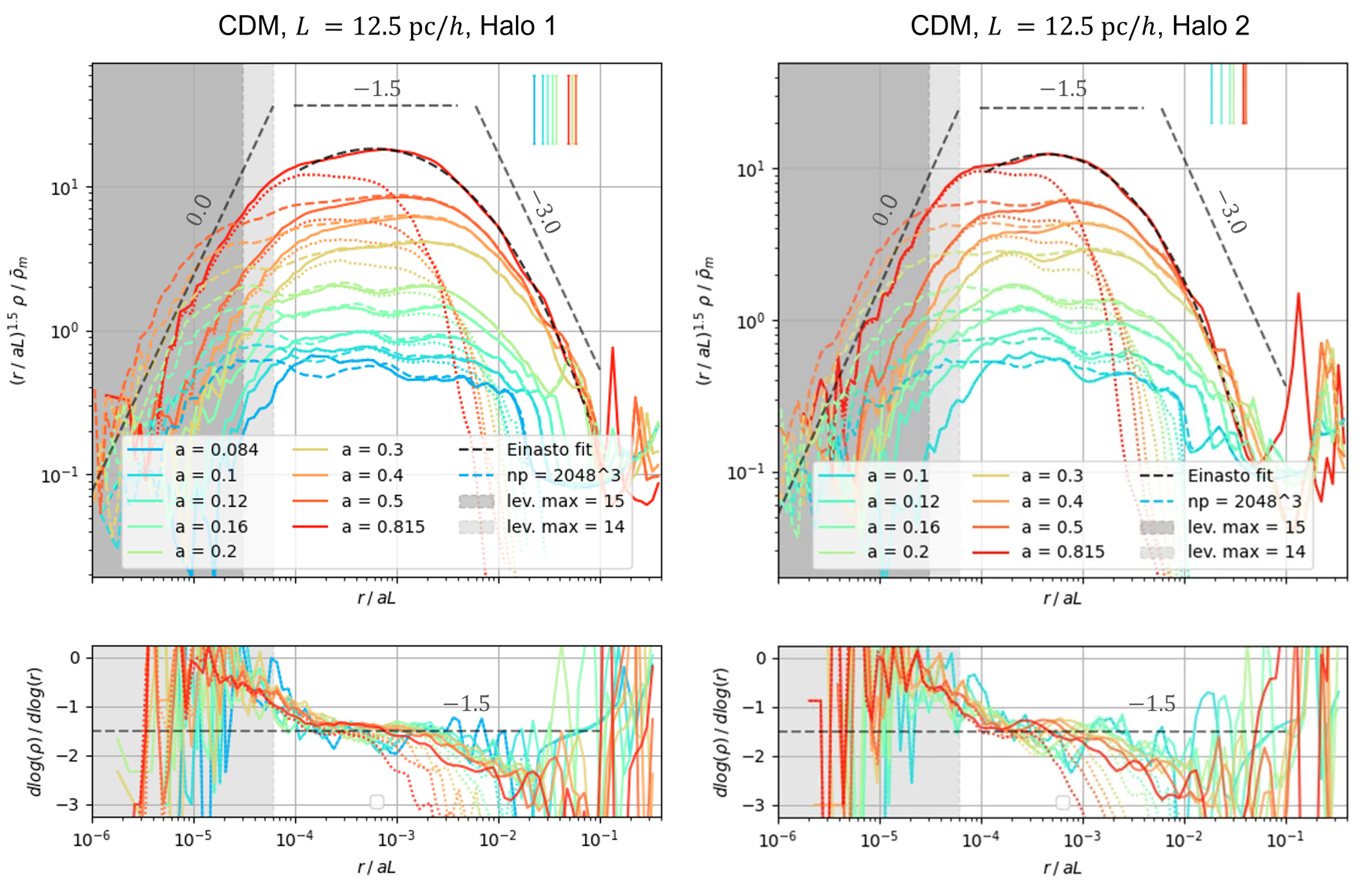}
\caption{
Scaled comoving density profiles of CDM halos~1 and~2, comparing the \(1024^3\)- and \(2048^3\)-particle simulations. In the upper panels, the density contrast, \(\rho/\bar{\rho}\), is multiplied by \(r^{1.5}\) in order to highlight deviations from the expected prompt-cusp scaling, while the lower panels show the corresponding logarithmic density slopes. The radial coordinate is given in comoving box units. Profiles are shown from blue to red in order of increasing expansion factor. Solid and dashed coloured curves correspond to the \(1024^3\) and \(2048^3\) simulations, respectively, while dotted curves show the initially selected cusp-particle population. The grey shaded regions indicate the finest comoving AMR cell scales, and grey dashed lines show reference density slopes. Black dashed curves represent Einasto fits to the final available snapshots. Coloured vertical lines mark the virial radii.
}
\label{fig:density_profiles_halo_1_2}
\end{figure}

The density profiles provide the primary diagnostic of prompt-cusp formation and subsequent halo evolution. We measure spherically averaged density profiles in radial bins centred on the \textsc{Rockstar} phase-space centres for the CDM halos and on the fixed box centres for the 3SIN halos. The corresponding cusp radii and logarithmic slopes, before
and after major mergers, are summarized in
Table~\ref{tab:collapse_cusp_merger_properties}. Figure~\ref{fig:density_profiles_halo_1_2} compares the scaled
comoving density profiles of CDM halos~1 and~2 from the
\(1024^3\)- and \(2048^3\)-particle simulations. Three radial
regimes can be identified: an unresolved central region, the
prompt cusp, and the outer halo with a running density slope.

\begin{figure}[tbp]
    \centering
    \includegraphics[width=\linewidth
    ]{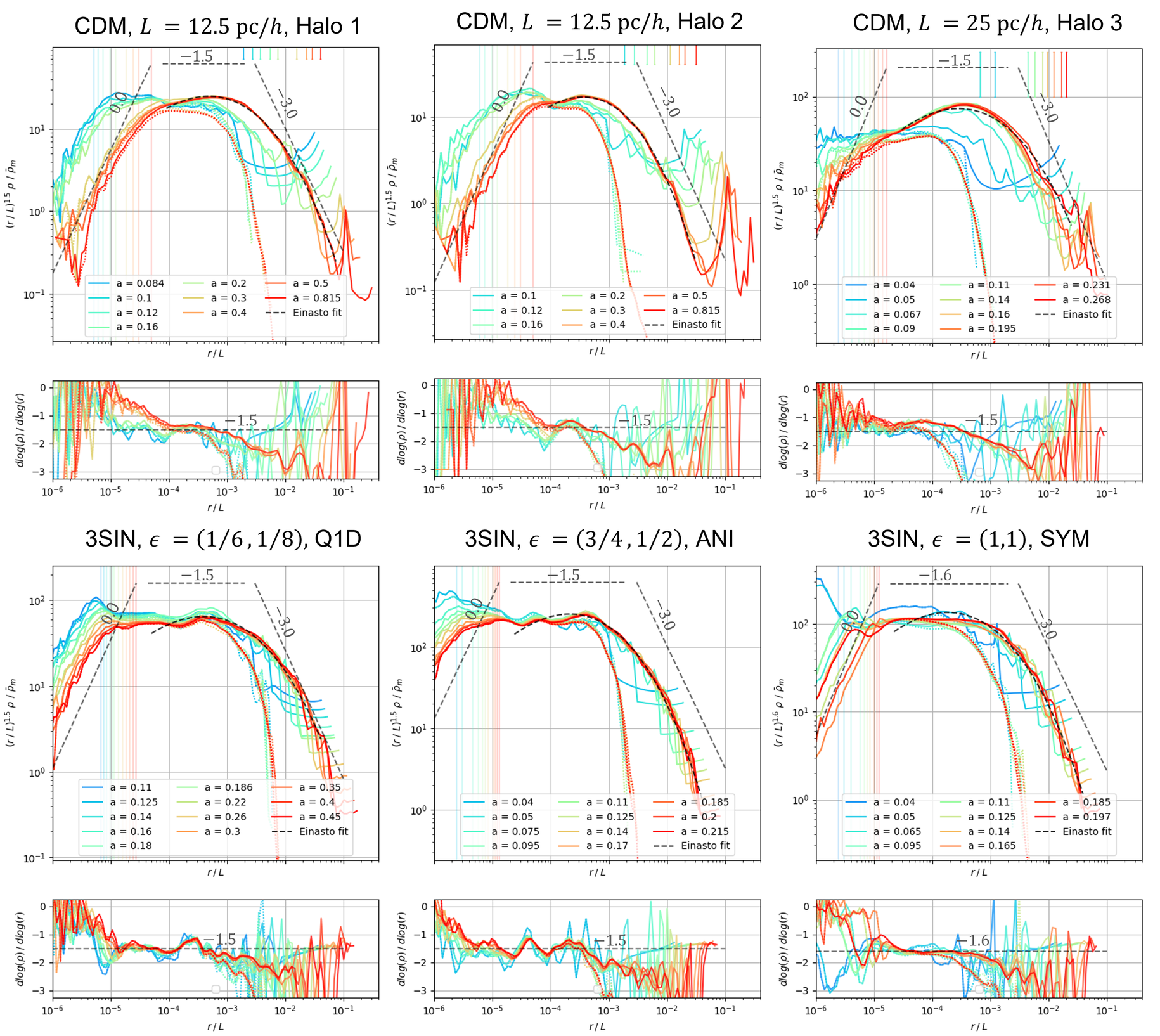}
    \caption{
    Scaled physical density profiles of CDM halos~1--3 (top row) and of the controlled 3SIN halos (bottom row), measured from the \(1024^3\)-particle simulations. For each halo, the main panel shows the density multiplied by \(r^{1.5}\) (\(r^{1.6}\) for the 3SIN SYM halo), and the smaller panel below it shows the corresponding logarithmic slope, \({\rm d}\log\rho/{\rm d}\log r\). Solid curves show the total density, while dotted curves show the contribution of the cusp particles, selected within \(r_{\rm cusp}\) at \(a=a_{\rm cusp}\). colors indicate expansion factors, increasing from blue to red. The radial coordinate is given in physical units. The pale coloured vertical lines at small radii mark the physical scales corresponding to the maximum refinement level at different times, \(\Delta r_{\rm min}=2^{-\ell_{\rm max}}aL\), and the short coloured vertical lines at the top of the CDM panels mark the virial radii. Grey dashed lines show reference slopes, and black dashed curves represent Einasto fits to the final available snapshots.
    }
    \label{fig:density_profiles_all_halos}
\end{figure}

The innermost region exhibits an unresolved cored profile, typically
within the finest AMR cell scale, depending on the extent of particle sampling in the central region. Outside this unresolved region, the agreement between the \(1024^3\)- and \(2048^3\)-particle simulations supports the numerical convergence of the density profiles over their overlapping radial range. The \(1024^3\)-particle simulations resolve the halo profiles down to approximately \(10^{-3}\)--\(10^{-2}\,r_{\rm vir}\),
depending on the halo and epoch, while the \(2048^3\)-particle
simulations extend the prompt-cusp scaling toward smaller radii,
approximately \(10^{-4}\)--\(10^{-3}\,r_{\rm vir}\).
This improvement results from both increased particle sampling,
which reduces discreteness-driven fluctuations and artificial
fragmentation, allowing the density profiles to approach the finest AMR cell scale more closely and the additional AMR refinement level, which improves spatial resolution, particularly at late times. A more detailed
investigation of these numerical effects on resolution of halo profile will be presented in a separate work.

The second region corresponds to the prompt cusp. At early times, shown in blue, a steep inner profile appears soon after collapse and subsequent relaxation. During monolithic growth, the measured logarithmic cusp slopes
range from \(-1.61\) to \(-1.44\) across the five CDM halos,
consistent with the characteristic \(\rho\propto r^{-3/2}\)
scaling, and remain approximately stable despite continued
accretion. Following major mergers, the fitted slopes become
shallower, ranging from \(-1.40\) to \(-1.18\), as summarized
in Table~\ref{tab:collapse_cusp_merger_properties}.
This behaviour is further illustrated by comparing the total
density profiles with the dotted curves, which show the
contribution from particles initially selected within a radius
\(r_{\rm cusp}\) at epoch \(a=a_{\rm cusp}\).
The cusp-particle profiles retain a slope close to \(-1.5\) over most of the subsequent evolution, demonstrating the survival of the original prompt cusp.


The third region is the outer halo. In this region, the profile develops a running slope rather than a single power law. This behaviour reflects the limited mass reservoir associated with the initial peak: as the turnaround radius approaches the outer scale of that peak, smooth accretion onto the same halo progressively declines. At later times, continued accretion and mergers modify the outer profile and drive the full halo toward a smoother NFW- or Einasto-like form, with an outer fall-off approaching \(\rho \propto r^{-3}\). This trend is illustrated by the Einasto fits to the final available snapshots.

Figure~\ref{fig:density_profiles_all_halos} shows the physical density profiles of CDM halos~1--3 and of the 3SIN halos as functions of physical distance from the halo centre. In these profiles, the prompt cusp maintains an approximately fixed physical scale once formed, as indicated by the dotted curves for the selected cusp-particle populations. The main exception is CDM halo~5 (not shown), which merges into a larger halo. In this case, the cusp population is significantly displaced in the final profile, suggesting that it relaxes into the larger halo at a larger radial scale rather than becoming the central cusp of the new system. The 3SIN halos provide a particularly clean comparison because they evolve without mergers and can be regarded as controlled analogues of the monolithic growth phase of CDM halos before their first major mergers. Their density profiles are dominated by the cusp in the inner region. At early and intermediate times, this structure might therefore more naturally be compared with the cusp--NFW profile proposed in ref.~\citep{Delos_2025_CuspHalo} than with an Einasto fit. Finally, the cusp slope appears to depend weakly on the symmetry of the initial conditions. The SYM case is slightly steeper, with a slope closer to \(-1.6\), while the Q1D, ANI, and CDM halos are closer to the canonical \(-1.5\) prompt-cusp slope.

\subsection{Pseudo-phase-space density and anisotropy profiles}
\label{subsec:ppsd_beta_profiles}

\begin{figure}[tbp]
\centering
\includegraphics[width=\linewidth]{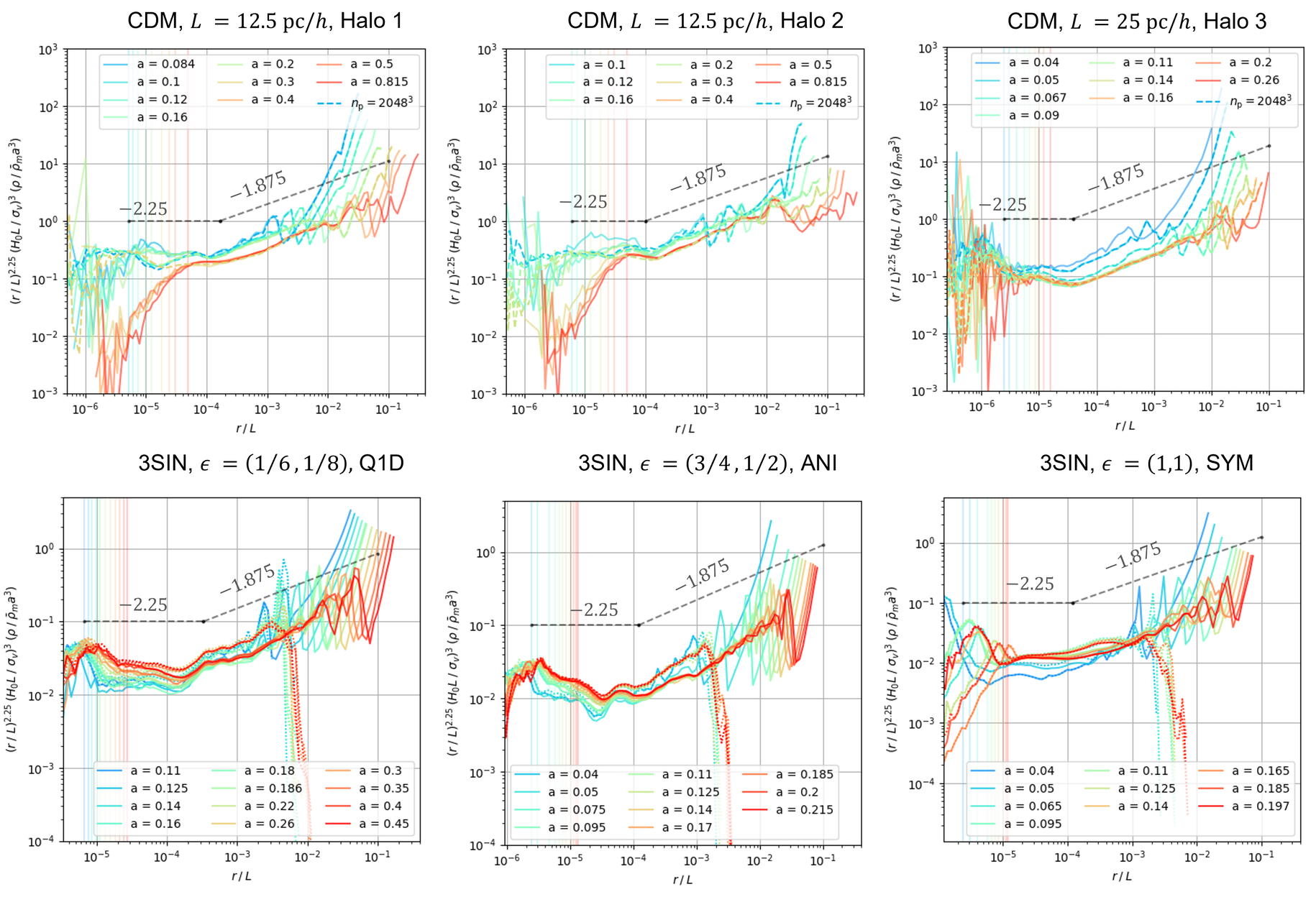}
\caption{
Pseudo-phase-space density profiles of the simulated halos, scaled by \(r^{2.25}\) in order to highlight deviations from the expected prompt-cusp scaling. The top row shows the CDM halos, while the bottom row shows the controlled 3SIN halos. The curves follow the same conventions as in Fig.~\ref{fig:density_profiles_halo_1_2}, except that the radial coordinate is given in physical units: colors indicate expansion factors, increasing from blue to red; solid and dashed coloured curves correspond to the \(1024^3\)- and \(2048^3\)-particle simulations, respectively; and dotted curves show the cusp-particle population. The dotted curves are shown only for the 3SIN halos and are omitted from the CDM panels for clarity. Coloured vertical lines mark the finest AMR cell scales at different times, and black dashed lines show the reference slopes \(-2.25\) and \(-1.875\).
}
\label{fig:ppsd_profiles}
\end{figure}

\begin{figure}[tbp]
\centering
\includegraphics[width=\linewidth]{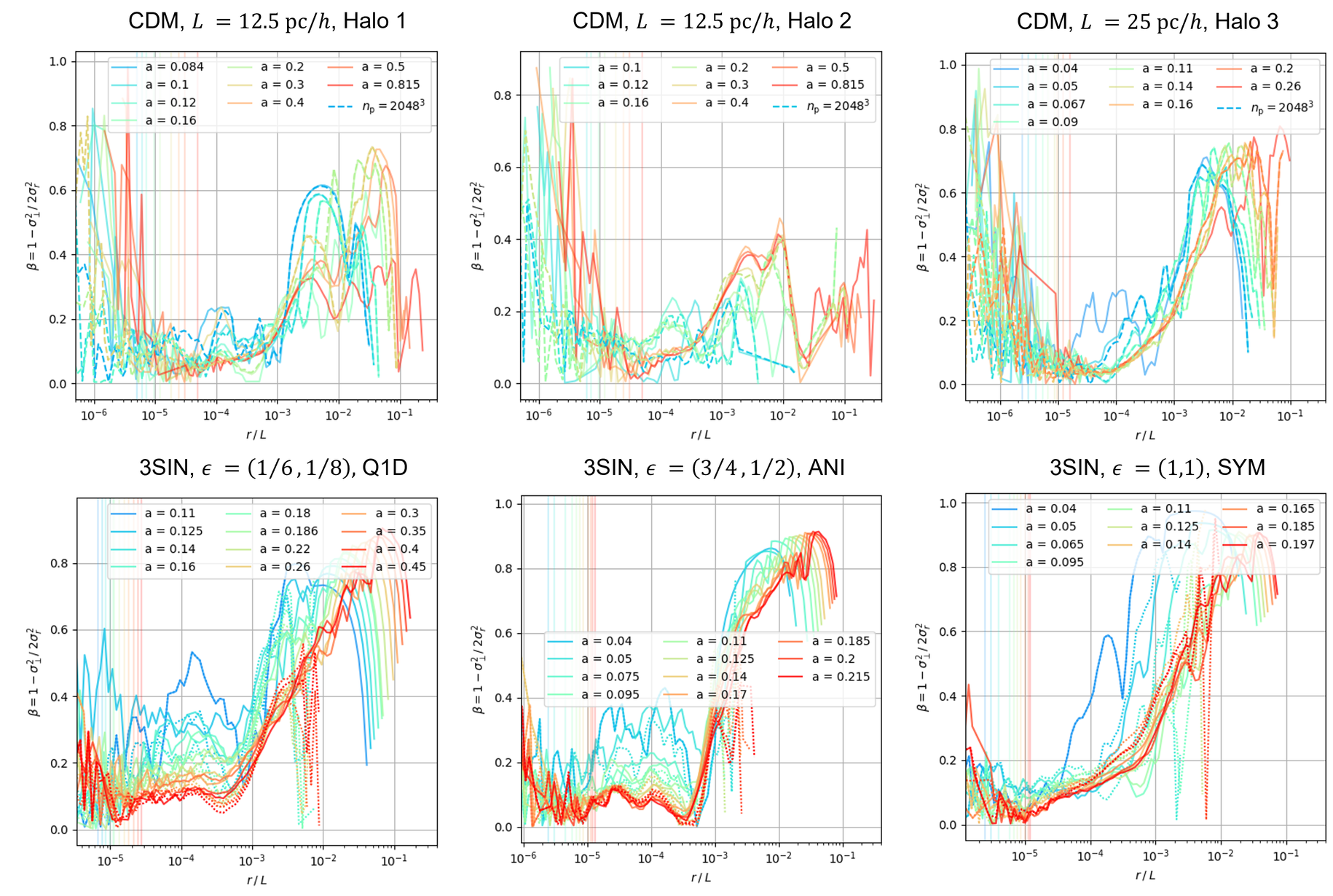}
\caption{
Velocity-anisotropy profiles of the simulated halos. The top row shows the CDM halos, while the bottom row shows the controlled 3SIN halos. The profiles quantify the transition from radially biased infall in the outer halo to a more isotropic velocity distribution in the relaxed inner region. As in Fig.~\ref{fig:ppsd_profiles}, solid and dashed curves correspond to the \(1024^3\)- and \(2048^3\)-particle simulations, respectively, and dotted curves show the cusp-particle population, which is omitted from the CDM panels for clarity. Coloured vertical lines mark the finest AMR cell scales at different times.
}
\label{fig:beta_profiles}
\end{figure}

The pseudo-phase-space density and velocity-anisotropy profiles provide additional diagnostics of halo relaxation. The pseudo-phase-space density is defined as
\begin{equation}
    Q(r)
    =
    \frac{\rho(r)}{\sigma^3(r)},
\end{equation}
where \(\sigma(r)\) is the total velocity dispersion. The pseudo-phase-space density profiles are shown in Fig.~\ref{fig:ppsd_profiles}. They exhibit an approximate double-power-law behaviour, indicated by the dashed black lines. This structure is visible over a range of dynamical stages, even in the early violent-relaxation and the intermediate monolithic-growth phases, although merger events can somewhat perturb the profiles. The outer logarithmic slope is close to \(-1.875\), in agreement with the prediction of Bertschinger's self-similar secondary-infall solution and with previous measurements in simulated CDM halos \citep{Bertschinger_1985,Taylor_Navarro_2001,Navarro_2010,Ludlow_2010,Colombi_2021}. The inner profile is steeper, with a slope close to \(-2.25\), as previously reported for the early collapse of microhalos near the free-streaming scale \citep{Ishiyama2010}. This value is also consistent with a simple self-similar scaling assuming spherical symmetry where both the density and pseudo-phase-space density profiles can be written as power laws, $\rho(r)\propto r^{-\alpha}$ and $Q(r)\propto r^{-\alpha_Q}$. Their slopes obey the relation $
    \alpha_Q
    =
    (6-\alpha)/2$ \citep{Vogelsberger_2011}. Thus, a prompt-cusp slope \(\alpha_{\rm cusp}\simeq1.5\) corresponds to $
    \alpha_Q\simeq2.25$,
consistent with the inner scaling measured in the simulations.

The velocity-anisotropy parameter is defined as
\begin{equation}
    \beta(r)
    =
    1
    -
    \frac{\sigma_t^2(r)}
    {2\sigma_r^2(r)} ,
\end{equation}
where \(\sigma_r\) and \(\sigma_t\) are the radial and total transverse velocity dispersions, respectively. The anisotropy profiles in Fig.~\ref{fig:beta_profiles} show strongly radial motions in the outer halo,
with \(\beta \approx 0.4 - 1.0\), while the inner halo typically has \(0\lesssim\beta\lesssim0.2\), indicating substantial but incomplete velocity isotropization following relaxation. This isotropization is produced by a combination of anisotropic collapse, transverse motion, and radial-orbit instability. This intermediate orbital structure is important for interpreting how self-similar particle orbits combine to shape the total density profile, as discussed in section~\ref{sec:reconstruct_density_self_similar}.


\section{Self-similarity in halo dynamics}
\label{sec:self_similar_nbody_3D}

Prompt-cusp formation marks only the earliest post-collapse stage of nonlinear multistream dynamics in microhalo evolution. The cuspy halos continue to grow through smooth accretion and, in cosmological environments, through tidal interactions and mergers, progressively evolving toward an NFW- or Einasto-like form \cite{Navarro_Frenk_White_1997, Navarro_2010, Angulo2017, Colombi_2021, Delos_White_2023_MNRAS}. During this evolution, multistreaming builds up velocity dispersion in the inner halo as opposed to the radial infall in the outer regions. Further, radial-orbital instabilities can redistribute particle trajectories and contribute to the velocity isotropization \cite{Merritt_Aguilar_1985,Palmer_Papaloizou_1987}. The late-time profile is therefore shaped by the combined effects of phase-space mixing, velocity isotropization, accretion, and merger activity.

Despite this complexity, measurements of bulk halo properties reveal remarkably universal scaling behaviour. As shown in Section~\ref{sec:basic_halo_properties}, the inner density profiles
remain close to the prompt-cusp form \(\rho\propto r^{-3/2}\), while the
pseudo-phase-space-density profiles show two approximate power-law regimes. The inner branch follows \(Q(r)\propto r^{-2.25}\) corresponding to the prompt cusp \cite{Vogelsberger_2011, Ishiyama2010}, whereas the outer branch is closer to the secondary-infall scaling, \(Q(r)\propto r^{-1.875}\) \cite{Bertschinger_1985, Taylor_Navarro_2001,
Navarro_2010, Ludlow_2010, Colombi_2021}. These bulk halo properties suggest the emergence of self-similar behaviour in the trajectories of individual particles deep inside the nonlinear multistream regime. This idea is further motivated by our previous study of two-dimensional CDM halos in Vlasov simulations \cite{Parichha_2025}, where we showed that particle trajectories approach self-similar scaling after relaxation and the inner density slope agreed with the Fillmore--Goldreich prediction \cite{Fillmore_1984} assuming purely radial orbits, with deviations in the outer halo profile affected by the limited supply of late-infalling matter. It is therefore natural to ask whether similar ideas remain useful in three dimensions, where angular momentum, anisotropic collapse, transverse motion, tidal forces, and mergers all affect the orbital structure.

In this section, we test for self-similar dynamics by measuring particle trajectories in monolithically growing dark matter halos. We examine the scaling of their apoapsis amplitudes and orbital frequencies with initial Lagrangian position, and use these scalings to interpret the measured density profiles. In particular, we focus on the two important near-universal features of halo profiles - the emergence and persistence of the prompt cusp and the eventual transition toward a running, NFW-like profile.

\subsection{Particle trajectories from simulation measurements}
\label{subsec:particle_trajectories_measurements}

We analyzehigh-cadence particle trajectories from the
fiducial \(1024^3\)-particle simulations. A regular
\(64^3\) Lagrangian subset is tracked throughout the
evolution, with particle positions and velocities stored
at approximately \(1.5\times10^4\) output times within the simulated time interval. This sampling resolves individual orbital oscillations,
which cannot be followed in the lower-cadence full
simulation snapshots.



For each particle, the physical radial distance and the velocity relative to the halo center are
\begin{equation}
    r(t)
    =
    a(t)\,
    \left|
    \mathbf{x}_{\rm p}(t)-\mathbf{x}_{\rm c}(t)
    \right|
    \qquad
    \mathbf{u}_{\rm rel}(t)
    =
    \mathbf{u}_{\rm p}(t)-\mathbf{u}_{\rm c}(t),
\end{equation}
where \(\mathbf{x}_{\rm p}\) is the comoving particle position, \(\mathbf{u}=a\dot{\mathbf{x}}\) denotes the peculiar velocity and \( (\mathbf{x}_{\rm c}, \mathbf{u}_c )\) are the comoving position and velocity of the adopted halo center. Periodic wrapping is removed before the distance is computed. These definitions are meant to isolate the bound orbital motion from the bulk motion of the halo through the simulation volume. In the 3SIN simulations, the halo centre and the reference axes are fixed by construction: the collapse occurs at the box centre and the Cartesian axes coincide with the principal directions of the imposed sine-wave perturbations. The particle trajectories can therefore be analysed directly in the simulation box frame. 
In the cosmological CDM simulations, the halo centers used for
bulk-property measurements are determined with \textsc{Rockstar}
from the full simulation snapshots. However, these snapshots
are too sparsely sampled in time for the particle-orbit analysis.
Applying \textsc{Rockstar} to every high-cadence output would
be computationally expensive, while determining the center
from the tracked \(64^3\)-particle subset would be less reliable
due to its limited particle sampling. We therefore adopt a
Lagrangian approach, identifying a candidate halo center from
the peak of the smallest eigenvalue of the initial deformation
tensor and following the associated particle throughout the
evolution. This provides a consistent and readily available
reference center at all high-cadence output times. The deformation tensor is defined as:
\begin{equation}
    \label{eq:d_ij}
    d_{ij}(\mathbf{q}, t) = - \frac{\partial \Psi_i}{\partial q_j},
    \qquad
    \mathbf{x}(\mathbf{q},t) = \mathbf{q} + \mathbf{\Psi}(\mathbf{q},t).
\end{equation}
The halo centre is associated with the \(\gamma\)-eigenvalue peak of this field, and the eigenvectors at the peak define the orthonormal frame $\left(
    \hat{\mathbf n}^{\alpha},
    \hat{\mathbf n}^{\beta},
    \hat{\mathbf n}^{\gamma}
    \right)$,
ordered according to the corresponding eigenvalues $\alpha > \beta > \gamma$. This construction relies on the Zel'dovich approximation to identify the initial collapse directions, and could in principle be improved by using higher-order Lagrangian perturbation theory. It also assumes that the initially defined dynamical center and the eigenframe remain useful tracers of the halo centre all throughout. In the fully nonlinear multistream regime, this assumption is no longer accurate. Vorticity can make the local deformation or velocity-gradient tensor non-symmetric, so that its eigenvectors need not remain orthogonal. In addition, non-diagonalizable points may arise in the nonlinear displacement field. Nevertheless, the initial eigenframe provides a well-defined and reproducible coordinate system for comparing particle trajectories across different halos. We choose the \(\gamma\)-eigenvalue peak because it corresponds to the point about which the last collapsing axis undergoes shell crossing. As shown in Appendix fig.~\ref{fig:Halo_3_eigval_structure}, the associated eigenvectors are closely related to the early folding of the CDM phase-space sheet and to the principal shell-crossing directions with the eigenvalue peak effectively tracing the halo centre from \textsc{Rockstar}. We thus adopt this eigenframe to measure the particle dynamics in CDM halos.

\begin{figure}[tbp]
\centering
\includegraphics[width=\linewidth]{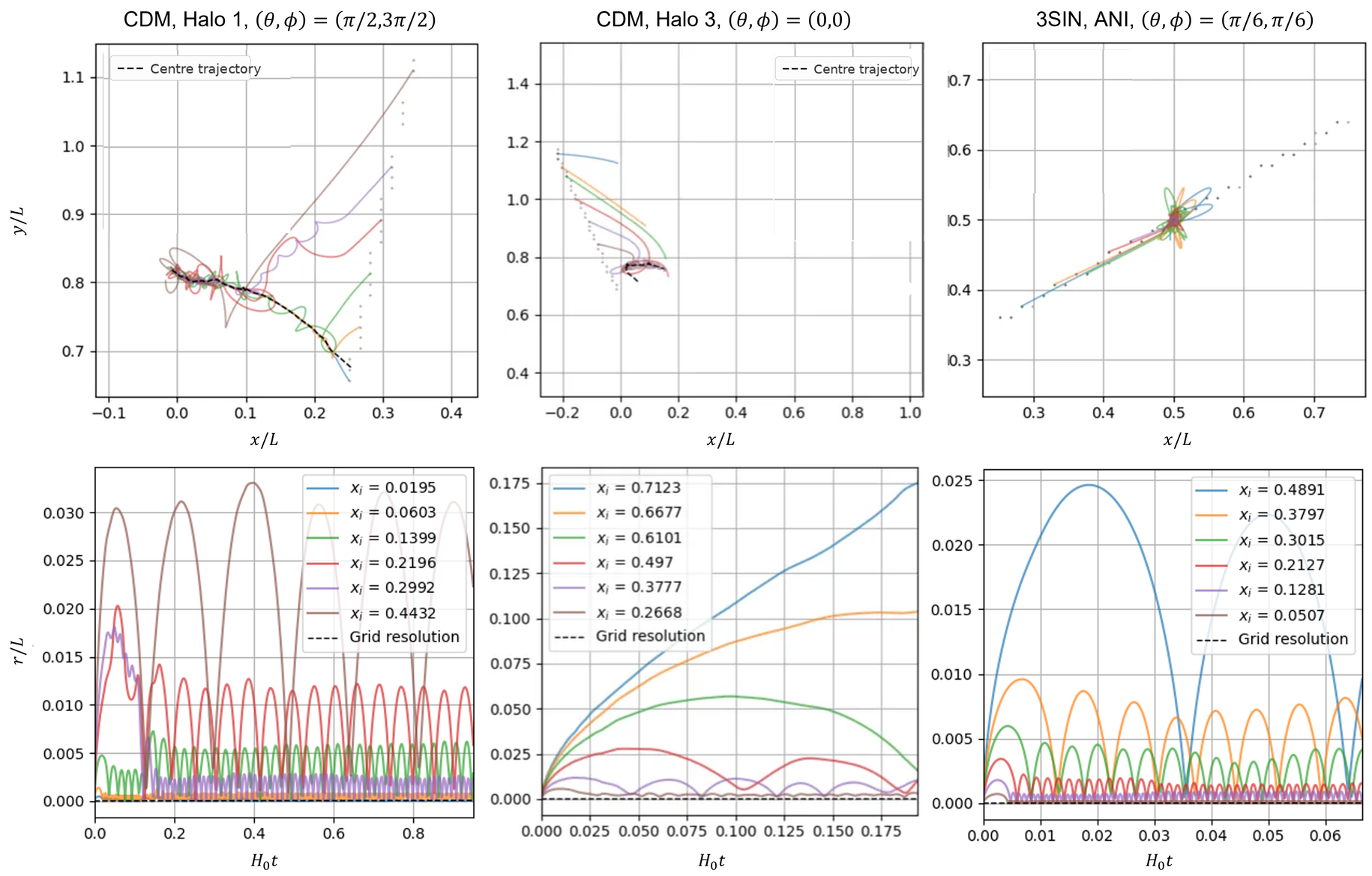}
\caption{
Particle trajectories selected along representative Lagrangian lines. The top row shows the trajectories in comoving simulation coordinates, while the bottom row shows the corresponding physical radial distance from the halo center as a function of physical time. The three columns correspond to CDM halo~1, CDM halo~3, and the 3SIN ANI halo from the $1024^3$ particles simulations. In each case, coloured curves show particles initially selected along a Lagrangian line (shown in light grey scattered points), and the trajectory of the central particle associated with the eigenpeak is also shown. For the CDM halos, the line is defined in the initial eigenframe
\((\hat{\mathbf n}^{\alpha},\hat{\mathbf n}^{\beta},\hat{\mathbf n}^{\gamma})\), whereas for the 3SIN halo it is defined in the Cartesian frame set by the imposed sine-wave perturbations. The lower panels show the repeated apoapsis passages and eventual relaxation. Not all CDM particles along a given Lagrangian line collapse into the final halo, as seen from the particle corresponding to the blue curve in the middle panel.
}
\label{fig:part_traj_ss_3D}
\end{figure}

We analyzethe radial trajectories \(r(t)\) of particles selected from the high-cadence \(64^3\) subset near each halo's Lagrangian center. Their initial distances \(q\) and directions \((\theta,\phi)\) are measured in the Cartesian frame for 3SIN and the initial eigenframe for CDM, allowing us to probe the directional dependence of orbital properties on the initial anisotropy. Figure~\ref{fig:part_traj_ss_3D} shows that particles
develop significant transverse motion after collapse, especially
in the CDM halos, while their radial trajectories exhibit
successive oscillations. The initially irregular apoapsis
passages, associated with violent relaxation, gradually
stabilize as the halo potential evolves more slowly. Although the \(r\)-\(t\) projection does not resolve transverse motion, it provides a convenient basis for extending the self-similar trajectory analysis developed in two dimensions \cite{Parichha_2025}.


\subsubsection*{Amplitude and frequency of particle trajectories}

We extract apoapsis radii \(r_{\rm a}\), periapsis radii \(r_{\rm p}\), and orbital frequencies \(\nu\) from the high-cadence radial trajectories. Successive local maxima and minima define apoapses and periapses, respectively, with each interval between consecutive extrema counted as half an oscillation. The orbital frequency is the inverse of this period. Apoapsis radii are expressed in physical box units and frequencies in Hubble units. The adopted halo center is approximated by a nearby particle whose residual oscillations introduce small high-frequency fluctuations in \(r(t)\). These are suppressed by mild temporal smoothing over at most \(5\%\) of an orbital period (typically \(\simeq 200\) time steps), followed by an extrema-detection criterion requiring a prominence of at least \(2.5\%\) of the largest apoapsis radius. 

\begin{figure}[tbp]
\centering
\includegraphics[width=\linewidth]{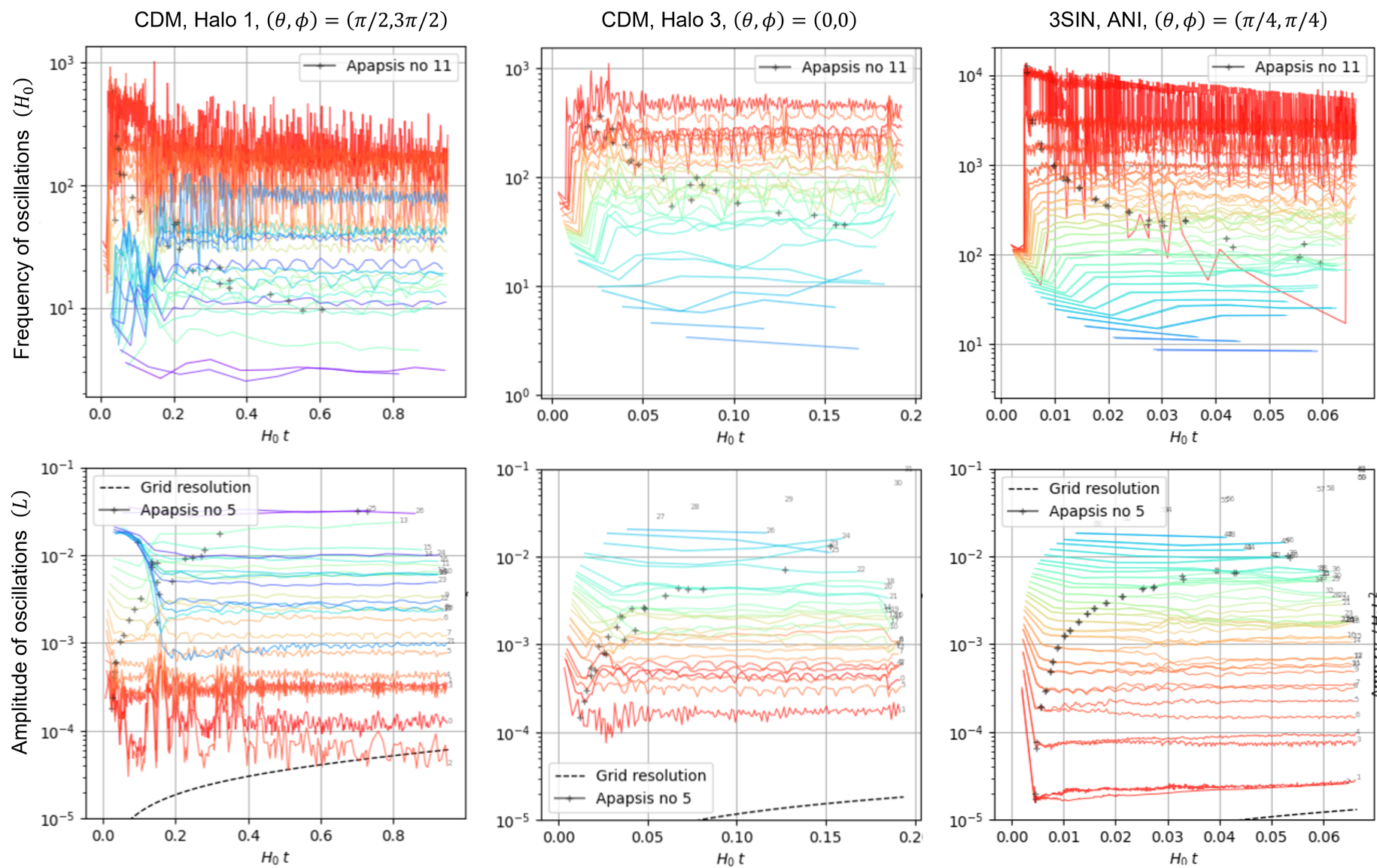}
\caption{
Time evolution of the orbital frequency (upper panels) and
apoapsis amplitude (lower panels) of particles selected along
representative Lagrangian lines. The three columns correspond
to CDM halo~1, CDM halo~3, and the 3SIN ANI halo.
Curves are colored from red to blue with increasing Lagrangian
distance from the center. Grey crosses mark the 11th and 5th
apoapsis passages in the upper and lower panels, respectively,
while small grey numbers identify individual particle trajectories.
Numbers without an accompanying curve correspond to outer particles
that undergo at most one apoapsis passage before the end of the
simulation, so that no time evolution can be drawn.
The dashed black curves indicate the spatial resolution
corresponding to the maximum AMR refinement level.
}
\label{fig:amp_freq_trends}
\end{figure}

Figure~\ref{fig:amp_freq_trends} shows the evolution of the apoapsis amplitudes and frequencies of particle trajectories selected from representative CDM and 3SIN halos. Both quantities vary rapidly during the first passages after shell crossing, when the potential is still evolving in the violent-relaxation phase. Several oscillations are required before the apoapsis amplitudes and frequencies become slowly varying. 
The number of oscillations required for relaxation are typically more than the two-dimensional cases studied in Parichha et al.~\cite{Parichha_2025}, as expected from the additional transverse motion, orbital angular momentum, tidal forces, and a more complex time-dependent potential present in three dimensions. For CDM halo~1, the figure also shows a set of particles (blue colored curves) initially associated with a substructure that merges with the main halo around \(a\simeq0.26\). After the merger, these particles gradually relax to constant-apoapsis motion around the main peak, without disrupting the pre-existing organization of particle orbits.


After the initial relaxation phase, many particles reach nearly constant apoapsis amplitudes. In a slowly evolving potential, this behaviour is naturally associated with the adiabatic invariance of the radial action, $
    J_r
    =
    \frac{1}{\pi}
    \int_{r_{\rm p}}^{r_{\rm a}}
    v_r(r)\,{\rm d}r$. 
Approximate conservation of orbital actions has been discussed in the context of halo collapse and incomplete violent relaxation \citep{Moutarde_1995, Pontzen_Governato_2013}. In models where the central potential continues to deepen substantially, conservation of the radial action leads to adiabatic contraction and shrinking apoapses \citep{Fillmore_1984, Bertschinger_1985, Lithwick_2011}. The trajectories measured here show a different behaviour in the relaxed inner region. Instead of continued adiabatic shrinking, the apoapsis amplitudes remain nearly fixed after the early relaxation phase. Subsequent smooth accretion mainly builds the halo outward, while the inner apoapses are only weakly affected. This behaviour provides a particle-level explanation for the persistence of the prompt cusp during monolithic growth through accretion, although later mergers might perturb the inner orbits.

\subsection{Self-similar fits and scaling properties}
\label{subsec:self_similar_fitting}

The trajectory analysis above shows that, after an initial relaxation phase, many particles reach slowly varying apoapsis amplitudes and orbital frequencies. If the late-time motion of different particles is self-similar, then their trajectories should be brought into approximate superposition by rescaling their radial and time coordinates. 

\begin{figure}[tbp]
\centering
\includegraphics[width=\linewidth]{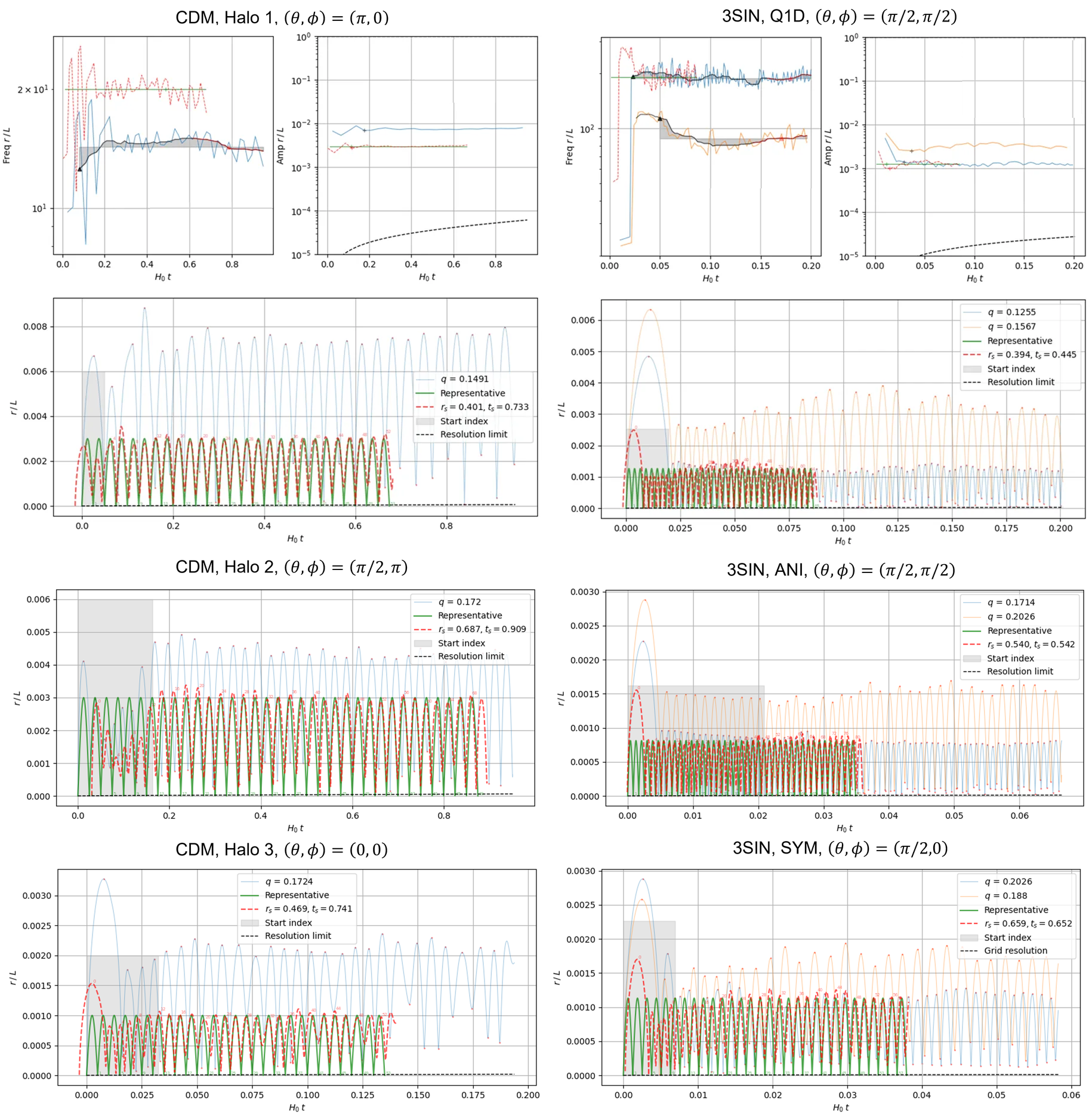}
\caption{
Self-similar matching procedure for representative particle trajectories. The top row illustrates the determination of the relaxation index from the convergence of the orbital frequency, using a rolling logarithmic plateau criterion together with median filtering. The lower rows show examples of the trajectory matching after applying the best-fit radial scaling \(r_s\), time scaling \(t_s\), and phase shift. The fit is performed only after the relaxation index, so that the early violent-relaxation phase is excluded. The left column shows CDM halos~1, 2, and~3 from top to bottom, while the right column shows the 3SIN Q1D, ANI, and SYM halos from top to bottom. More details are given in the main text.
}
\label{fig:ss_matching_procedure}
\end{figure}

Figure \ref{fig:ss_matching_procedure} demonstrates the matching procedure employed in this work. It consists of three main steps:
\begin{enumerate}
    \item A typical particle trajectory undergoes an initial phase of violent relaxation, during which the halo potential evolves rapidly, followed by an approximately self-similar regime with nearly constant apoapsis amplitude and orbital frequency. We identify the onset of this regime from the plateaus in the apoapsis and frequency signals, shown in the upper panels of Fig.~\ref{fig:ss_matching_procedure}. The raw signals (blue) are first median-filtered (black) to suppress fluctuations. The apoapsis plateau typically begins around the fifth apoapsis passage (second and fourth panels). For the frequency, whose convergence is less distinct, we adopt a rolling logarithmic median criterion (first and third panels). Specifically, the median of the final \(25\%\) of the frequency signal defines a reference value (red curve and triangular marker). We then identify the earliest orbital extremum beyond which at least \(95\%\) of the subsequent signal remains within \(10\%\) of this reference. These thresholds provide reliable plateau identification for most CDM and 3SIN trajectories. This extremum (black triangle) defines the relaxation index \(n_{\rm start}\), marking the onset of approximately self-similar motion. The preceding unrelaxed phase is shaded grey in the lower panels. Finally, the converged apoapsis amplitude and frequency are estimated as the median values over their respective relaxed plateaus.

    \item A reference trajectory is then constructed, against which all particle trajectories selected along a given Lagrangian line are fitted. This reference trajectory has constant amplitude and frequency (can be of arbitrarily chosen values) throughout the interval of interest. It is shown by the green curve in all panels.

    \item The fit is performed by transforming the extrema of each particle trajectory,
    \begin{equation}
        \label{eq:homothetic_transform}
        t'
        =
        t_{{\rm scale}}\,t
        +
        \Delta t ,
        \qquad
        r'
        =
        r_{{\rm scale}}\,r,
    \end{equation}
    where \(t_{{\rm scale}}\) is the time-scaling parameter, \(r_{{\rm scale}}\) is the radial-scaling parameter, and \(\Delta t\) is a time shift accounting for the time mismatch between the relaxation index \(n_{\rm start}\) of each particle and the corresponding extrema of the reference trajectory. These three quantities are the fit parameters, which are obtained by minimizing the least-squares function between the extrema of the rescaled particle trajectory and the reference trajectory,
    \begin{equation}
        \chi^2
        =
        \sum_{n \ge n_{\rm start}}
        \left[
        \left(t'_{n}-t_{{\rm ref},n}\right)^2
        +
        \left(r'_{n}-r_{{\rm ref},n}\right)^2
        \right],
        \label{eq:ss_fit_cost_function}
    \end{equation}
    where $n$ refers to the $nth$ extrema and the sum is taken only over the extrema that appear after the relaxation index $n_{\rm start}$. Maxima are matched to maxima and minima to minima, so that the oscillation phase is preserved. The initial guesses for the fitting parameters are chosen from the measured converged amplitudes, converged frequencies, and relaxation indices. If superscript `ini' denotes the initial guesses, \(\bar r_{a}\) and \(\bar\nu\) denote the converged apoapsis amplitude and frequency of a particle, and the subscript `ref' denotes the reference trajectory, then
    \begin{equation}
        r_{{\rm scale}}^{\rm ini}
        =
        \frac{\bar r_{a,{\rm ref}}}{\bar r_{a}},
        \qquad
        t_{{\rm scale}}^{\rm ini}
        =
        \frac{\bar\nu}{\bar\nu_{\rm ref}},
    \end{equation}
    while the initial time shift is the time difference between the extremum corresponding to the relaxation index $n_{\rm start}$ of the rescaled particle trajectory and the reference trajectory,
    \begin{equation}
        \Delta t^{\rm ini}
        =
        t_{{\rm ref},n_{{\rm start}}}
        -
        t_{{\rm scale}}^{\rm ini}\,t_{n_{{\rm start}}} .
    \end{equation}
    The relaxation index therefore has a direct physical interpretation: it measures how many oscillations are required before the particle trajectory approaches the common self-similar form. The particle trajectory rescaled using the best-fit parameters is then superposed on the reference trajectory, as shown by the red curves in all panels.
\end{enumerate}

Refer to the panels containing the trajectories in Fig.~\ref{fig:ss_matching_procedure}. The early
trajectory segments (dashed red and green curves) do not superpose because particles collapse at different times and experience different degrees of violent relaxation. Once the relaxed plateau has been reached, however, the rescaled trajectories align much more closely, which continues almost all the way to last oscillation measured in the simulation for that particle.

\begin{figure}[tbp]
\centering
\includegraphics[width=\linewidth]{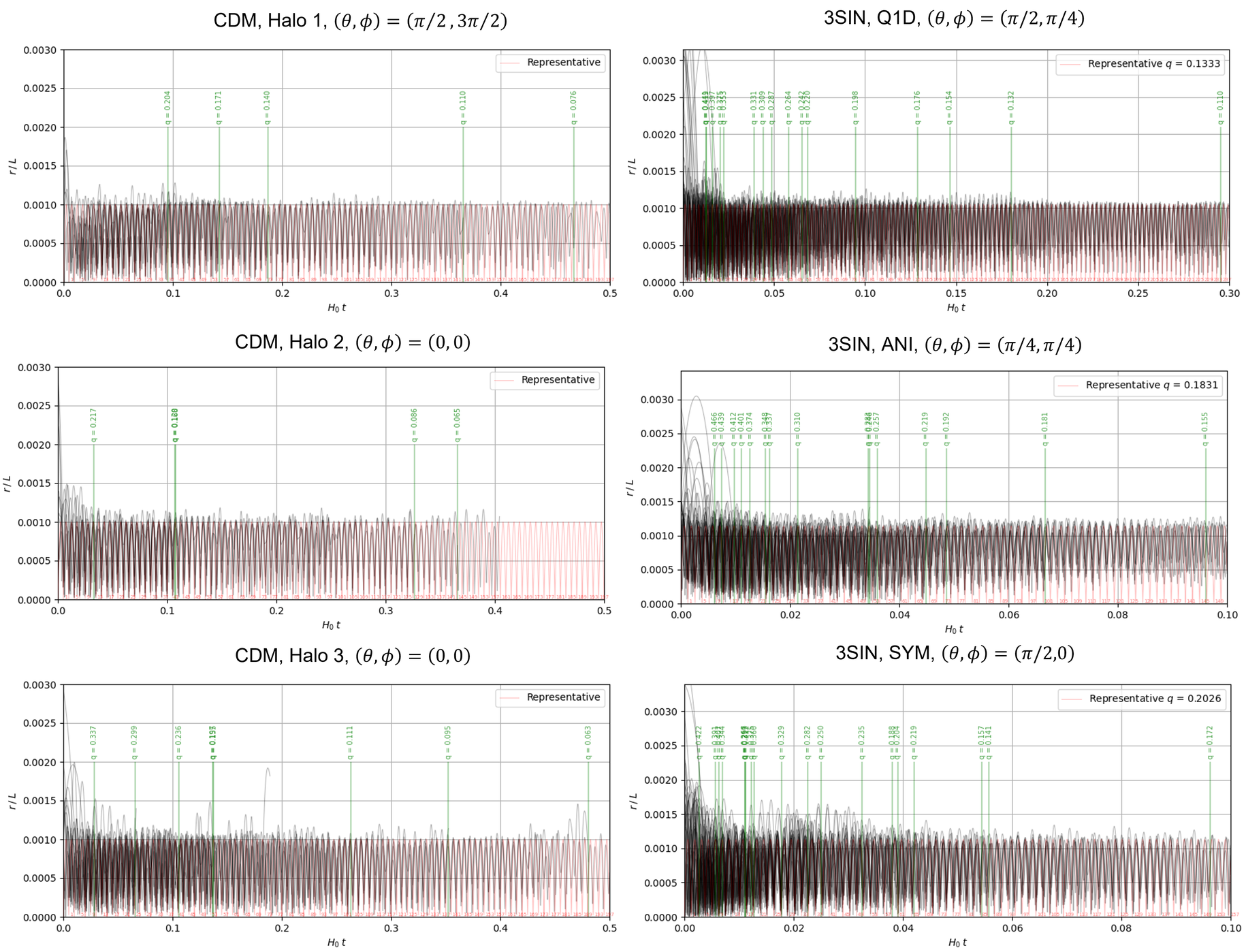}
\caption{
Self-similar superposition of particle trajectories selected along Lagrangian lines. The trajectories are shown after applying the best-fit radial scaling, time scaling, and phase shift. The green lines indicate the last oscillation of each particle (labelled by their Lagrangian distance from the center). The left column shows CDM halos~1, 2, and~3 from top to bottom, while the right column shows the 3SIN Q1D, ANI, and SYM halos from top to bottom. The collapse of the late-time trajectories onto a common curve demonstrates the emergence of self-similar orbital structure after relaxation.
}
\label{fig:ss_superpose}
\end{figure}

\begin{figure}[tbp]
\centering
\includegraphics[width=\linewidth]{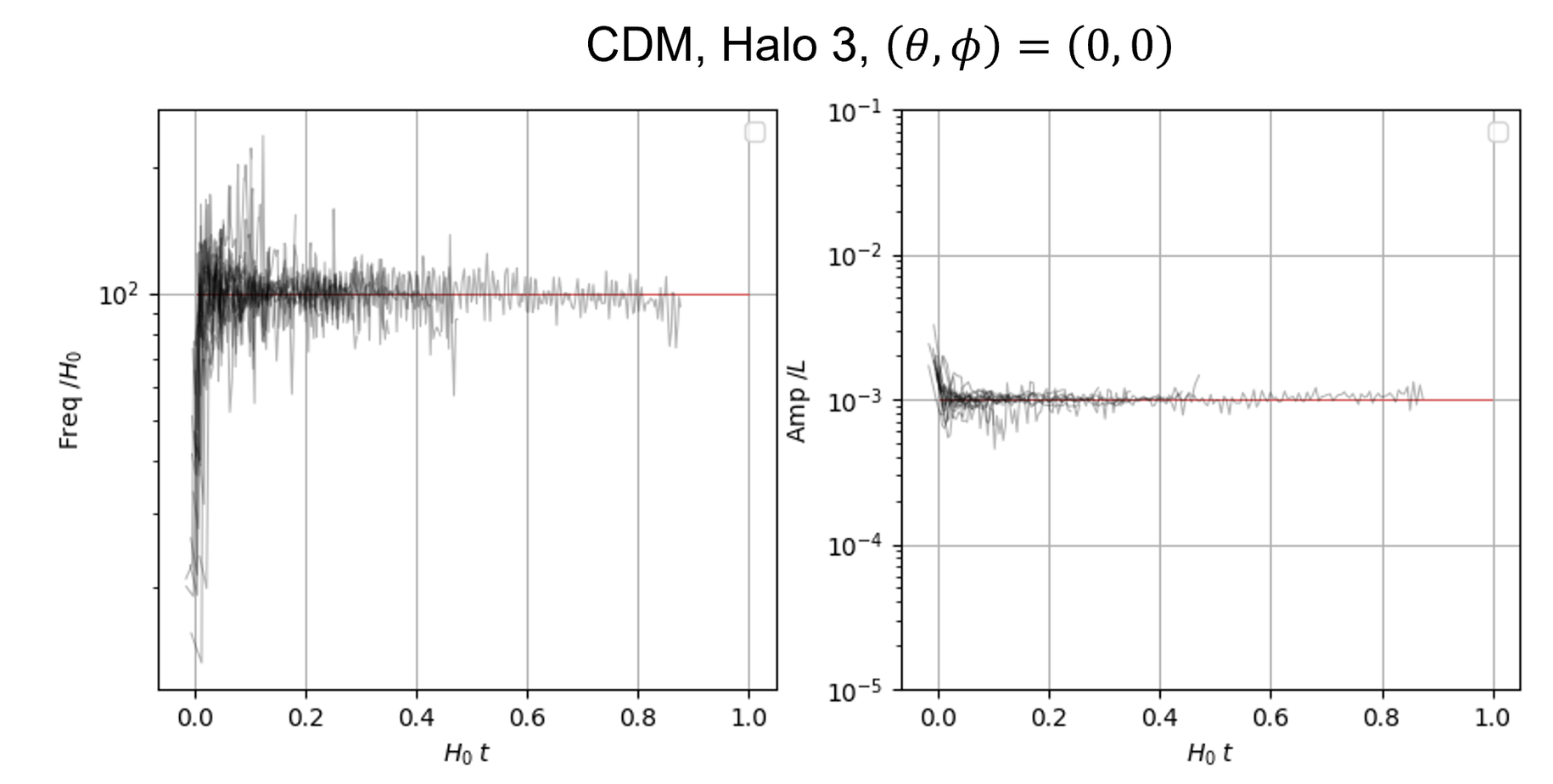}
\caption{
Frequency and amplitude trends after self-similar rescaling for particles selected along a representative Lagrangian line in CDM halo~3. After the relaxation index has been reached, both quantities become approximately constant and the rescaled trajectories remain close to the reference trajectory (shown by the red line here).
}
\label{fig:ss_superpose_freq_amp}
\end{figure}

Figure~\ref{fig:ss_superpose} shows the full superposition of the rescaled trajectories selected along a Lagrangian line from different simulations. The striking late-time superposition of the rescaled trajectories onto a common curve is the three-dimensional analogue of the self-similar behaviour found in the two-dimensional Vlasov analysis of Parichha et al.~\cite{Parichha_2025}, but with two important differences. First, the number of oscillations required for convergence (or relaxation) to the self-similar fit is particle-dependent and is typically larger in three dimensions. Second, the trajectory transformation used here is kept more general than the Fillmore--Goldreich radial rescaling. The convergence of the rescaled amplitudes and frequencies is shown explicitly in figure~\ref{fig:ss_superpose_freq_amp}. The apoapsis amplitudes approach nearly constant values after the first 4-5 oscillations, while the frequencies converge more slowly, indicating that the potential can remain time-dependent after the orbital scale has nearly stabilized.

The quality of the self-similar fit depends on the dynamical history of the halo. In the controlled 3SIN simulations, the trajectories generally remain well matched until the end of the run, although particles near the boundary can be difficult to fit because they complete too few oscillations before the final output. In the CDM simulations, good superposition is obtained during the monolithic-growth phase. Major mergers can spoil the fit by shifting or disturbing the dynamical center, changing the potential rapidly, and mixing particles associated with different collapsing structures. Minor mergers have a weaker effect. Particles initially bound to an infalling substructure may not match the self-similar trajectory of the main halo at early times, but after the substructure is incorporated, some of these particles can relax around the main halo center and eventually join the same self-similar sequence (see, for an example, Appendix fig. \ref{fig:minor_merger}). Figure~\ref{fig:ss_superpose} should therefore be interpreted as an empirical test of approximate self-similarity rather than as proof of an exact self-similar solution, which typically assume scale-free initial conditions. The halos studied here, by contrast, are finite and their evolution is affected by a limited supply of late-infalling matter. The significance of the result is that, despite the additional cut-off scales, the relaxed trajectories can still be approximately mapped onto one another by simple radial and temporal rescalings. This provides direct particle-level evidence for the convergence to self-similar dynamics in the nonlinear multistream regime.

\subsubsection*{Self-similar scaling with Lagrangian distance}

The self-similar fits provide, for each particle, a relaxation index, relaxation time, converged orbital frequency, and converged apoapsis amplitude. We examine these quantities as functions of the initial Lagrangian distance from the halo centre, $
    q =
    \left|
    \mathbf q-\mathbf q_{\rm c}
    \right|$.
For the 3SIN simulations, \(\mathbf q_{\rm c}\) is the box centre; for the CDM halos, it is the Lagrangian position of the eigenpeak associated with the halo.

Convergence to the self-similar regime occurs only after relaxation. Inner particles usually require more oscillations, since they collapse while the potential is changing rapidly during prompt-cusp formation. Particles at larger Lagrangian distances collapse later and often require fewer oscillations, although their longer orbital periods remove any simple monotonic trend in relaxation time. The onset of the self-similar regime therefore occurs roughly with, or shortly after, the formation of the prompt cusp, consistent with the interpretation of self-similarity as an asymptotic orbital state approached after the halo potential has become sufficiently slowly varying. This is consistent with the two-dimensional analysis of Parichha et al.~\citep{Parichha_2025}, where trajectories were found to converge to self-similar solutions only after the emergence of a power-law mass or density profile.

\begin{figure}[tbp]
    \centering
    \includegraphics[width=\linewidth]{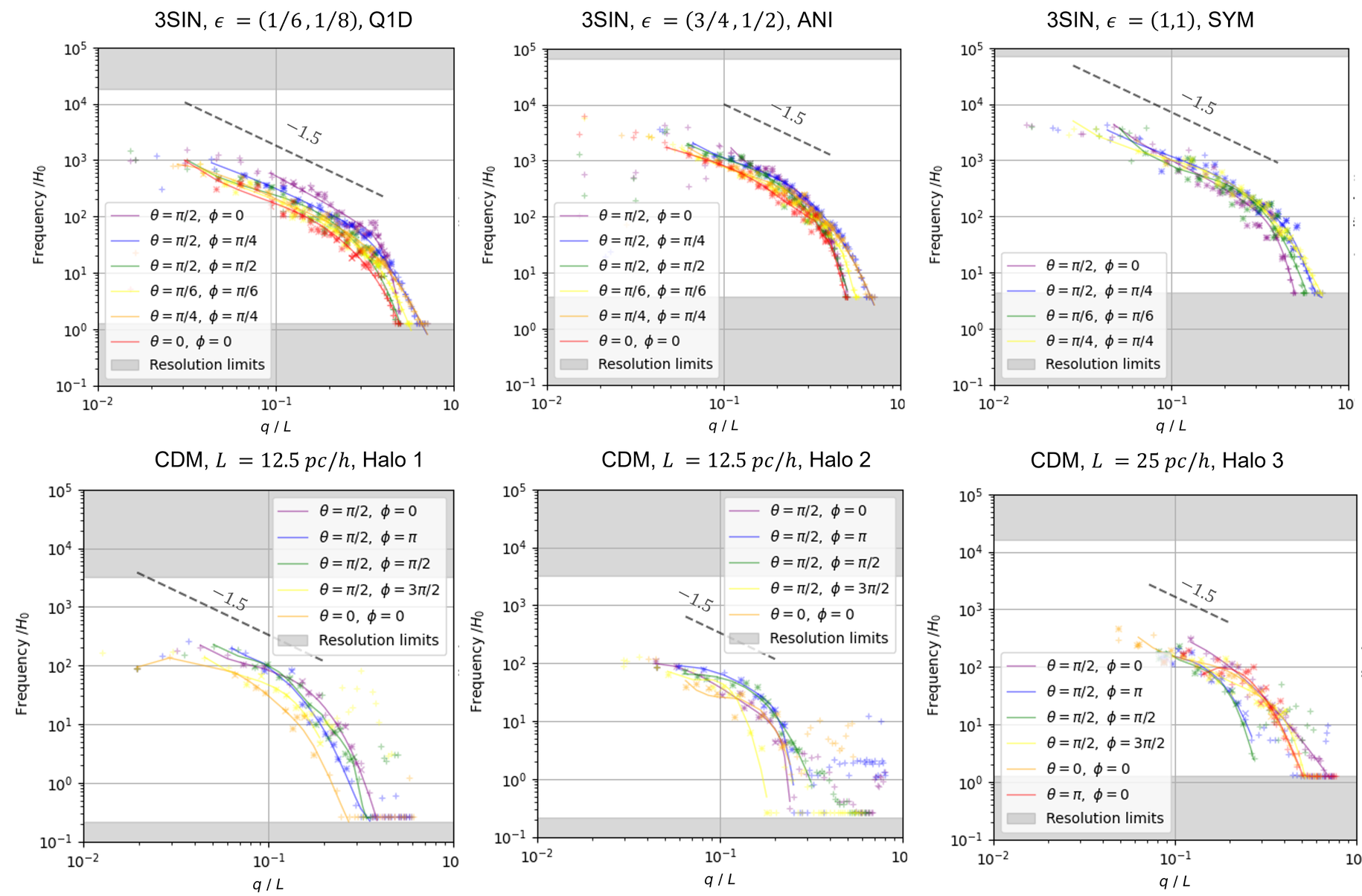}
    \caption{ Converged orbital frequencies as functions of initial Lagrangian distance for particles selected along different directions. Coloured points represent the measured orbital frequencies, with crosses marking particles successfully matched to the self-similar reference trajectory. Smooth coloured curves show the corresponding spline fits to the Lagrangian trends. The upper panels correspond to the 3SIN Q1D, ANI, and SYM halos, while the lower panels show CDM halos~1, 2, and~3. Black dashed lines indicate the reference scaling \(\nu\propto q^{-3/2}\). Grey shaded regions indicate numerical or sampling limitations.
    }
    \label{fig:freq_vs_lag_dist}
\end{figure}

\begin{figure}[tbp]
    \centering
    \includegraphics[width=\linewidth]{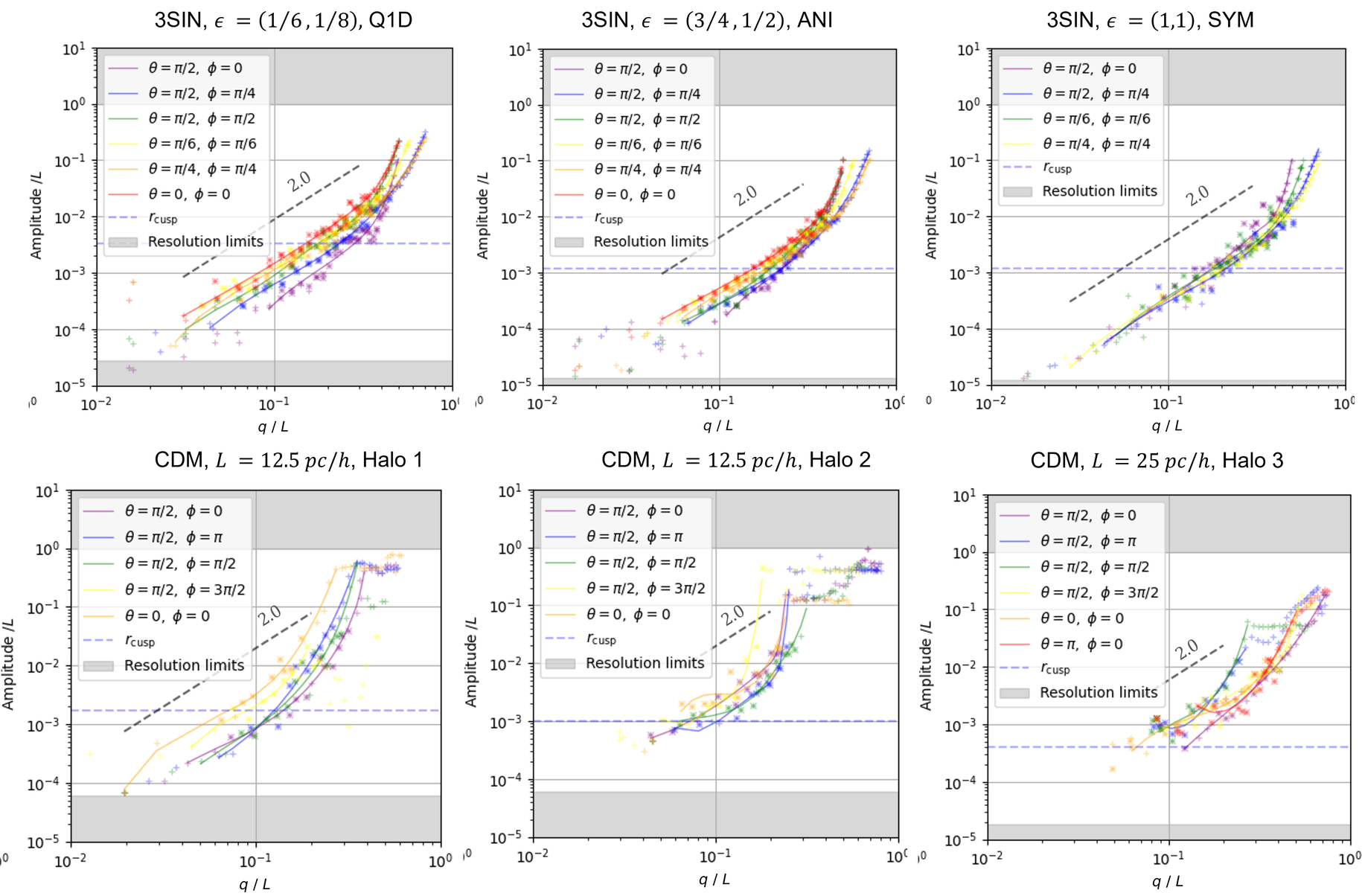}
    \caption{ Converged apoapsis radii as functions of initial Lagrangian distance for particles selected along different directions. Coloured points represent the measured apoapses, with crosses marking particles successfully fitted by the self-similar matching procedure. Smooth coloured curves show the corresponding fits to the Lagrangian trends. The upper panels correspond to the 3SIN Q1D, ANI, and SYM halos, while the lower panels show CDM halos~1, 2, and~3. Black dashed lines indicate the reference scaling \(r_{\rm a}\propto q^2\), while horizontal blue dashed lines mark the cusp radii. Grey shaded regions indicate numerical or sampling limitations.
    }
    \label{fig:amp_vs_lag_dist}
\end{figure}

Figures~\ref{fig:freq_vs_lag_dist} and~\ref{fig:amp_vs_lag_dist} show that the converged frequencies and apoapsis amplitudes are organized by Lagrangian distance. Over the relaxed cusp region, they are well described by approximate power laws,
\begin{equation}
    \label{eq:measured_amp_freq_scalings}
    \nu \propto q^{\alpha_\nu};
    \:
    \alpha_\nu \simeq -1.5,
    \qquad
    r_{\rm a} \propto q^{\alpha_a};
    \:
    \alpha_a \simeq 2 .
\end{equation}
The exponents describe the self-similar scaling, while the normalizations depend on direction and therefore encode the anisotropy of the initial collapse. The measured \(\alpha_a\simeq2\) is also close to the range \(\alpha_a\simeq1.7\)--\(1.85\) found in the two-dimensional Vlasov analysis of Parichha et al.~\cite{Parichha_2025}.

The existence of two distinct scaling regimes suggests that the prompt cusp and the outer halo are governed by related, but not identical, self-similar behaviour. In the prompt-cusp region, the apoapsis and frequency scalings are close to single power laws. In the outer region, however, their scaling with Lagrangian distance becomes a running power law. This reflects the fact that the system is not truly scale-free and is affected by the limited supply of late-infalling material. In the 3SIN simulations, this departure is caused by the finite periodic volume. In the cosmological CDM simulations, the analogous limitation is set by the finite Lagrangian mass reservoir associated with the initial density peak: once the turnaround radius approaches the cut-off scale of this peak, smooth accretion onto the same halo progressively declines. As a result, the outer halo does not approach a single asymptotic self-similar solution, but instead follows a truncated self-similar scaling with a gradually varying slope, consistent with the double-power-law structure of the pseudo-phase-space-density profiles in Fig.~\ref{fig:ppsd_profiles}.


These empirical scalings can be compared with idealized self-similar infall models \citep{Fillmore_1984, Lithwick_2011}, which assume assume scale-free initial conditions: $\delta_i \propto r_i^{-\gamma}$. In particular, the radial and temporal scaling factors, \(r_{\rm scale}\) and \(t_{\rm scale}\), are related to the initial density perturbation slope $\gamma$:
\begin{equation}
    r_{\rm a}
    \propto
    r_{\rm scale}^{-1}
    \propto
    r_i^{1+\gamma}
    \simeq
    q^{1+\gamma},
    \qquad
    \nu
    \propto
    t_{\rm scale}
    \propto
    r_i^{-3\gamma/2}
    \simeq
    q^{-3\gamma/2}.
\end{equation}
Comparing with the empirical scalings for the converged frequencies and apoapsis amplitudes, eq.~\eqref{eq:measured_amp_freq_scalings}, gives,
\begin{equation}
    \gamma
    =
    \alpha_a-1
    =
    -\frac{2}{3}\alpha_\nu .
    \label{eq:gamma_from_amp_freq}
\end{equation}
In the spherically symmetric frozen model of Lithwick et al.~\citep{Lithwick_2011}, the asymptotic density slope:
\begin{equation}
    \rho(r)
    \propto
    r^{-\alpha_\rho},
    \qquad
    \alpha_\rho
    =
    \frac{3\gamma}{1+\gamma}.
    \label{eq:frozen_model_density_slope}
\end{equation}
Thus the measured cusp-region scalings, \(\alpha_a\simeq2\) and \(\alpha_\nu\simeq-1.5\), imply
\(\gamma\simeq1\) and naturally reproduce the measured prompt-cusp slope \(\alpha_\rho\simeq 1.5\). This links the particle-level orbital scalings to the prompt-cusp density profile, in contrast to the purely radial self-similar solutions \citep{Fillmore_1984, Bertschinger_1985}, whose asymptotic inner density slopes are no shallower than \(\rho\propto r^{-2}\). The difference from the ideal radial-infall solutions is to be expected given that the initial conditions are not globally scale-free, the collapse is anisotropic, and velocity isotropization becomes dynamically important. The CDM halos are also affected by their tidal environments and by mergers. Despite these complications, the radial arrangement of particle trajectories in the prompt-cusp region and the resulting cusp slope are consistent with the frozen model of Lithwick et al.~\citep{Lithwick_2011}, with modest variations depending on the initial conditions. For example, the 3SIN SYM halo has a slightly steeper cusp slope, close to \(\alpha_\rho \simeq 1.6\), even though its apoapsis amplitudes still follow an approximately \(\alpha_a\simeq2\) power law. More generally, the empirical scalings, eq. \eqref{eq:measured_amp_freq_scalings}, may depend on direction, or equivalently on the anisotropy of the initial conditions, as in generalized self-similar models with angular structure \citep{Lithwick_2011}. The relaxed apoapsis amplitude \(r_{\rm a}(q)\) should be ultimately determined by quantities such as the initial energy, angular momentum, and radial action. Our apoapsis-based framework complements the radial-action-based approach of Enomoto et al.\citep{Enomoto_2023_letter,Enomoto_2023_full}, as the two orbital quantities are related through the gravitational potential and angular momentum. 

Moreover, in this context, the running power-law behaviour in the outer regime, figures \ref{fig:freq_vs_lag_dist} and \ref{fig:amp_vs_lag_dist}, indicates that the effective scaling parameters vary with scale. In a truly scale-free infall problem, the same exponent would persist indefinitely. In the present simulations, however, the mass supply is limited: by the finite periodic volume in the 3SIN case, and by the finite Lagrangian mass reservoir associated with the initial density peak in the cosmological CDM case. The prompt cusp is therefore described by one effective inner scaling, while the outer halo is described by a scale-dependent continuation of the same basic orbital organization.

\subsection{Lagrangian organization of orbital scales}
\label{subsec:ss_lagrangian_particle_dynamics}

The preceding analysis shows that relaxed particle trajectories exhibit approximately self-similar scalings with Lagrangian distance. This suggests that self-similarity is encoded not only in the Eulerian profiles, but also in the Lagrangian organization of the particles that form the halo. In this subsection, we focus particularly on the contours of constant relaxed apoapsis, which identify the Lagrangian patches supplying particles to a given physical radial scale and thus provide a direct link to the relaxed halo density profile.

\begin{figure}[tbp]
\centering
\includegraphics[width=\linewidth]{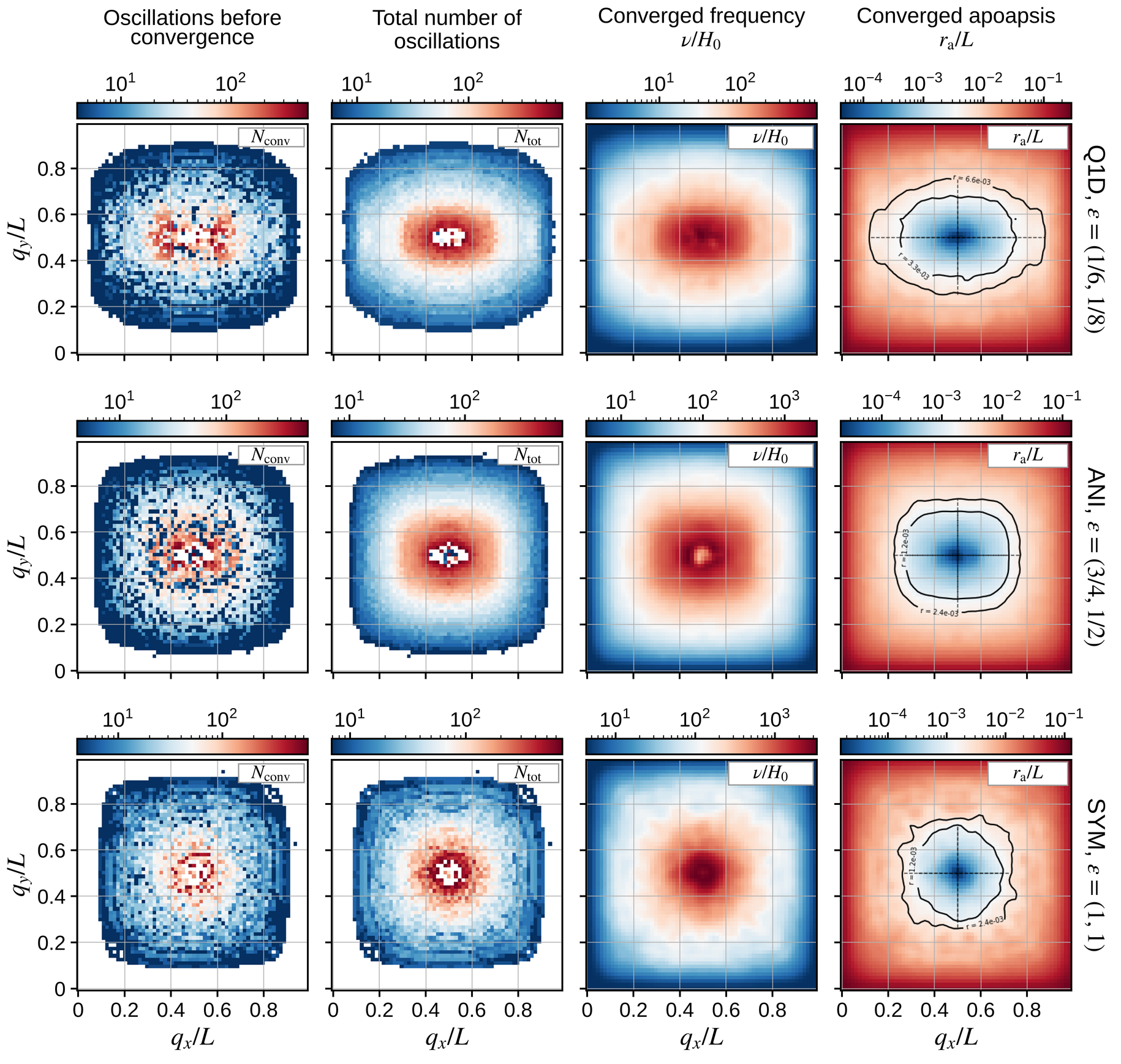}
\caption{
Lagrangian distribution of particle trajectory properties in the 3SIN simulations, shown on the axial \(q_x-q_y\) plane. Columns show, from left to right, the number of oscillations required for convergence, \(N_{\rm conv}\), the total number of oscillations completed in the simulation time, \(N_{\rm tot}\), the converged orbital frequency, \(\nu/H_0\), and the converged apoapsis amplitude, \(r_{\rm a}/L\). Rows correspond to the Q1D, ANI, and SYM initial conditions. 
The two selected constant-apoapsis contours in the last column are used to construct approximate ellipses from their major and minor extents, which are subsequently overlaid in Fig.~\ref{fig:Lag_sheet_particles_inside_phys_rad}.
}
\label{fig:Lag_sheet_amp_freq_dist}
\end{figure}

Figure~\ref{fig:Lag_sheet_amp_freq_dist} shows that the relaxed orbital properties are coherently organized in Lagrangian space. Particles with similar apoapsis amplitudes form closed contours around the initial peak. These contours are nearly circular in the SYM case and increasingly elongated in the ANI and Q1D cases, following the anisotropy of the imposed displacement field, although they become increasingly distorted as they approach the periodic boundaries. 
The same maps also show the expected radial ordering: particles closer to the centre typically complete more oscillations, have higher frequencies, and settle onto smaller apoapses. Although only the \(q_x\)-\(q_y\) plane is shown here, similar behaviour is found in the \(q_y\)-\(q_z\) and \(q_x\)-\(q_z\) planes. 

\begin{figure}[tbp]
\centering
\includegraphics[width=\linewidth]{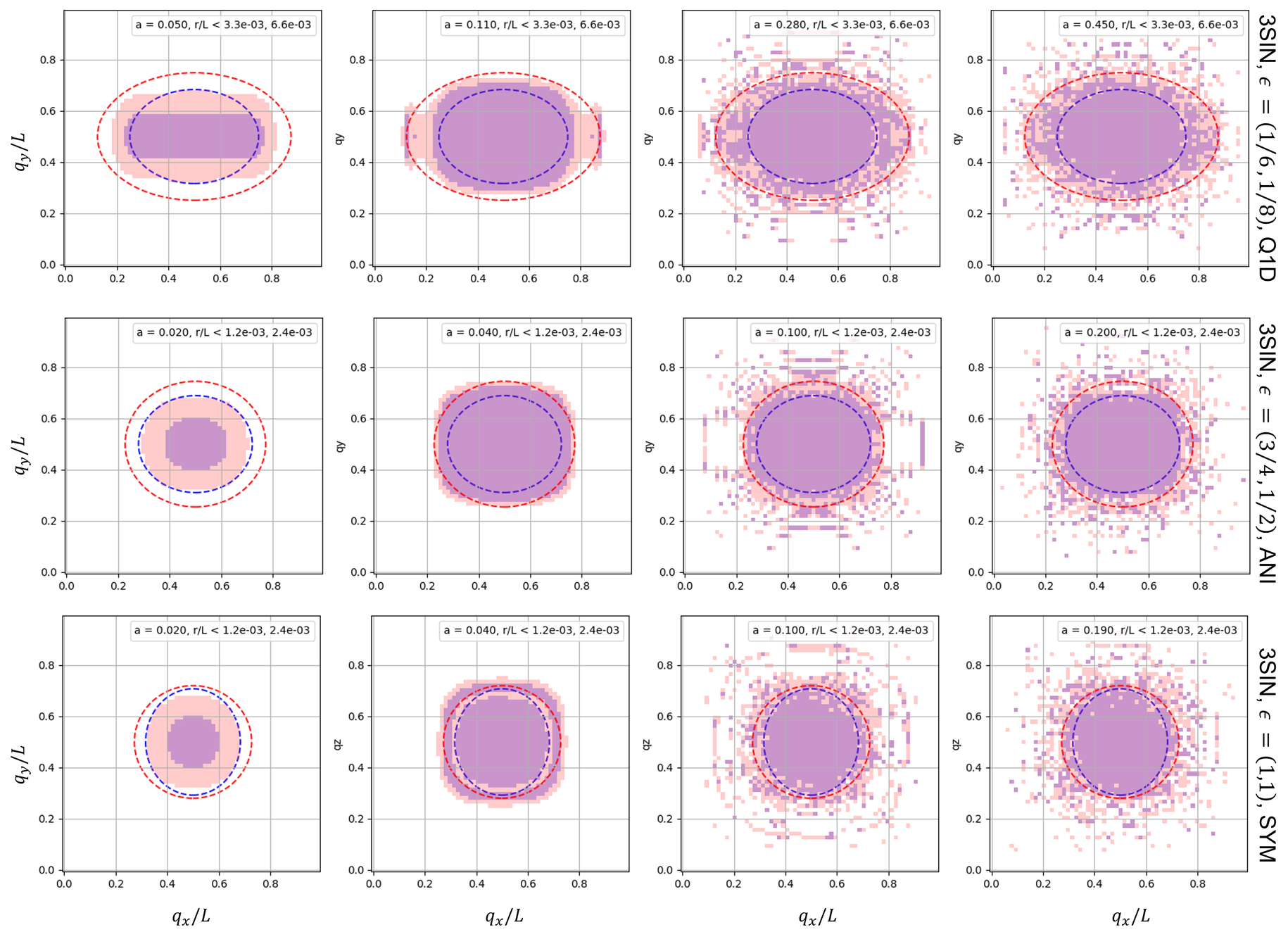}
\caption{Lagrangian distribution of particles enclosed within selected physical radii (the two differently colored patches correspond to two different radii) at different times in the three 3SIN simulations. The particles are shown on the $q_x-q_y$ Lagrangian plane and are compared with ellipses (in dashes) constructed from the major and minor extents of the corresponding constant-apoapsis contours measured in Fig.~\ref{fig:Lag_sheet_amp_freq_dist}. After relaxation, the particles inside a fixed physical radius are well approximated by Lagrangian region enclosed by the matching constant-apoapsis contour.}
\label{fig:Lag_sheet_particles_inside_phys_rad}
\end{figure}

The Lagrangian contours of constant apoapsis provide a direct link between the relaxed particle dynamics and the halo structure. After relaxation, the particle trajectories converge to stable apoapses and the dominant Lagrangian material contributing to the cusp comes from a fixed Lagrangian patch around the initial peak. This precisely explains why the prompt cusp is preserved during monolithic growth. The inner cusp is built mainly from a stable Lagrangian patch, while later accretion mainly adds material mostly to larger radii. Figure~\ref{fig:Lag_sheet_particles_inside_phys_rad} tests this picture directly. After relaxation, particles found inside a fixed physical radius are drawn mainly from the Lagrangian patch enclosed by the corresponding constant-apoapsis contour. The agreement is not exact, because particles with larger apoapses can pass through the selected radius at a given time. These transient contributions are expected in a system with incomplete velocity isotropization, as indicated by the anisotropy profiles in Fig.~\ref{fig:beta_profiles}. 
Thus, 
the relaxed inner halo is supplied primarily by a fixed Lagrangian patch, while subsequent monolithic growth proceeds mainly at larger radii. The shape of each Lagrangian patch is characterized by fitting an ellipsoid to the corresponding constant-apoapsis contour, as illustrated in Figs.~\ref{fig:Lag_sheet_amp_freq_dist} and
\ref{fig:Lag_sheet_particles_inside_phys_rad}. 
Such ellipsoidal descriptions of Lagrangian patches are commonly used to characterize the shape of collapsing regions and to construct zoom initial conditions \cite{ Hahn_Paranjape_2014, Ludlow_2014, Buehlmann_2025}. 

Although Figs.~\ref{fig:Lag_sheet_amp_freq_dist} and
\ref{fig:Lag_sheet_particles_inside_phys_rad}
focus on the 3SIN halos, the same Lagrangian organization is also found in the CDM halos during their monolithic-growth phase. The 3SIN simulations provide the cleanest illustration of the analysis, since they are not affected by mergers and allow the effect of initial anisotropy to be isolated. In the CDM halos, the initial peaks are less symmetric and evolve in a tidal cosmological environment. Nevertheless, particles with similar relaxed apoapses still form coherent Lagrangian patches, the constant-apoapsis contours remain approximately ellipsoidal, though less regular than in the 3SIN cases, and the inner cusp is supplied mainly by a stable Lagrangian region. The corresponding CDM results are shown in Appendix~\ref{fig:Lag_sheet_amp_freq_dist_CDM} and
\ref{fig:Lag_sheet_particles_inside_phys_rad_CDM}
. The main additional complication in the CDM case is merger activity. After substantial mergers, particles with similar relaxed apoapses can originate from disconnected Lagrangian regions associated with different collapsing substructures, as seen most clearly for CDM halo~1. In this regime, a single ellipsoidal patch around the initial peak underestimates the contributing Lagrangian mass. For the CDM halos considered here, however, the mergers are relatively small and do not appear to disrupt the Lagrangian organization of orbital scales around the main peak. This is consistent with the picture in which particles of merging substructures are gradually assimilated into relaxed apoapsis motion around the main halo, without strongly perturbing the pre-existing self-similar scaling, visible in the trends for CDM halo~1 in Fig.~\ref{fig:amp_freq_trends} and in the illustrative minor-merger example of Fig.~\ref{fig:minor_merger}. A more systematic comparison of the relaxed states before and after mergers is needed to quantify this effect. Moreover, this analysis provides an natural way to study how mergers reorganize particle orbits in halo interiors, and is directly relevant to the survival of prompt cusps in cosmological environments.

To summarize this section, the trajectory fits and Lagrangian maps taken together suggest that the prompt cusp enters a frozen-apoapsis regime after relaxation. Once the inner potential has stabilized, the relaxed apoapses of the cusp particles remain nearly fixed, preserving their Lagrangian ordering, so the inner halo continues to be supplied mainly by the same Lagrangian patch. This provides a natural explanation for the persistence of the prompt cusp during monolithic growth. The orbital shape of the relaxed particle trajectories lies between the limiting cases of purely radial motion and being confined to fixed shells. This is supported first by the anisotropy parameter profiles, Fig.~\ref{fig:beta_profiles}: the outer halo remains strongly radially biased, with \(\beta\) close to unity, whereas the inner halo has \(\beta\simeq0\)--\(0.2\), indicating substantial but incomplete velocity isotropization through redistribution between radial and transverse motions. And secondly, only a small fraction of bound particles with larger apoapses pass through the inner shells, as shown in Fig.~\ref{fig:Lag_sheet_particles_inside_phys_rad}, whereas fully radial orbits would produce a much larger contribution. The consequence is that angular mixing allows particles associated with the same physical scale to populate the halo more uniformly. The final halo is therefore not a direct image of the anisotropic Lagrangian patch; rather, velocity isotropization makes the density distribution in the inner halo progressively more spherical while retaining the underlying Lagrangian ordering of orbital scales.


\section{Reconstructing density profiles from self-similar particle trajectories}
\label{sec:reconstruct_density_self_similar}

The self-similar trajectory scalings provide a particle-level route to reconstruct the halo structure. After relaxation, each particle is
characterized by a nearly fixed apoapsis radius \(r_{\rm a}\). The enclosed
mass at radius \(r\) can then be written as the sum of contributions from
particles with different apoapses, weighted by the fraction of time that their orbits spend inside \(r\):
\begin{equation}
\label{eq:mass_reconstruction_general}
    M_{\rm rec}(<r)
    =
    \int
    P(<r|r_{\rm a})\,
    {\rm d}M_{\rm L}(r_{\rm a})
    =
    M_{\rm L}(< r_{\rm a} = r)
    +
    \int_r^{r_{\rm max}}
    P(<r|r_{\rm a})\,
    \frac{ {\rm d}M_{\rm L}}{ {\rm d} r_{\rm a}} {\rm d}r_{\rm a}.
\end{equation}
Here \(M_{\rm L}(<r_{\rm a})\) is the Lagrangian mass enclosed by the contour
of constant relaxed apoapsis \(r_{\rm a}\), and \(P(<r|r_{\rm a})\) is the
orbital time fraction spent inside radius \(r\) by particles with apoapsis $r_{\rm a}$. This equation assumes that the Lagrangian ordering of particles is preserved in their relaxed apoapses, as shown in Fig.~\ref{fig:amp_vs_lag_dist}. It also assumes that the mass contributed inside a physical radius \(r\) by particles on a constant-apoapsis Lagrangian shell is proportional to the fraction of orbital time they spend inside that radius. Thus, \(P(<r|r_{\rm a})\) acts as the mass-deposition kernel. Since particles with \(r_{\rm a}<r\) are always enclosed within radius \(r\), their deposition kernel is \(P(<r|r_{\rm a})=1\). The integral can therefore be separated into two: the full contributions from particles whose relaxed apoapses lie inside \(r\) and the partial contributions from particles with larger apoapses that spend only a fraction of their orbital time inside \(r\). The upper limit \(r_{\rm max}\) is the largest relaxed apoapsis included in the reconstruction. It corresponds to the outermost Lagrangian shell that collapses onto the halo, set by the cutoff scale of the initial peak that seeds it. The reconstructed density profile is obtained by differentiating the enclosed mass,
\begin{equation}
    \rho_{\rm rec}(r)
    =
    \frac{1}{4\pi r^2}
    \frac{{\rm d}M_{\rm rec}}{{\rm d}r}.
    \label{eq:rho_rec_from_mrec}
\end{equation}
The next two subsections deal with the modelling of the two ingredients that enter Eq.~\eqref{eq:mass_reconstruction_general}: the Lagrangian mass distribution \(M_{\rm L}(r_{\rm a})\) and the deposition kernel \(P(<r|r_{\rm a})\).

\subsection{Modelling the Lagrangian mass distribution $M_{\rm L}(< r_{\rm a})$}

\begin{figure}[tbp]
\centering
\includegraphics[width=\linewidth]{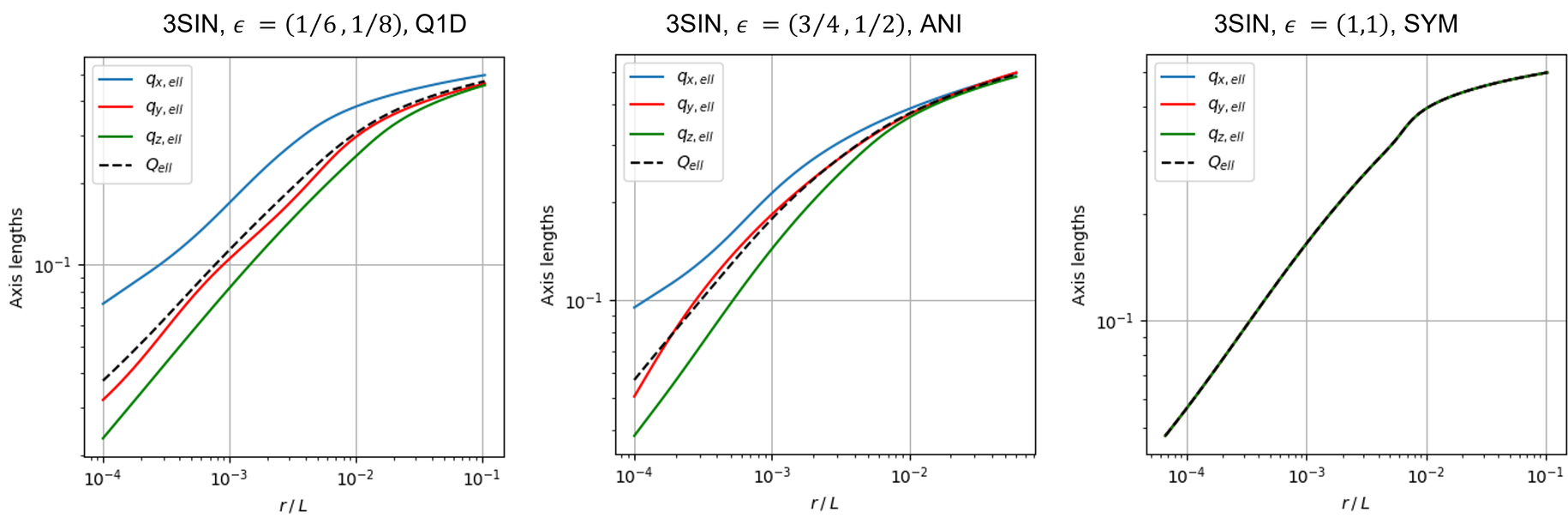}
\caption{
Principal semi-axes and effective radius of the ellipsoidal Lagrangian patches associated with constant relaxed apoapsis contours, as functions of \(r_{\rm a}\). The three panels correspond to the Q1D, ANI, and SYM simulations. The axis lengths are obtained from the measured \(r_{\rm a}\)--\(q\) spline fits along the principal collapse directions as shown in Fig.~\ref{fig:amp_vs_lag_dist}.
}
\label{fig:elliptical_Lag_patch_shape_vs_radius}
\end{figure}

As shown in subsection~\ref{subsec:ss_lagrangian_particle_dynamics}, the contours of constant apoapsis can be approximated by ellipsoids in Lagrangian space, with the principal semi-axes
\begin{equation}
    a_{\rm L}(r_{\rm a})
    \geq
    b_{\rm L}(r_{\rm a})
    \geq
    c_{\rm L}(r_{\rm a}) .
\end{equation}
In the 3SIN simulations these axes are aligned with the principal directions of the imposed sine-wave perturbation, while in the CDM halos they are defined in the initial eigenframe \((\hat{\mathbf n}^{\alpha},\hat{\mathbf n}^{\beta}, \hat{\mathbf n}^{\gamma})\). The axis lengths are obtained by inverting the measured \(r_{\rm a}\)--\(q\) spline fits along the corresponding directions shown in Fig.~\ref{fig:amp_vs_lag_dist}. It is useful to define the effective ellipsoidal Lagrangian radius
\begin{equation}
    Q_{\rm ell}(r_{\rm a})
    =
    \left[
    a_{\rm L}(r_{\rm a})
    b_{\rm L}(r_{\rm a})
    c_{\rm L}(r_{\rm a})
    \right]^{1/3}.
\end{equation}
The resulting \(Q_{\rm ell}\)--\(r_{\rm a}\) relation for the 3SIN halos is shown in the Fig.~\ref{fig:elliptical_Lag_patch_shape_vs_radius}. The Lagrangian mass associated with particles whose relaxed apoapses are smaller than \(r_{\rm a}\) is then approximated as
\begin{equation}
    M_{\rm L}(<r_{\rm a})
    \simeq
    \frac{4\pi}{3}\,
    \rho_{\rm L}\,
    Q_{\rm ell}^3(r_{\rm a}),
    \label{eq:lagrangian_mass_ellipsoid}
\end{equation}
where \(\rho_{\rm L} = \bar{\rho}a^3\) is the comoving background density, $a$ being the expansion factor. This ellipsoidal estimate is equivalent, up to discreteness effects and departures from perfect ellipsoidal symmetry, to directly counting particles inside the
corresponding constant-apoapsis contour.

This estimate assumes that the mapping between \(Q_{\rm ell}\) and
\(r_{\rm a}\) is invertible, with the Lagrangian ordering of relaxed apoapses being preserved. This condition is expected to hold during the monolithic growth phase, when the material feeding the halo is organized around a single initial peak. Major mergers, as in the CDM halos embedded in cosmological fields, can violate this ordering: particles with similar relaxed apoapses may then originate from disconnected Lagrangian regions rather than from one closed contour around the halo centre. In such cases, the ellipsoidal estimate can miss part of the contributing Lagrangian mass and therefore underestimate \(M_{\rm L}(<r_{\rm a})\). We therefore use this
approximation primarily for halos, or evolutionary phases, dominated by
monolithic growth.

\subsection{Modelling the deposition kernel $P(<r|r_{\rm a})$}
\label{subsubsec:mass_deposition_kernel}

The deposition kernel \(P(<r|r_{\rm a})\) specifies how particles with relaxed apoapsis \(r_{\rm a}\) populate radii inside their orbit. Its form depends on their orbital shape, set by the particles' energies, angular momenta, and radial actions, and characterized at the ensemble level by the anisotropy parameter \(\beta_V\). As discussed in Section~\ref{subsec:ss_lagrangian_particle_dynamics}, the inner-halo orbits are neither fully radial nor shell confined: the measured values
\(0<\beta_V<1\) indicate substantial but incomplete velocity isotropization. Rather than modelling the exact trajectories of particles, we therefore consider three representative orbital limits: a shell-confined limit \((\beta_V\rightarrow-\infty)\), a fully radial limit \((\beta_V\rightarrow1)\), and an intermediate Keplerian
kernel.

\subsubsection{Shell-confined orbits}
\label{subsubsec:density_reconstruction_circular}

A first limiting case is the frozen, or shell-confined orbit approximation. In this model, each particle is assigned to the radial scale set by its relaxed apoapsis, and particles with \(r_{\rm a}>r\) are assumed not to contribute to the mass enclosed within radius \(r\). The deposition kernel is therefore
\begin{equation}
    P_{\rm shell}(<r|r_{\rm a})
    =
    \begin{cases}
    0,
    & r<r_{\rm a},
    \\[8pt]
    1,
    & r\geq r_{\rm a}.
    \end{cases}
    \label{eq:p_circular_freezeout}
\end{equation}
This approximation is most appropriate when transverse motion or angular momentum is dominant, so that particles spend most of their time near a characteristic orbital radius rather than passing through all radii interior to their apoapsis. Using eqs.~\eqref{eq:p_circular_freezeout} and \eqref{eq:lagrangian_mass_ellipsoid}, the second term in eq. \eqref{eq:mass_reconstruction_general} vanishes and the reconstructed enclosed mass becomes
\begin{equation}
    M_{\rm shell}(<r)
    =
    M_{\rm L}(<r_{\rm a}=r)
    =
    \frac{4\pi}{3}\,
    \rho_{\rm L}\,
    Q_{\rm ell}^3(r_{\rm a}=r).
    \label{eq:mass_circular}
\end{equation}
Using the measured apoapsis scaling in the inner cusp region, eq. \eqref{eq:measured_amp_freq_scalings}, $r_{\rm a} \propto Q_{\rm ell}^{\alpha_a}$, the reconstructed mass and density profiles follow
\begin{equation}
    M_{\rm shell}(<r)
    \propto
    r^{3/\alpha_a},
    \qquad
    \rho_{\rm shell}(r)
    \propto
    r^{3/\alpha_a \, - \, 3}.
    \label{eq:circular_density_slope}
\end{equation}
Thus, the measured prompt-cusp scaling \(\alpha_a\simeq2\) gives
\(\rho_{\rm sh}\propto r^{-3/2}\). In this limit, the observed
apoapsis--Lagrangian scaling of particle orbits therefore directly reproduces the prompt-cusp slope, as in the frozen model of Lithwick et al.~\citep{Lithwick_2011}, eq. \eqref{eq:frozen_model_density_slope}.

\subsubsection{Fully radial orbits}
\label{subsubsec:density_reconstruction_radial}

The opposite limiting case is that of fully radial orbits, as in the idealized Fillmore--Goldreich radial-infall model \citep{Fillmore_1984}. In this limit, particles with apoapsis \(r_{\rm a}\) pass through the inner halo and contribute mass at all radii \(r<r_{\rm a}\). To obtain a simple analytic estimate, relaxed particles with constant frequency are assumed. The radial motion over one half-orbit is approximated as $r(t)
    =
    r_{\rm a}\sin\theta$,
where \(\theta\) increases uniformly from \(0\) to \(\pi/2\) as the particle moves from the center to apoapsis. The fraction of the orbital period spent inside radius \(r\) is then
\begin{equation}
    P_{\rm rad}(<r|r_{\rm a})
    =
    \begin{cases}
    \displaystyle
    \frac{2}{\pi}
    \sin^{-1}
    \left(
    \frac{r}{r_{\rm a}}
    \right),
    & r<r_{\rm a},
    \\[8pt]
    1,
    & r\geq r_{\rm a}.
    \end{cases}
    \label{eq:p_radial_simple}
\end{equation}
This expression is not intended to be a complete orbital model; rather, it captures the key feature of radial motion, namely that particles with large apoapses still contribute to the mass at small radii. The reconstructed enclosed mass is
\begin{equation}
    M_{\rm rad}(<r)
    =
    \frac{4\pi}{3}\,
    \rho_{\rm L}\,
    Q_{\rm ell}^3(r_{\rm a}=r)
    +
    8\rho_{\rm L}
    \int_r^{r_{\rm max}}
    Q_{\rm ell}^2(r_{\rm a})
    \frac{{\rm d}Q_{\rm ell}}{{\rm d}r_{\rm a}}\,
    \sin^{-1}
    \left(
    \frac{r}{r_{\rm a}}
    \right)
    {\rm d}r_{\rm a}.
    \label{eq:radial_enclosed_mass_general}
\end{equation}
Differentiating Eq.~\eqref{eq:radial_enclosed_mass_general} with respect to \(r\) gives
\begin{equation}
    \frac{{\rm d}M_{\rm rad}}{{\rm d}r}
    \propto
    \int_r^{r_{\rm max}}
    \frac{Q_{\rm ell}^2(r_{\rm a})}{r_{\rm a}}
    \frac{{\rm d}Q_{\rm ell}/{\rm d}r_{\rm a}}
    {\sqrt{1-(r/r_{\rm a})^2}}
    {\rm d}r_{\rm a}
    \propto
    \int_r^{r_{\rm max}}
    \frac{r_{\rm a}^{3/\alpha_a \, - \, 2}}
    {\sqrt{1-(r/r_{\rm a})^2}}
    {\rm d}r_{\rm a}.
    \label{eq:dMdr_radial_alpha2}
\end{equation}
where the measured apoapsis scaling in the cusp region, eq. \eqref{eq:measured_amp_freq_scalings}, $r_{\rm a} \propto Q_{\rm ell}^{\alpha_a}$, has been used. Assuming radii well inside the largest resolved apoapsis, \(r\ll r_{\rm max}\) gives the asymptotic behaviour
\begin{equation}
    \frac{{\rm d}M_{\rm rad}}{{\rm d}r}
    \longrightarrow
    \frac{4C}{\pi}r_{\rm max}^{3/\alpha_a-1}
    +
    \mathcal{O}(r^{3/\alpha_a-1}) .
\end{equation}
Thus, the reconstructed mass and density profiles follow
\begin{equation}
    M_{\rm rad}(<r)
    \propto
    r,
    \qquad
    \rho_{\rm rad}(r)
    \propto
    r^{-2}.
    \label{eq:radial_density_slope_alpha2}
\end{equation}

The \(-2\) slope appears because particles with apoapses much larger than \(r\) continue to contribute to the mass at radius \(r\). 
This is also the asymptotic slope of the purely radial Fillmore--Goldreich
solutions for \(\epsilon\leq2/3\) \citep{Fillmore_1984}.
This differs from the shell-confined limit, where only particles with \(r_{\rm a}<r\) contribute and the same apoapsis scaling instead gives \(\rho\propto r^{-3/2}\). The measured prompt cusps therefore suggest that the actual mass deposition is closer to the frozen or shell-confined limit than to the fully radial limit.

\subsubsection{Keplerian orbits}
\label{subsubsec:density_reconstruction_keplerian}

As an intermediate case between shell-confined and fully radial motion, we also consider a Keplerian deposition kernel. In this approximation, the late-time trajectory of a particle is described by an ellipse with apoapsis \(r_{\rm a}\) and periapsis \(r_{\rm p}\). 
For a Keplerian ellipse, the semi-major axis and eccentricity are
\begin{equation}
    a_{\rm K}
    =
    \frac{r_{\rm a}+r_{\rm p}}{2},
    \qquad
    e
    =
    \frac{r_{\rm a}-r_{\rm p}}
         {r_{\rm a}+r_{\rm p}} .
\end{equation}
In terms of the eccentric anomaly \(E\), the orbital radius is
\begin{equation}
    r(E)
    =
    a_{\rm K}
    \left(
    1-e\cos E
    \right),
\end{equation}
with \(E=0\) at periapsis and \(E=\pi\) at apoapsis. The intersection of the
ellipse with a sphere of radius \(r\), for
\(r_{\rm p}\leq r < r_{\rm a}\), is therefore specified by
\begin{equation}
    E_r
    =
    \cos^{-1}
    \left[
    \frac{r_{\rm a}+r_{\rm p}-2r}
         {r_{\rm a}-r_{\rm p}}
    \right] .
    \label{eq:kepler_Er}
\end{equation}
Using Kepler's equation,
\begin{equation}
    M
    =
    E-e\sin E
    =
    2\pi(t-t_{\rm p}) / T,
\end{equation}
where \(M\) is the mean anomaly, \(t_p\) is the time at periapsis, and \(T\) is the orbital period, the fraction of the orbit spent inside \(r\) is
\begin{equation}
    P_{\rm Kep}(<r|r_{\rm a},r_{\rm p})
    =
    \begin{cases}
    0,
    & r<r_{\rm p},
    \\[6pt]
    \displaystyle
    \frac{1}{\pi}
    \left[
    E_r
    -
    e\sin E_r
    \right],
    & r_{\rm p}\leq r<r_{\rm a},
    \\[10pt]
    1,
    & r\geq r_{\rm a}.
    \end{cases}
    \label{eq:p_keplerian}
\end{equation}
This expression depends only on the shape of the orbit, through
\(r_{\rm a}\) and \(r_{\rm p}\). The orbital period cancels because
\(P_{\rm Kep}\) is a time fraction rather than an absolute time. Equivalently, changing the central mass changes the orbital period but not the fraction of a period spent inside a given radius, provided that the same values of \(r_{\rm a}\) and \(r_{\rm p}\) are kept fixed. 

\begin{figure}[tbp]
    \centering
    \includegraphics[width =\linewidth]{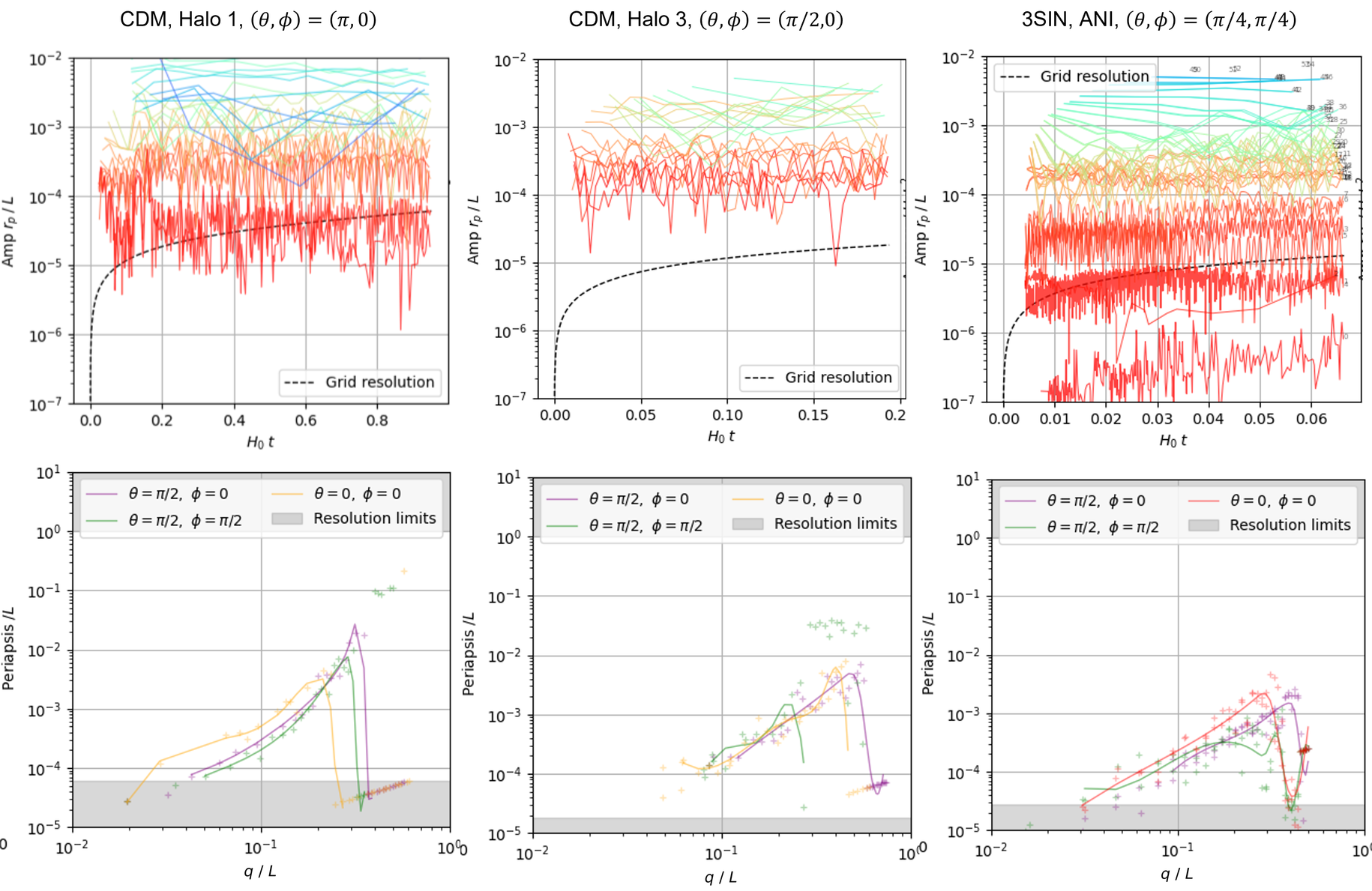}
    \caption{Periapsis measurements for representative particles in CDM halos~1 and~3 and the 3SIN ANI halo. Upper panels show the evolution of periapsis amplitudes, while lower panels show their dependence on Lagrangian distance along the principal collapse directions, together with the corresponding spline fits. Compared with apoapses, periapses exhibit weaker convergence after relaxation and greater sensitivity to numerical resolution, preventing a robust determination of their power-law scaling.}
    \label{fig:periapsis_trends}
\end{figure}

We construct the periapsis relation \(r_{\rm p}(Q_{\rm ell})\) by inverting the measured \(r_{\rm p}\)--\(q\) spline fits along the principal collapse directions (lower panels of Fig.~\ref{fig:periapsis_trends}), assuming that constant-periapsis contours follow the same ellipsoidal geometry as the constant-apoapsis contours, but at different Lagrangian scales. Pairing \(r_{\rm p}\) and \(r_{\rm a}\) at the same \(Q_{\rm ell}\) then assigns a single periapsis to each apoapsis shell, allowing the reconstruction to remain a one-dimensional integral over \(r_{\rm a}\). This procedure requires monotonic and invertible periapsis relations, as supported by the measured spline fits, but does not assume the same self-similar power-law scaling as for apoapses. Indeed, periapsis amplitudes converge less clearly after relaxation and are more sensitive to spatial resolution and temporal sampling (upper panels of Fig.~\ref{fig:periapsis_trends}), preventing a robust determination of their scaling. 


\begin{figure}
    \centering
    \includegraphics[width=\textwidth]{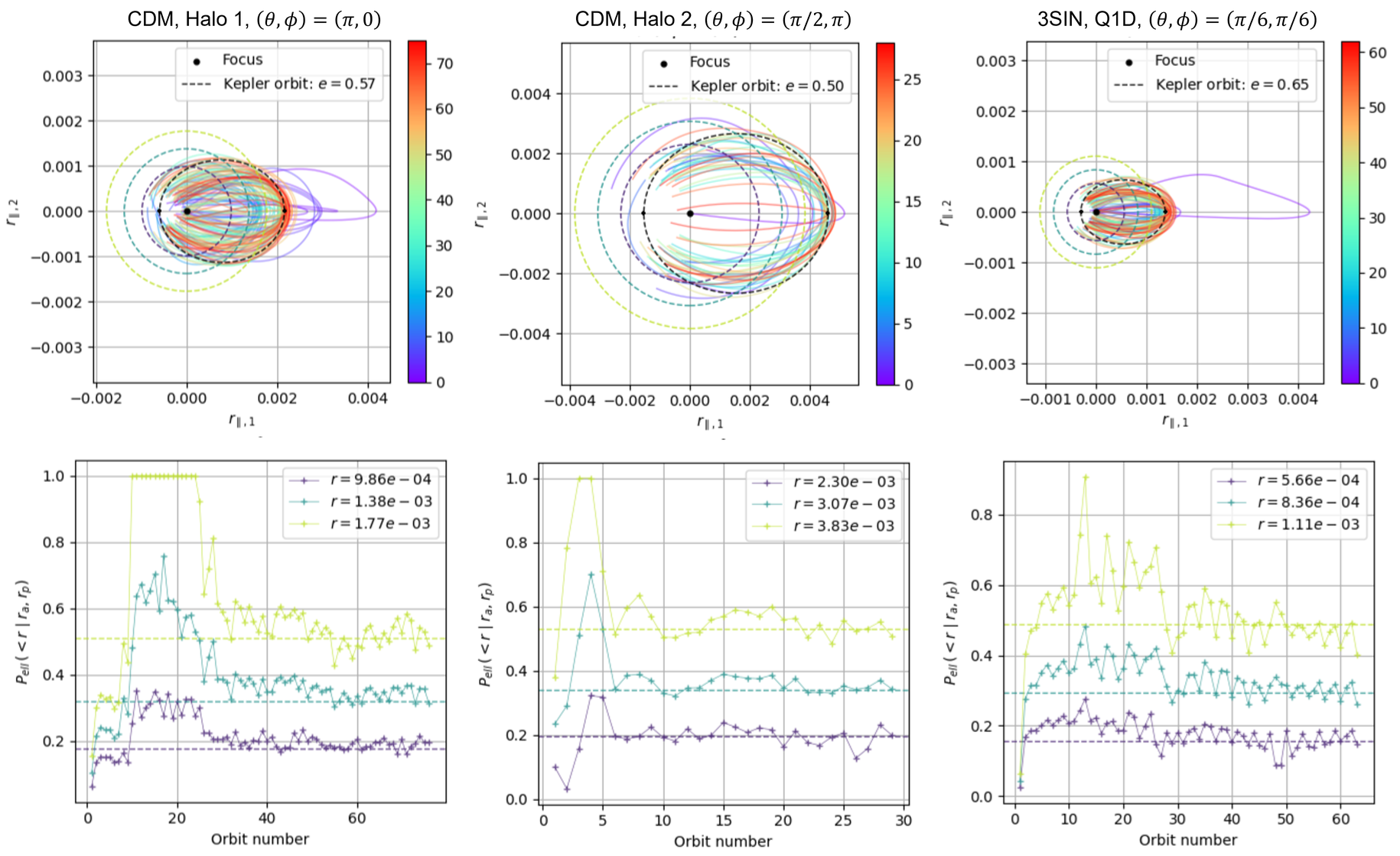}
    \caption{
    Validation of the Keplerian-orbit approximation for representative
    particles from CDM halo 1, CDM halo 2, and the 3SIN Q1D simulation.
    Top panels: particle trajectories are split into successive
    periapsis-to-periapsis orbits, projected onto the time-averaged orbital
    plane, and rotated so that their apoapsis directions are aligned. Different
    colors indicate different orbit numbers. The black dashed curve shows the
    Keplerian ellipse defined by the converged apoapsis and periapsis radii,
    \(r_{\rm a}\) and \(r_{\rm p}\). Bottom panels: evolution of the measured
    time fraction \(P(<r)\) with orbit number for three radii between
    \(r_{\rm p}\) and \(r_{\rm a}\). Horizontal dashed lines show the
    corresponding Keplerian predictions
    \(P_{\rm Kep}(<r|r_{\rm a},r_{\rm p})\) from
    Eq.~\eqref{eq:p_keplerian}. The early orbits can deviate from the
    Keplerian prediction, while the later relaxed orbits approach it,
    motivating the use of the Keplerian deposition kernel in the density
    reconstruction.
    }
    \label{fig:keplerian_orbit_validation}
\end{figure}

This kernel therefore incorporates the angular momentum of the particles through their non-zero periapses. It reduces the amount of mass deposited at very small radii compared to the fully radial model, while still allowing particles with \(r_{\rm a}>r\) to contribute to the mass inside \(r\). It thus provides a more realistic intermediate approximation between the frozen and radial limits. The validity of this approximation is illustrated in
Fig.~\ref{fig:keplerian_orbit_validation}. The early orbits (blue colored curves), which still retain
memory of the collapse phase, can deviate significantly from the fitted ellipse. At later times (red colored curves), however, the orbits become more regular and their apoapsis amplitude converges, with their orbital shapes in better, but incomplete, agreement with the ellipses.
The lower panels of Fig.~\ref{fig:keplerian_orbit_validation} show the
corresponding evolution of \(P(<r)\) with orbit number for three radii chosen between \(r_{\rm p}\) and \(r_{\rm a}\). For the first few orbits, the measured time fraction generally overshoots the value predicted by Eq.~\eqref{eq:p_keplerian}, reflecting the non-stationary character of the initial collapse. As the apoapsis and periapsis amplitudes converge, the measured values of \(P(<r)\) approach the Keplerian prediction. This agreement does not require the full trajectory to be exactly Keplerian: the enclosed mass deposition depends mainly on the fraction of time spent inside each radius, and is therefore less sensitive to the detailed shape of the orbit. The Keplerian kernel should thus be interpreted as an effective late-time approximation that captures the dominant effect of particle angular momentum and velocity isotropization on the mass deposition.

\begin{figure}[tbp]
\centering
\includegraphics[width=0.7\linewidth]{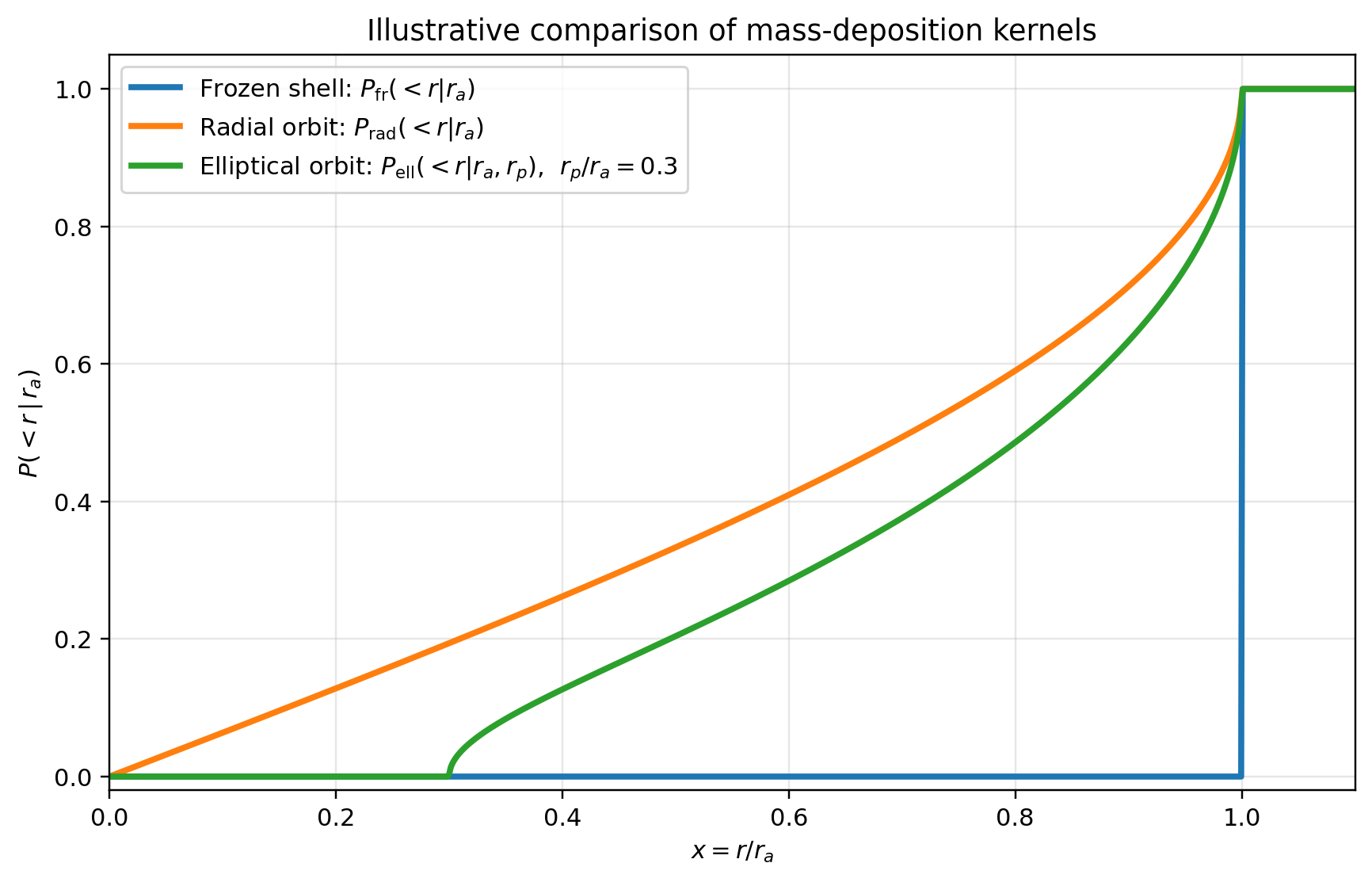}
\caption{
Comparison of the three mass-deposition kernels used in the density
reconstruction. The curves show the enclosed orbital time fraction
\(P(<r)\) as a function of \(r/r_{\rm a}\), for fixed apoapsis \(r_{\rm a}\) and periapsis \(r_{\rm p}\). The blue curve shows the shell-confined, or frozen, kernel, in which particles contribute only once \(r\geq r_{\rm a}\). The orange curve shows the fully radial kernel, for which particles with apoapsis \(r_{\rm a}\) contribute to all radii \(r<r_{\rm a}\). The green curve shows the Keplerian kernel \(P_{\rm Kep}(<r|r_{\rm a},r_{\rm p})\), which accounts for a finite periapsis and therefore interpolates between the two limiting cases.
}
\label{fig:mass_deposition_kernels_comparison}
\end{figure}

We summarize the three deposition kernels, eqs. \eqref{eq:p_circular_freezeout}, \eqref{eq:p_radial_simple}, and \eqref{eq:p_keplerian}, in Figure~\ref{fig:mass_deposition_kernels_comparison}, which shows the enclosed time-fraction \(P(<r)\) as a function of \(r/r_{\rm a}\) for a fixed apoapsis \(r_{\rm a}\) and periapsis \(r_{\rm p}\). The shell-confined kernel assigns all particles to the radial scale set by their apoapsis and therefore produces a step function at \(r=r_{\rm a}\). The radial kernel represents the opposite limit, in which particles pass through the centre and contribute to all radii
inside their apoapsis. The Keplerian kernel lies between these two limits: the finite periapsis suppresses the contribution to the innermost radii, while the eccentric motion still allows particles with \(r_{\rm a}>r\) to contribute to the mass enclosed within \(r\). The different shapes of these kernels have direct consequences for the
reconstructed density profiles. The shell-confined model minimizes the inward deposition of mass from particles with large apoapses, whereas the fully radial model maximizes it. The Keplerian model provides an intermediate and more realistic approximation, because it includes the effect of finite angular momentum through the measured finite periapsis amplitudes, Fig. \ref{fig:periapsis_trends}. It is therefore expected to produce inner profiles that are less steep than the fully radial reconstruction, but less localized than the shell-confined reconstruction.

\subsection{Comparison of reconstructed density profiles with simulations}
\label{subsec:reconstructed_profiles_comparison}

We now combine the two ingredients of the reconstruction: the Lagrangian mass enclosed by constant-apoapsis contours, \(M_{\rm L}(<r_{\rm a})\), modelled by Eq.~\eqref{eq:lagrangian_mass_ellipsoid}, and the deposition kernels \(P(<r|r_{\rm a})\), given by Eqs.~\eqref{eq:p_circular_freezeout}, \eqref{eq:p_radial_simple}, and \eqref{eq:p_keplerian}. Together, these determine the reconstructed mass profile through Eq.~\eqref{eq:mass_reconstruction_general}, from which the density profile is obtained by differentiation.

The reconstruction relies on three main assumptions. First, the halo is in a
monolithic-growth phase, so that, in practice, relaxed apoapses remain ordered in Lagrangian
space. Second, the constant-apoapsis contours can be approximated by
ellipsoidal Lagrangian patches. Third, the orbital deposition can be described
by idealized kernels, with the shell-confined and fully radial cases providing
limiting behaviours and the Keplerian kernel providing a finite-periapsis
intermediate model.

The reconstruction requires two simulation-measured inputs: the apoapsis and periapsis relations, \(r_{\rm a}(Q_{\rm ell})\) and \(r_{\rm p}(Q_{\rm ell})\). Both are obtained by inverting spline fits to the corresponding \(r_{\rm a}\)--\(q\) and \(r_{\rm p}\)--\(q\) trends along the principal collapse directions. The apoapsis fits are shown in Fig.~\ref{fig:amp_vs_lag_dist}; in the prompt-cusp region it follows \(r_{\rm a}\propto Q_{\rm ell}^2\), Eq.~\eqref{eq:measured_amp_freq_scalings}. Its normalization is fixed from the measured trajectories, although the limiting inner slopes of the shell-confined and fully radial reconstructions are independent of this normalization, Eqs.~\eqref{eq:circular_density_slope} and
\eqref{eq:radial_density_slope_alpha2}. The periapsis fits, shown in Fig.~\ref{fig:periapsis_trends}, enter the Keplerian deposition kernel.

\begin{figure}[tbp]
\centering
\includegraphics[width=\linewidth]{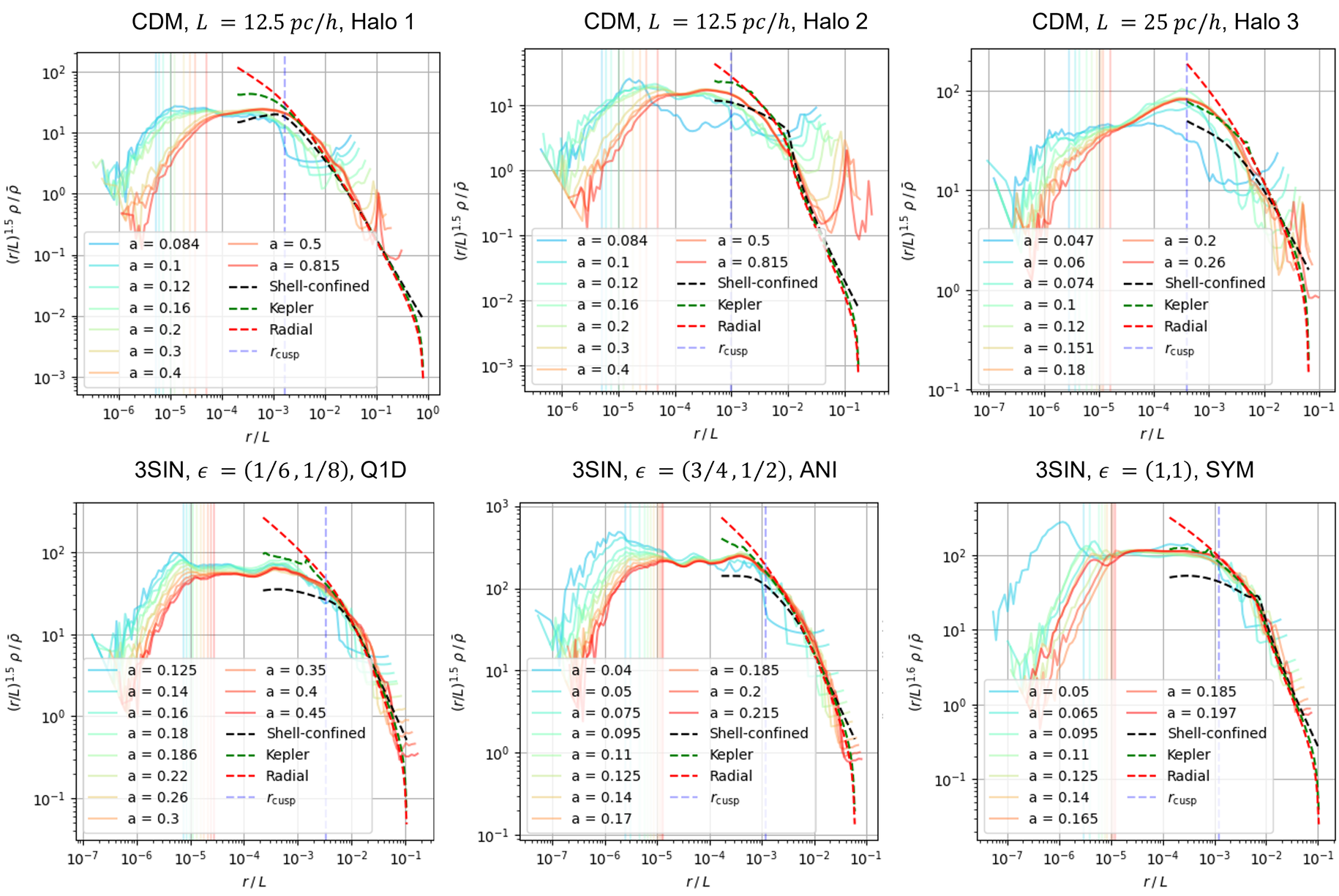}
\caption{
Reconstructed density profiles compared with the spherically averaged profiles measured from the simulations. The top row shows CDM halos~1, 2, and~3; the bottom row shows the 3SIN Q1D, ANI, and SYM halos. Coloured solid curves and vertical lines represent the measured profiles and finest spatial resolution at different expansion factors. Black, red, and green dashed curves correspond respectively to the shell-confined, fully radial, and Keplerian deposition kernels. The cusp radius of each halo is indicated by a blue dashed vertical line.
}
\label{fig:reconst_density_profile}
\end{figure}

With these assumptions and simulation-calibrated inputs, the reconstructed profiles can be compared directly with the spherically averaged density profiles measured from the simulations. Figure~\ref{fig:reconst_density_profile} shows that the reconstruction captures a substantial part of the relaxed halo structure, especially at later times (solid red curves). The reconstructed profiles do not extend to the finest spatial resolution of the simulations, because the apoapsis
scaling cannot be reliably measured for the innermost particles. Although their apoapses lie above the finest AMR cell scale, their trajectories are still affected by finite force resolution, as indicated by the gap between the finest spatial resolution and the spline fits in Fig.~\ref{fig:amp_vs_lag_dist}. Within the resolved range of the reconstruction, the measured relaxed profiles lie between
the shell-confined and fully radial limits, as expected. The main difference between the orbital assumptions appears in the inner asymptotic slope. The shell-confined limit, corresponding formally to
\(\beta_V\rightarrow-\infty\), gives a slope close to \(-3/2\), while the fully radial limit, \(\beta_V\rightarrow1\), approaches \(-2\). The Keplerian reconstruction lies between these extremes. By accounting for the finite periapses of particle trajectories, it approximates the effect of velocity isotropization on the ensemble of orbital shapes and consequently on the halo structure. As a result, the Keplerian reconstruction provides a better match to the measured density profiles for both the 3SIN and CDM halos. This improvement does not imply that the simulated trajectories are exactly Keplerian. Rather, the enclosed density profile is controlled mainly by the fraction of time particles spend inside each radius, and is therefore less sensitive to the detailed shape of the orbit than to the range of radii sampled by the particle. The Keplerian kernel should thus be interpreted as an effective late-time deposition model, characterized by the measured apoapsis and periapsis radii, rather than as a complete description of the full trajectory.

At larger radii, the reconstructions become more similar because the finite upper limit of the apoapsis distribution, \(r_{\rm max}\), controls the available mass supply. In the 3SIN simulations, this cutoff is associated with the finite periodic volume and the limited supply of infalling material. In the CDM simulations, the analogous limitation is set by the finite Lagrangian mass reservoir associated with the initial density peak. As $r \rightarrow r_{\rm max}$, the second term in eq. \eqref{eq:mass_reconstruction_general} starts to diminish. The running outer profile is therefore controlled mainly by the declining mass supply rather than by the precise form of the deposition kernel.

The reconstruction should be interpreted as a phenomenological model of monolithically growing halos rather than as a complete prediction from initial conditions. The apoapsis and periapsis amplitudes used here are measured from the simulations, whereas a predictive theory would need to derive them from the initial density and velocity fields. 
At the level of individual orbits, the relevant variables are quantities such as the energy \(E\), radial action \(J_r\), and angular momentum \(L\), which determine \(r_{\rm a}\) and \(r_{\rm p}\). At the ensemble level, velocity isotropization, parameterized by the anisotropy parameter \(\beta_V\), controls the distribution of orbital shapes. The effective deposition kernel should therefore be regarded more generally as
\begin{equation}
    P(<r|E, J_r, L; \beta_V),
\end{equation}
or, equivalently, as an ensemble-averaged kernel whose shape is set by the degree of velocity anisotropy, with these quantities related, if possible, to the initial conditions. Such a model would provide a direct route from the initial peak properties to the final halo density profile.

The present analysis is a step in this direction. Once the relaxed apoapsis and periapsis scalings are measured, the density profile follows from combining the ellipsoidal Lagrangian mass model with an orbital mass-deposition kernel. The prompt cusp is primarily controlled by the apoapsis scaling of particles within a finite Lagrangian patch around the halo centre, while the 
outer running profile reflects the limited supply of smoothly infalling matter, a departure from a truly scale-free collapse. Thus, the same Lagrangian ordering of orbital scales explains both the persistence of the inner prompt cusp and the gradual transition toward an NFW-like outer profile in monolithically growing halos.


\section{Conclusions}
\label{sec:conclusions}

We have studied the formation and evolution of CDM microhalos near the
free-streaming scale using three-dimensional \(N\)-body simulations. Two complementary sets of initial conditions were analysed: cosmological Gaussian random fields with a small-scale cutoff in the matter power spectrum, and controlled three-sine-wave configurations. The latter allowed the effects of varying degrees of anisotropy to be studied systematically, while the former provided a more realistic setting in which prompt cusps, smooth accretion, and merger activity could be followed. Our main goal was to connect the particle dynamics to the relaxed halo density profiles, from the initial prompt cusp to the subsequent NFW-like structure. 

The measured halo properties, summarized in Table~\ref{tab:halo_scalings}, exhibit two distinct radial regimes. During early monolithic growth, the halos develop prompt cusps with logarithmic density slopes of \(1.44\)--\(1.61\) in the cosmological CDM simulations, consistent with the characteristic \(\rho\propto r^{-3/2}\) scaling reported in previous studies \citep{Ishiyama_2014,Angulo2017,Ogiya_Hahn_2018,Colombi_2021, Delos_White_2023_MNRAS}. These cusps remain approximately stable during monolithic growth, despite continued accretion. Major mergers can shallow the total inner density profile, while the particles originally associated with the prompt cusp largely retain their the same slope and extent, indicating that the prompt cusp is dynamically persistent rather than continuously rebuilt. The pseudo-phase-space-density profiles exhibit two approximate power-law regimes, with logarithmic slopes of \(-2.25\) in the cusp and \(-1.875\) farther out, also reported previously \citep{Ishiyama2010, Ondaro_Mallea_2024}. The velocity anisotropy likewise changes from substantial but incomplete isotropization in the inner halo to predominantly radial infall in the outer regions.

\begin{table}[h]
\centering
\footnotesize
\setlength{\tabcolsep}{4pt}
\renewcommand{\arraystretch}{1.15}
\begin{tabularx}{\linewidth}{@{}p{0.34\linewidth}XX@{}}
\toprule
\textbf{Halo property}
& \textbf{Inner prompt cusp}
& \textbf{Outer halo} \\
\midrule

Density, $\rho(r)$
& $\rho\propto r^{-3/2}$
& Running slope, approaching $-3$ \\

Pseudo phase-space
density, $Q(r)$
& $Q\propto r^{-2.25}$
& $Q\propto r^{-1.875}$ \\

Anisotropy parameter, $\beta_V(r)$
& Significant isotropization; $\beta \approx 0.1$
& Radial infall; $\beta \approx 0.6-1.0$ \\

Orbital apoapsis, $r_{\rm a}(q)$
& $r_{\rm a}\propto q^2$
& Running profile \\

Orbital frequency, $\nu(q)$
& $\nu\propto q^{-3/2}$
& Running profile \\

\bottomrule
\end{tabularx}
\caption{Summary of the measured scalings in the inner cusp and outer halo regions. 
}
\label{tab:halo_scalings}
\end{table}


At the particle level, we find that trajectories approach approximately self-similar behaviour after the initial violent relaxation, as previously observed in two-dimensional Vlasov simulations \citep{Parichha_2025}. The initially irregular orbital oscillations gradually stabilize, with nearly constant apoapsis radii and orbital frequencies for individual particles. In the cusp region, these quantities follow the Lagrangian scalings summarized in Table~\ref{tab:halo_scalings}. The Lagrangian ordering of the relaxed apoapses scales suggests that the cusp is supplied by a stable
Lagrangian patch, while subsequent accretion primarily adds material to the outer halo without disturbing the inner cusp. In the frozen-apoapsis limit of Lithwick et al.~\cite{Lithwick_2011}, the same scaling gives \(\rho \propto r^{-3/2}\).
Beyond the cusp, the logarithmic slopes of the orbital scaling relations vary with Lagrangian distance. This behaviour reflects the fact that the systems studied here are not truly scale-free. In the controlled three-sine-wave simulations, the finite periodic volume limits the supply of late-infalling mass. In the cosmological CDM simulations, the analogous limitation is instead set by the finite Lagrangian mass reservoir associated with the initial density peak.

We used these measured orbital scalings to reconstruct the halo density profiles by combining an ellipsoidal model of the Lagrangian mass distribution with orbital mass-deposition kernels. For the inner apoapsis scaling \(r_{\rm a}\propto q^2\), the shell-confined and purely radial limits yield density slopes of \(-3/2\) and \(-2\), respectively. The simulated profiles typically lie between these limits, while a Keplerian kernel incorporating finite periapses improves the agreement. Thus, the inner density slope is determined not only by the Lagrangian ordering of relaxed apoapses, but also by how particles distribute their mass along their orbits, reflecting the importance of velocity isotropization in shaping the inner halo structure. Farther out, the running apoapsis scaling, resulting from limited late-matter infall, naturally produces NFW-like density profiles in the reconstructions. The reconstruction is most directly applicable during monolithic growth, when the relaxed orbital scales retain an approximately ordered Lagrangian structure. Mergers complicate this mapping by introducing disconnected Lagrangian patches contributing to the same apoapsis range. Nevertheless, we find that particles accreted through minor mergers can subsequently relax onto the existing self-similar orbital sequence, whereas major mergers can significantly perturb the orbital distribution and shallow the inner cusp. Together with continued accretion, such disturbances can progressively transform the initial prompt-cusp profile toward an NFW- or Einasto-like halo structure. Our results therefore provide a unified dynamical picture linking the geometry of the initial perturbations, nonlinear collapse and relaxation, the emergence of asymptotically self-similar particle dynamics, and the resulting evolution of dark matter halo density profiles.

\appendix

\section{Eigenframe for CDM halo particle trajectories}
\label{app:cdm_eigenframe}

\begin{figure}[tbp]
    \centering
    \includegraphics[width = \linewidth]{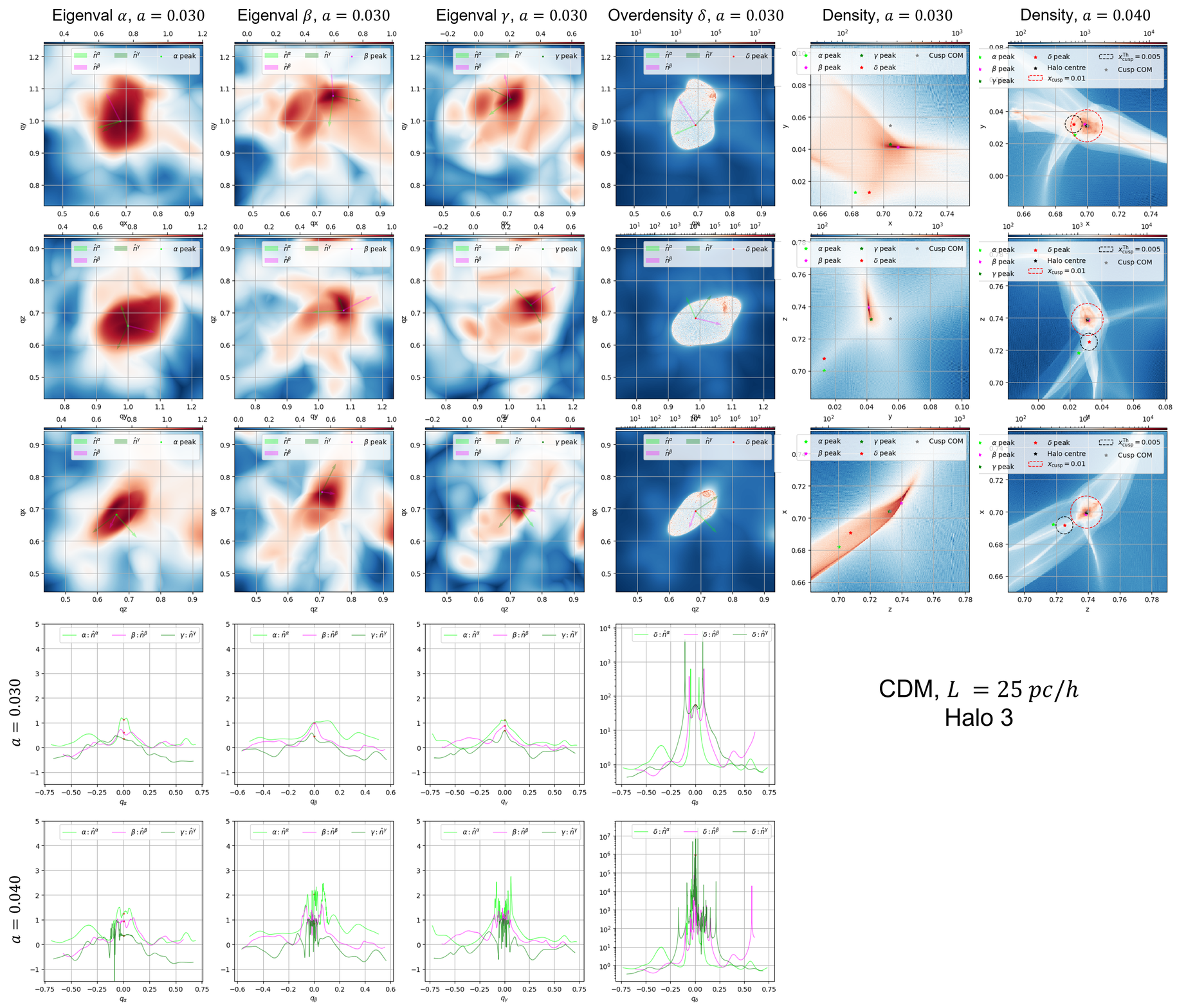}
    \caption{Lagrangian and Eulerian structure of protohalo patch of CDM halo 3. The upper three rows show projections through the halo in the three axial planes. Columns show, from left to right, the deformation tensor eigenvalues \(\alpha\), \(\beta\), and \(\gamma\), the density contrast \(\delta\) in Lagrangian space at \(a=0.030\), and the Eulerian physical density at \(a=0.030\) and \(a=0.040\). In the Lagrangian maps, the corresponding
    eigenvalue peak, the density peak, and the local eigenvectors are marked. In the Eulerian maps, the different centre candidates are overplotted for comparison. Here, ``Cusp COM'' denotes the center of mass of the selected cusp-particle population, while \(x_{\rm cusp}\) and \(x_{\rm cusp}^{\rm Th}\) indicate the measured and theoretical \cite{Delos_White_2023_MNRAS} cusp scales, respectively. 
    The lower two rows show one-dimensional profiles of the evolved deformation-tensor eigenvalues and Lagrangian density contrast at \(a=0.030\) and \(a=0.040\), measured along the eigenvector directions through the corresponding peaks.
}
    \label{fig:Halo_3_eigval_structure}
\end{figure}

This appendix motivates the Lagrangian eigenframe used to define particle trajectories in the CDM halos. While halo centres are often associated with density peaks, collapse near a smooth peak is intrinsically anisotropic. The relevant local geometry is therefore better characterized by the deformation tensor, eq. \eqref{eq:d_ij}, and its ordered eigenvalues \(\alpha>\beta>\gamma\), with corresponding eigenvectors \((\hat{\mathbf n}^{\alpha}, \hat{\mathbf n}^{\beta}, \hat{\mathbf n}^{\gamma})\). Crossing of particle trajectories, also called shell crossing, occurs when the Jacobian of the Lagrangian--Eulerian map vanishes and the density formally diverges. The first crossing takes place along the direction associated with the largest eigenvalue when it crosses the threshold $\alpha = 1$. Collapse along the remaining axes is controlled by the smaller eigenvalues crossing the same threshold \citep{Zeldovich_1970}. The peak of the smallest eigenvalue, \(\gamma\), is therefore a natural Lagrangian centre for identifying the region where the last axis collapses and a fully multistream halo first forms. The associated eigenvectors define a local frame tied to the initial folding directions of the CDM phase-space sheet. The eigenframe is constructed from the initial conditions using the Zel'dovich approximation, although higher-order Lagrangian perturbation theory could in principle improve its accuracy. 
In the nonlinear regime, this construction becomes approximate. The evolved deformation tensor need not remain symmetric, vorticity can be generated in the multistream region, and the eigenvectors may no longer remain orthogonal. In isolated regions, the tensor can even become non-diagonalizable.

Figure~\ref{fig:Halo_3_eigval_structure} illustrates this construction for CDM halo~3. The Lagrangian maps are computed from the non-linear displacement field measured in the simulation, while the reference eigenpeaks and eigenvectors are identified from the initial
conditions using Zeldovich approximation and followed using the particle closest to the initial peak. This provides a well-defined and reproducible Lagrangian reference frame across different epochs.  The
eigenvalue maps and the profiles along the eigenvector directions show that the selected eigenpeaks remain closely associated with the maxima of the non-linearly evolved eigenvalue field, even up to shell crossing. In particular, the profiles trace the sequence of folding along the principal directions: at \(a=0.030\), the \(\alpha\) and \(\beta\) directions have crossed the shell-crossing threshold, while the \(\gamma\) direction has not yet fully collapsed. The Eulerian density map at the same epoch shows a transient filamentary structure. By \(a=0.040\), collapse has occurred along all three directions and a compact cusp has formed. The figure also compares several possible centre definitions: the eigenvalue peaks, the overdensity peak, and the centre of mass of the selected cusp particles. During the early folding stage, the \(\beta\)- and \(\gamma\)-eigenpeaks lie closest to the emerging collapse region, whereas the density peak and cusp-particle centre of mass become comparable only after the halo is more fully assembled. 

These diagnostics show that the initial eigenvectors capture the principal directions of shell crossing, while the eigenpeaks remain closely associated with the folding region of the CDM phase-space sheet. We therefore use the initial \(\gamma\)-eigenframe as the reference frame for the self-similar trajectory analysis: it is tied to the initial collapse geometry, remains approximately aligned with the nonlinear collapse directions, identifies the region where the last axis collapses and a fully multistream halo first forms, and provides a reproducible Lagrangian coordinate system that serves as a practical approximation to the dynamical halo centre across different stages of halo evolution.

\section{Lagrangian organization of orbital properties in CDM halos}
\label{app:particle_trajectory_figures}


This appendix extends the Lagrangian analysis of relaxed orbital
properties presented in Section~\ref{subsec:ss_lagrangian_particle_dynamics}
to the cosmological CDM halos. Unlike the controlled 3SIN simulations, these halos exhibit more irregular initial collapse geometries and undergo merger activity, allowing us to examine the persistence of Lagrangian orbital ordering in a more complex environment.

\begin{figure}[tbp]
\centering
\includegraphics[width=\linewidth]{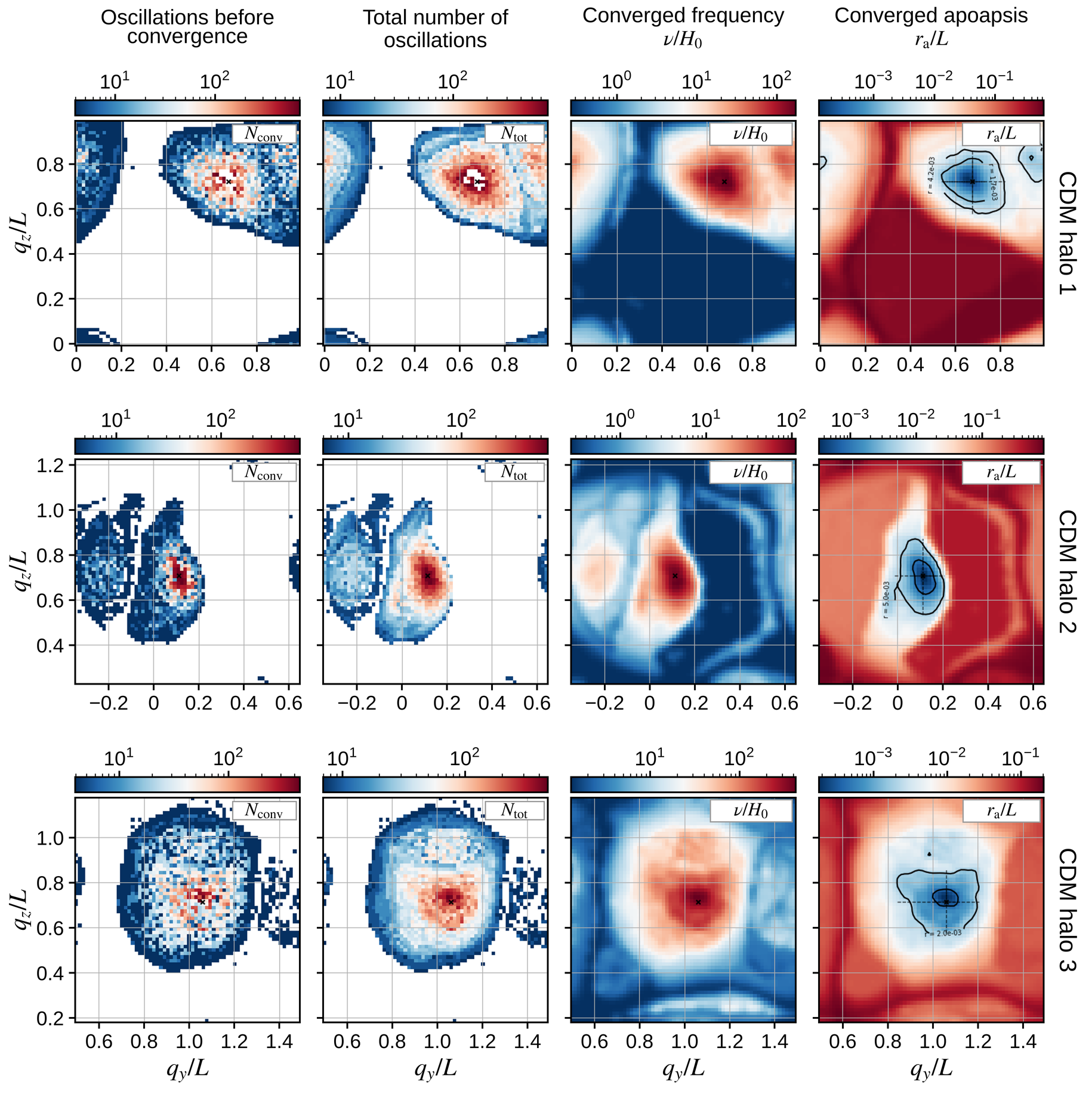}
\caption{
Lagrangian distribution of particle-trajectory properties around the initial peaks of the CDM halos, shown on the axial \(q_y-q_z\) plane. Columns show, from left to right, the number of oscillations required for convergence, \(N_{\rm conv}\), the total number of oscillations completed in the simulation time, \(N_{\rm tot}\), the converged orbital frequency, \(\nu/H_0\), and the converged apoapsis amplitude, \(r_{\rm a}/L\). Rows correspond to the CDM halos 1, 2, and 3. The two selected constant-apoapsis contours in the last column are used to construct approximate ellipses from their major and minor extents, which are subsequently overlaid in Fig.~\ref{fig:Lag_sheet_particles_inside_phys_rad_CDM}.}
\label{fig:Lag_sheet_amp_freq_dist_CDM}
\end{figure}

\begin{figure}[tbp]
\centering
\includegraphics[width=\linewidth]{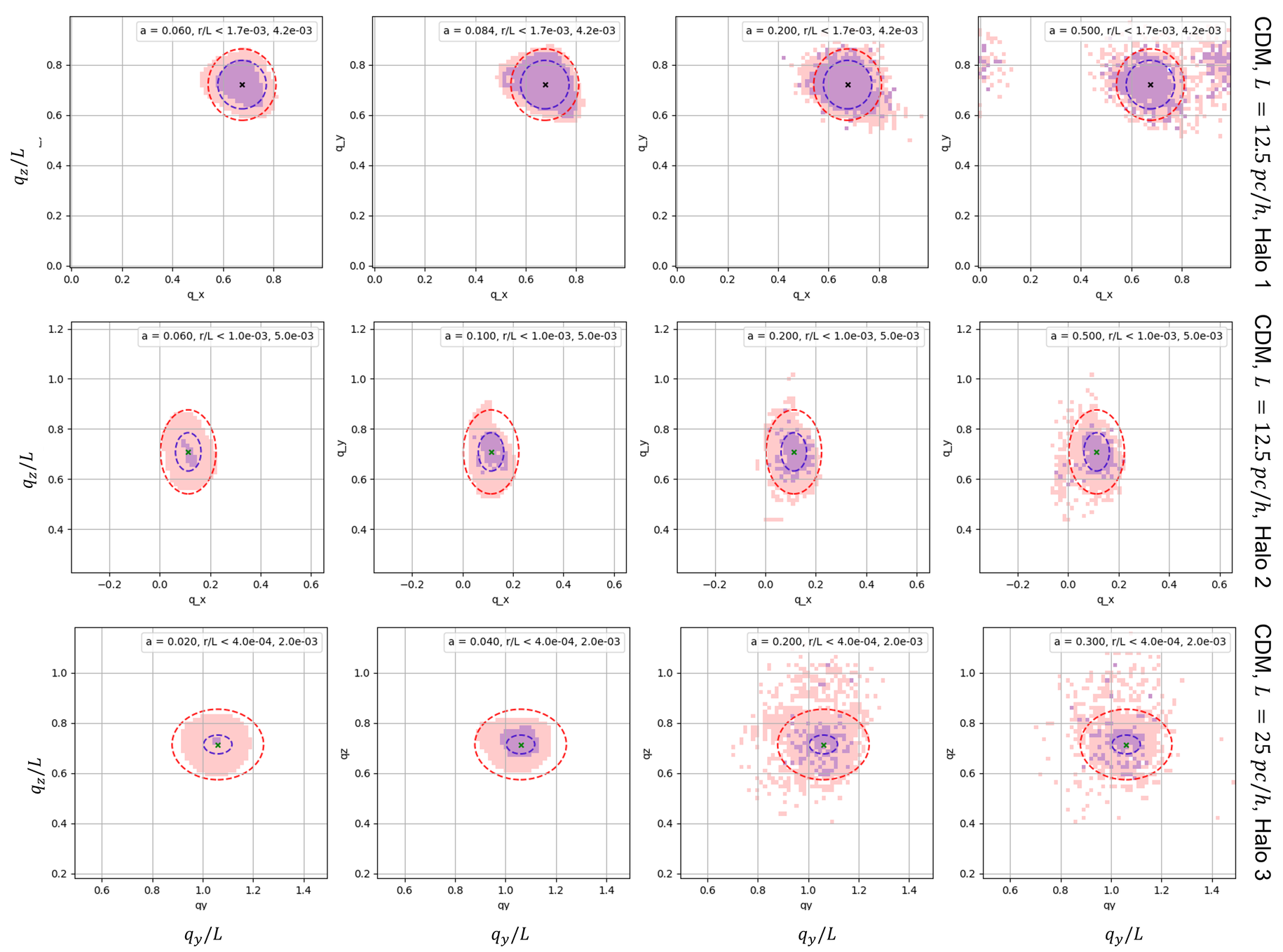}
\caption{
Lagrangian distribution of particles enclosed within two selected physical radii at successive epochs in the CDM halos, projected onto the \(q_y\)--\(q_z\) plane. The overlaid ellipses are constructed from the corresponding constant-apoapsis contours in Fig.~\ref{fig:Lag_sheet_amp_freq_dist_CDM}. After relaxation, the particles enclosed within a given physical radius originate predominantly from the corresponding Lagrangian patch, with additional contributions from passing orbits.
}
\label{fig:Lag_sheet_particles_inside_phys_rad_CDM}
\end{figure}

Figures~\ref{fig:Lag_sheet_amp_freq_dist_CDM}, and~\ref{fig:Lag_sheet_particles_inside_phys_rad_CDM}
show that the Lagrangian ordering of relaxed apoapsis scales persists in the CDM halos during their monolithic-growth phase. Although the constant-apoapsis contours are less regular than in the 3SIN simulations, the inner halo remains primarily associated with a coherent Lagrangian patch around the initial peak. Mergers complicate this organization by introducing disconnected Lagrangian regions contributing particles with similar relaxed apoapses, as illustrated by CDM halo~1. Nevertheless, the ordering of the main Lagrangian patch remains identifiable, suggesting that minor mergers can supply additional material without necessarily disrupting the self-similar organization established during monolithic growth.

\begin{figure}[tbp]
\centering
\includegraphics[width=\linewidth]{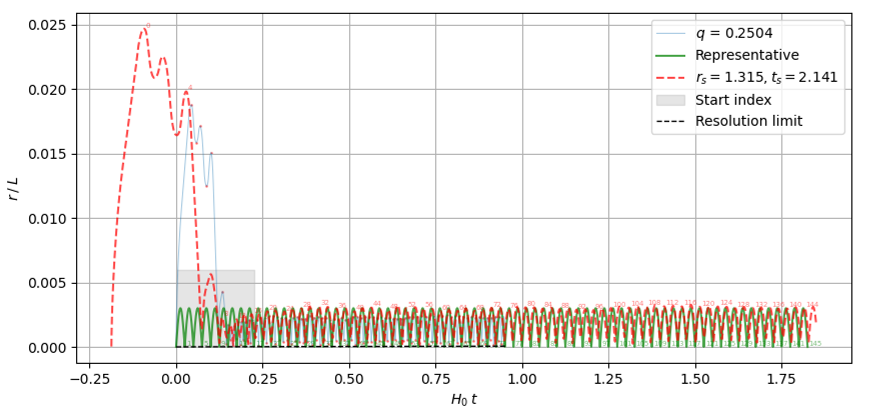}
\caption{
Example of a particle accreted through a minor merger in CDM halo~1. The
particle initially oscillates around a smaller collapsing structure and, after the merger, gradually relaxes with stable-apoapsis oscillations around the centre of the main halo. Such particles are not well described by the main-halo self-similar scaling before the merger, but assimilate into it after becoming bound to the main system.}
\label{fig:minor_merger}
\end{figure}

An example of this process is shown in Fig.~\ref{fig:minor_merger}. The selected particle initially orbits an infalling substructure and therefore does not follow the self-similar scaling of the main halo. Following the merger, its trajectory gradually approaches the relaxed orbital sequence around the main halo, eventually exhibiting approximately stable apoapses. This illustrates how particles accreted through minor mergers can become assimilated into the pre-existing orbital structure. Such contributions also highlight a limitation of the single-ellipsoid approximation used in Section~\ref{sec:reconstruct_density_self_similar}, which assumes that particles with similar relaxed apoapses originate predominantly from one connected Lagrangian region.

\acknowledgments

Numerical computation with RAMSES was carried out using the HPC and storage resources of TGCC (Irene-Rome partition of the Joliot-Curie supercomputer) under the GENCI allocations 2024-A0160415100, 2025-A0180415100 and 2026-AD010415100R1. 
Post-treatment of simulation data was performed on the INFINITY cluster of Institut d’Astrophysique de Paris.

This work is supported in part by the French Doctoral school ED127, Astronomy and Astrophysics Ile de France (AP), the Programme National
Cosmology et Galaxies (PNCG) of CNRS/INSU with INP and IN2P3, co-funded by CEA and CNES, the « action th\'ematique » Cosmology-Galaxies (ATCG) of the CNRS/INSU PN Astro (SC \& AP), Grant ISHIZUE 2025 of Kyoto University (AT), the Japan Society for the Promotion of Science (JSPS) Overseas Research Fellowships and Invitational Fellowships for Research in Japan, the JSPS KAKENHI Grant No. 23K19050 and No. 24K17043 (SS); JP23K20844 and JP23K25868 (AT), and by the “PHC Sakura” program (project number: 51203TL, grant number: JPJSBP120243208), implemented by the French Ministry for Europe and Foreign Affairs, the French Ministry of Higher Education and Research, and the Japan Society for Promotion of Science (JSPS).

\bibliographystyle{jhep}
\bibliography{lib}









\end{document}

%% file: shortcuts.tex
\newcommand{\HST}{\textit{HST}\xspace}
\newcommand{\JWST}{\textit{JWST}\xspace}

\newcommand{\Msun}{\hbox{M$_{\rm{\odot}}$}\xspace}
\newcommand{\Rsun}{\hbox{R$_{\rm{\odot}}$}\xspace}

\newcommand\PRL{{\it Phys. Rev.\ Lett.\ }}
\newcommand\prd{{\it Phys. Rev. D }}
\newcommand\ApJ{{\it Ap.\ J.\ }}
\newcommand\apj{{\it Ap.\ J.\ }}
\newcommand\ApJL{{\it Ap.\ J.\ Lett.\ }}
\newcommand\apjl{{\it Ap.\ J.\ Lett.\ }}
\newcommand\ApJS{{\it Ap.\ J.\ Suppl.\ }}
\newcommand\apjs{{\it Ap.\ J.\ Suppl.\ }}
\newcommand\pasp{{\it Pub.\ Astron.\ Soc.\ Pac.\ }}
\newcommand\PR{{\it Phys.\ Rev.\ }}
\newcommand\PL{{\it Phys.\ Lett.\ }}
\newcommand\MNRAS{{\it MNRAS\ }}
\newcommand\MNRASL{{\it MNRAS\ Lett.\ }}
\newcommand\AnA{{\it Astron.\ Astrophys.\ }}
\newcommand\BAAS{{\it Bull.\ Am.\ Astron.\ Soc.\ }}
\newcommand\NP{{\it Nucl.~Phys.\ }}
\newcommand\RMP{{\it Rev.\ Mod.\ Phys.\ }}
\newcommand\ARAA{{\it ARAA}}
\newcommand\ao{{\it Applied Optics}}
\newcommand\mnras{{\MNRAS}}
\newcommand\procspie{{\it Proc.\ SPIE}}
\newcommand\aap{{\it Astron.\ Astrophys.\ }}
\newcommand\nat{{\it Nature}}
\newcommand\jcap{{\it Journal of Cosmology and Astroparticle Physics}}
\newcommand\araa{{\it Annu.Rev.Astron.Astrophys.}}
\newcommand\jcp{{\it Journal of Computational Physics}}
\newcommand\aj{{\it The Astronomical Journal }}